\pdfoutput=1
\documentclass[11pt,letterpaper]{article}

\usepackage[margin=1in,headheight=14pt,headsep=17pt,footskip=30pt]{geometry}
\usepackage[T1]{fontenc}
\usepackage{lmodern}
\usepackage{microtype}
\usepackage{amsmath,amssymb,amsthm,mathtools,bm}
\usepackage{xcolor,booktabs,tabularx,array,enumitem}
\usepackage{tikz}
\usetikzlibrary{arrows.meta,positioning}
\usepackage{needspace,fancyhdr,titlesec}
\definecolor{ink}{HTML}{172E44}
\definecolor{teal}{HTML}{005E60}
\definecolor{rust}{HTML}{8C451B}
\definecolor{sky}{HTML}{EFF6F6}
\usepackage[colorlinks=true,linkcolor=teal,urlcolor=teal,citecolor=teal,
  bookmarksnumbered=true,bookmarksopen=false,pdfauthor={Lingfa Meng},
  pdftitle={Weighted TSP in Polynomial Space Below the Divide-and-Conquer Bound}]{hyperref}
\usepackage{bookmark}
\ifdefined\pdfgentounicode
  \input{glyphtounicode}
\fi
\titleformat{\section}{\normalfont\Large\bfseries\color{ink}}{\thesection}{.65em}{}
\titleformat{\subsection}{\normalfont\large\bfseries\color{ink}}{\thesubsection}{.7em}{}
\titleformat{\subsubsection}{\normalfont\normalsize\bfseries\color{ink}}{\thesubsubsection}{.75em}{}
\titlespacing*{\section}{0pt}{2.4ex plus 1.1ex minus .3ex}{1.2ex plus .3ex}
\titlespacing*{\subsection}{0pt}{2ex plus .7ex minus .3ex}{.85ex plus .3ex}
\titlespacing*{\subsubsection}{0pt}{1.8ex plus .6ex minus .2ex}{.7ex plus .3ex}
\newtheorem{theorem}{Theorem}
\newtheorem{prop}[theorem]{Proposition}
\newtheorem{lemma}[theorem]{Lemma}
\newtheorem{cor}[theorem]{Corollary}
\theoremstyle{definition}
\newtheorem{defn}{Definition}[section]
\newtheorem{propx}{Proposition}
\newtheorem*{varianthm}{\variantname}
\newcommand{\variantname}{}
\newenvironment{variant}[2][Lemma]{\renewcommand{\variantname}{#1~\ref{#2}$'$}\begin{varianthm}}{\end{varianthm}}

\newtheorem*{hypothesis}{Hypothesis}
\newcommand{\EE}{\mathbb E}
\newcommand{\PP}{\mathbb P}
\newcommand{\poly}{\operatorname{poly}}
\newcommand{\Oh}{O^*}
\newcommand{\ind}{\mathbf 1}
\newcommand{\arxlink}[1]{\href{https://arxiv.org/abs/#1}{arXiv #1}}
\newcommand{\term}[1]{\texttt{\small #1}}
\newcommand{\ssec}[1]{\par\addvspace{.8\baselineskip}\noindent{\color{ink}\bfseries #1.}\enspace\ignorespaces}
\newcommand{\panel}[1]{\par\medskip\begingroup\setlength{\fboxsep}{8pt}\noindent
  \colorbox{sky}{\begin{minipage}{\dimexpr\linewidth-2\fboxsep\relax}#1\end{minipage}}\par\endgroup\medskip}
\newcommand{\defterm}[1]{\emph{#1}}        
\newcommand{\conf}{e}                      
\newcommand{\bit}{\vartheta}               
\newcommand{\slope}{\varsigma}             
\newcommand{\xp}{x_\ast}                   
\newcommand{\that}{\hat t}                 
\newcommand{\thatz}{\hat t_0}              
\newcommand{\dmax}{\bar\delta}             
\newcommand{\Hnat}{H_{\mathrm{nat}}}       
\newcommand{\Eper}{\mathcal E}             
\newcommand{\Nper}{\mathcal N}             
\newcommand{\hist}{\mathfrak h}            
\newcommand{\Psup}{\PP_{\mathrm{Sup}}}     
\newcommand{\bitlen}[1]{\lvert #1\rvert}   
\newcommand{\pos}[1]{(#1)_+}
\newcommand{\flr}[1]{\lfloor #1\rfloor_{9}}   
\newcommand{\clr}[1]{\lceil #1\rceil_{9}}
\newcommand{\ctar}[1]{\Theta_{#1}}         
\newcommand{\qsig}{q_{\sigma}}             
\newcommand{\qfix}{q_{\mathrm{fix}}}       
\newcommand{\rawr}{\alpha_{\mathrm{raw}}}  
\newcommand{\rawc}{c_{\mathrm{raw}}}       
\newcommand{\allow}{\varepsilon_{\mathrm{it}}} 
\newcommand{\nslot}{n_{\mathrm{slot}}}     
\newcommand{\gap}{\gamma}                  
\newcommand{\cexp}[1]{\Xi_{#1}}            
\newcommand{\scr}[1]{\mathcal S_{#1}}      
\newcommand{\flagp}{\varphi}               
\newcommand{\Lloc}[2]{\mathcal L_{#1#2}}                    
\newcommand{\Lind}[2]{\mathcal L^{\mathrm{ind}}_{#1#2}}     
\newcommand{\Ljoint}[2]{\mathcal L^{\mathrm{joint}}_{#1#2}} 
\newcommand{\Lmix}[2]{\mathcal L^{\mathrm{mix}}_{#1#2}}     
\newcommand{\Ltot}[1]{\mathcal L^{\mathrm{tot}}_{#1}}       
\newcommand{\Gind}[1]{\Gamma^{\mathrm{ind}}_{#1}}           
\newcommand{\Gjoint}[1]{\Gamma^{\mathrm{joint}}_{#1}}       
\newcommand{\Gmin}[1]{\Gamma_{#1}}                          
\newcommand{\Gbar}{\overline{\Gamma}}                       
\newcommand{\wcap}[1]{\mathrm{cap}_{#1}}                    
\newcommand{\coin}[1]{\operatorname{coin}(#1)}              
\newcommand{\invn}[1]{\iota_{#1}}                           
\newcommand{\texp}{\psi}                                    
\newcommand{\nsmp}{n_{\mathrm{smp}}}                        
\newcommand{\natt}{n_{\mathrm{att}}}                        
\newcommand{\tsc}{\tau_{\mathrm{sc}}}                       
\newcommand{\etagd}{\eta_{\mathrm{gd}}}                     
\setlist{itemsep=2.5pt,topsep=5pt,parsep=0pt}
\allowdisplaybreaks[2]
\begin{document}
\thispagestyle{plain}
\begin{center}
  {\fontsize{18.4}{22}\selectfont\bfseries\color{ink}Weighted TSP in Polynomial Space\\[2pt] Below the Divide-and-Conquer Bound\par}
  \vspace{11pt}
  {\large Lingfa Meng\par}
  \vspace{2pt}
  {\normalsize University of Copenhagen\par}
\end{center}
\vspace{2pt}
\begin{abstract}
\noindent
We study the traveling salesman problem on $k$ cities with arbitrary weights, given as signed integers in binary. In polynomial space, balanced divide and conquer takes time $O^*(4^k)$ classically and $O^*(2^k)$ quantumly without qRAM. We give polynomial-space algorithms below both bounds: randomized classical time $O^*(4^{ak})\subseteq O^*(3.974570^k)$ and quantum time $O^*(2^{ak})\subseteq O^*(1.993633^k)$ without qRAM, where $a=0.995399213$. They reject every infeasible instance and return an optimal tour with probability at least $1-2^{-e}$; the quantum bound counts gates and classical circuit generation. The results are unconditional. Of the subexponential algorithms for weighted TSP announced in December 2026, none is shown to combine polynomial space with polynomial dependence on the bit length of the weights, and several rest on recently claimed, unreviewed subexponential-time algorithms for satisfiability; ours depend on no such claim. The improvement is small: the exponent is multiplied by $a$, a decrease of less than half a percent, and the hidden polynomial has very large degree. The method fixes a tie-broken optimal assignment of cities to intervals of the tour whose restriction to any set of intervals is again optimal. Solutions of random overlapping subproblems then either predict which cities lie on the larger side of an unbalanced cut, or raise the probability of recovering part of that side, at less than the cost of guessing.
\end{abstract}
\medskip

\section{Introduction}

The dynamic programs of Bellman~\cite{Bellman62} and Held and Karp~\cite{HK62}
solve the traveling salesman problem (TSP) on $k$ cities in $\Oh(2^k)$ time
and space. In polynomial space, balanced recursion guesses a midpoint of the
tour and the set of cities visited before it, and solves both halves
recursively. The guesses along one branch cost $k+k/2+k/4+\cdots=2k$ bits,
which gives time $\Oh(4^k)$ (\cite{GS87} for Hamiltonian path;
\cite[Appendix~A]{JANW26} for weighted TSP). Quantum search halves the
exponent: the same recursion takes time $\Oh(2^k)$ on polynomially many qubits
without quantum random-access memory (qRAM). This is the polynomial-space
endpoint of the tradeoff of~\cite[Theorem~2 and Section~3]{CVZZ26}, where the
memory has polynomially many cells and a read at an address in superposition
can be replaced by a scan of all cells at polynomial cost.
Whether weighted TSP has an algorithm with time $\Oh((4-\varepsilon)^k)$ and
polynomial space is open according to~\cite{Nederlof26} and~\cite{JANW26}. The
latter calls it ``a well-known open question whether this can be improved to
even $O^*(3.99^N)$ time and polynomial space'' (their $N$ is our $k$). We give
such an algorithm, with time $\Oh(3.974570^k)$, and a quantum algorithm
without qRAM with time $\Oh(1.993633^k)$ (Theorem~\ref{headline}). Both are
unconditional. Of the subexponential algorithms for TSP of December 2026
(Table~\ref{tab:compare}), several are conditional on unreviewed claims, and none of
them is shown to combine polynomial space with a running time that depends
polynomially on the bit length of the weights.

\begin{table}[t]
\centering\small
\setlength{\tabcolsep}{5pt}
\begin{tabularx}{\textwidth}{@{}l>{\raggedright\arraybackslash}X l l l@{}}
\toprule
Result & Problem and weights & Time & Space & Uncond.\\
\midrule
\multicolumn{5}{@{}l}{\emph{Classical}}\\
Recursion~\cite{GS87,JANW26} & TSP, arbitrary & $\Oh(4^k)$ & polynomial & yes\\
\cite{LN10} & TSP, positive integers & $\Oh(2^kw_{\max})$ & polynomial & yes\\
\cite{JMNW26} & TSP, nonnegative integers & $2^{o(k)}$ & not discussed & no$^{\dagger}$\\
\cite{WRI26} & asymmetric TSP, rational & $2^{o(k)}$ & $2^{o(k)}$ & no$^{\ddagger}$\\
\cite{KKN26} & directed Hamiltonicity, unweighted & $2^{o(k)}$ & polynomial & no$^{\dagger}$\\
\cite{Gaspers26} & TSP, integers in $\{0,\ldots,W\}$ & $2^{o(k)}\poly(W)$ & polynomial & yes$^{\S}$\\
\textbf{Theorem~\ref{headline}} & TSP, arbitrary & $\Oh(3.974570^k)$ & polynomial & yes\\
\midrule
\multicolumn{5}{@{}l}{\emph{Quantum without qRAM}}\\
\cite{CVZZ26} & TSP, arbitrary & $\Oh(2^k)$ & polynomial & yes\\
\textbf{Theorem~\ref{headline}} & TSP, arbitrary & $\Oh(1.993633^k)$ & polynomial & yes\\
\bottomrule
\end{tabularx}
\caption{Algorithms for TSP on $k$ cities ($n$ in the cited works).
``Arbitrary'' means signed integers in binary; $w_{\max}$ is the maximum
weight and can be exponential in the input length. The last column says
whether a result is unconditional. $^{\dagger}$\,Relies on
the unreviewed claimed refutations of the Exponential Time
Hypothesis~\cite{OpenAI26,Anthropic26}; $^{\ddagger}$\,relies
on~\cite{OpenAI26}; $^{\S}$\,by that manuscript's own argument. The exact subexponential bounds are quoted in the
text.}
\label{tab:compare}
\end{table}

\ssec{Problem and guarantees} The input is a directed multigraph on $k$ cities
(the parameter $n$ of the works we cite) with signed integer arc costs in
binary; arcs may be missing, parallel, or available only at specified time
steps. We minimize the cost of a Hamiltonian tour with its start in a
prescribed set; ordinary directed and undirected TSP are special cases. We
write $\Oh(F)$ for $F\cdot\poly(N+\conf)$ with $N$ the input bit length and
$\conf\ge1$ a confidence parameter, count bit operations and elementary
quantum gates, including the generation of every gate, and put $\chi=2$
classically and $\chi=1$ quantumly. Section~\ref{tour:access} gives the formal
model.

We first state a warm-up with a much smaller gain, which
Section~\ref{plan} proves in full; Theorem~\ref{headline} below is the main
result.

\begin{theorem}[Warm-up: one sample per interval]\label{main}
There are polynomial-space algorithms for weighted TSP with worst-case time
$\Oh(4^{ak})$ randomized classically and $\Oh(2^{ak})$ quantumly without qRAM,
where $a=0.99999955$. They always reject infeasible instances. On a feasible
instance they return an optimal tour with its original arc identifiers with
probability at least $1-2^{-\conf}$.
\end{theorem}

The algorithm applies one \emph{improvement step}, a construction that turns a
solver into a faster one, to a \emph{seed} solver made of $25$ levels of
balanced recursion (Lemma~\ref{seed}). The step cuts the tour into $497$
intervals and nests at most $249$ amplified searches above those of the seed.
Each search has a clock, an integer that fixes its number of repetitions
(Lemma~\ref{weak}): there are at most $246$ stage clocks (Lemma~\ref{raw}),
then the acceptance, completion and outer clocks (Section~\ref{join}). The polynomial hidden in $\Oh$ has
degree $O(t)$ for the number $t=497$ of intervals.

\begin{theorem}[Main result: overlapping blocks]\label{headline}
The same guarantees hold with $a=0.995399213$. In particular the worst-case
time bounds in polynomial space are
\[
  \begin{aligned}
    \Oh(4^{0.995399213 k})&\subseteq\Oh(3.974570^k)
          &&\text{randomized classical},\\
    \Oh(2^{0.995399213 k})&\subseteq\Oh(1.993633^k)
          &&\text{quantum without qRAM}.
  \end{aligned}
\]
\end{theorem}

Here the algorithm composes $m=27$ improvement steps over the same seed, each
on $t=9\cdot10^{8}$ intervals. A step nests at most $407{,}500{,}003$
amplified searches, and its outermost search has the fixed offset
$2^{116}t+256>7.47\cdot10^{43}$ bits, a constant factor
$2^{\chi(2^{116}t+256)/2}$ per step. The polynomial hidden in $\Oh$ has degree
$O(mt)$. The gain is asymptotic; we know of no practical crossover.

\subsection{Subexponential algorithms and the position of our result}

In October 2026 manuscripts by OpenAI~\cite{OpenAI26} and
Anthropic~\cite{Anthropic26} each claimed a deterministic algorithm that
counts the satisfying assignments of a 3-CNF formula on $n$ variables in time
$2^{o(n)}$, which would refute the Exponential Time Hypothesis. Both have Lean
formalizations; as of December 2026 neither has been peer reviewed, and an
examination by experts has been announced. Several manuscripts of December
2026 build on them. On $n$ vertices:
\begin{itemize}
\item Jabal Ameli, Mohrin, Nederlof and Wang~\cite[Theorem~1.2]{JMNW26} solve
TSP with nonnegative integer weights in binary, with constant probability, in
time $O^*(2^{O(n\log\log n/(\log n)^{1/36})})$, using a solver for sparse
constraint satisfaction (their Theorem~2.1) taken
from~\cite{OpenAI26,Anthropic26}. They do not discuss space.
\item Wu, Reichman and Itty~\cite[Theorem~1.1]{WRI26}, assuming the counting
algorithm of~\cite{OpenAI26}, solve asymmetric TSP by a randomized algorithm
in time $2^{O(n\log\log n/(\log n)^{1/8})}$ for real costs with unit-cost
arithmetic, times $B^{O(1)}$ for rational costs of total bit length $B$. It
uses $2^{o(n)}$ space (times $B^{O(1)}$ for rational costs). They write:
``We do not know whether ATSP with arbitrary costs can be solved in $2^{o(n)}$
time and polynomial space.''
\item Koana, Kumabe and Nederlof~\cite[Theorem~1.2]{KKN26} decide directed
Hamiltonicity, the unweighted problem, deterministically in time
$2^{O(n(\log\log n)^2/\sqrt{\log n})}$ and polynomial space, relying
on~\cite{OpenAI26,Anthropic26}. They give no algorithm for weighted TSP.
\item Gaspers~\cite[Theorem~65]{Gaspers26}, by his own argument through
constraint satisfaction problems over rings, computes the least weight of a Hamiltonian
cycle of a digraph with arc weights in $\{0,\ldots,W\}$ deterministically in
time $2^{O(n(\log\log n)^2/\sqrt{\log n})}\poly(W)$ and space
$\poly(n,\log W)$. The factor $\poly(W)$ can be exponential in the bit length
of the weights.
\end{itemize}

Table~\ref{tab:compare} compares these results with ours. Our theorems use polynomial space, allow arbitrary weights (signed integers in
binary) and are unconditional: their proofs are self-contained and do not depend on the
claimed refutations of the Exponential Time Hypothesis, on which the first
three results above rely. To our knowledge, as of December 2026,
Theorem~\ref{main} is the first polynomial-space algorithm for TSP with
arbitrary binary-encoded weights that runs in time $\Oh((4-\varepsilon)^k)$
for some $\varepsilon>0$. Weights matter here: Hamiltonicity is in time $\Oh(2^k)$ and
polynomial space by inclusion--exclusion (see~\cite[Section~1]{KKN26}). If the
claimed counting algorithms are correct, the time bounds
of~\cite{JMNW26,WRI26} are far below ours, and ours matter only for polynomial
space. We answer neither the question of Wu, Reichman and Itty nor that of
time $\Oh(2^k)$ in polynomial space~\cite{Woeginger04} (Problem~6 there
according to~\cite[Open Problem~1]{JANW26}).

\ssec{Quantum algorithms} For general graphs with arbitrary binary-encoded
weights, the best bound without qRAM that we know of is
$\Oh(2^k)$, the endpoint of~\cite[Theorem~2]{CVZZ26} described above. The faster algorithms, from
$\Oh(1.728^k)$~\cite{ABIKPV19} to
$\Oh(1.70961^k)$~\cite[Theorem~1]{Miyamoto26}, and the tradeoffs
of~\cite{CVZZ26,Dallant26} use exponential qRAM. An unreviewed
automated-research report of Senge~\cite[Section~10.10.4]{Senge26} claims time
$O^*(w\,1.6330^n)$ with polynomially many qubits and no qRAM for positive
integer weights of total $w$, and lists arbitrary weights as unchanged. Since
$w$ can be exponential in the input length, that bound is pseudo-polynomial;
the factor hidden in Theorem~\ref{headline} is polynomial in the input length.

\ssec{Other related work} With exponential space, the product of time and
space has been lowered from $3.9271^k$~\cite{KP10} to $3.1861^k$~\cite{JANW26}
(see also~\cite{DK26}), and Andoni, Dallant, Kozma and Yu~\cite[Theorem~1.2]{ADKY26} locate
the optimal base in that framework between $3.1818$ and $3.18184$. All keep
base four in polynomial space. Kozma and Tan~\cite{KT26} exploit a large
antichain to obtain a base below four in polynomial space for two poset
problems; the restrictions of one optimum that we use need have no such
antichain. For positive integer weights, algebraic techniques give time
$\Oh(2^kw_{\max})$ in polynomial space~\cite[Theorem~6.2]{LN10} and, for
undirected graphs, $\Oh(1.657^kw_{\rm tot})$~\cite{Bjorklund14}, where the
maximum weight $w_{\max}$ and the total weight $w_{\rm tot}$ can be
exponential in the bit length. Quantum backtracking gives sub-$2^k$ time in
polynomial space for undirected graphs of maximum degree at most
six~\cite{MLM17}.

\subsection{Technique}

\ssec{A canonical optimum} Cut the time steps of a tour into a constant number
$t$ of \emph{intervals} and enumerate the cities at their boundaries. Each
other city must be assigned to one interval. The set assigned to an interval
is its \emph{mask}, and an interval is optimized separately on its mask. The
\emph{key}~\eqref{eq:key} is one integer with the total cost in its high bits
and the masks in its low bits. It is a sum over intervals, so its unique
minimizer, the \emph{canonical assignment}, has the \emph{restriction
property}: on any set of intervals it is the canonical assignment of the union
of their masks. One smaller solve on such a union thus recovers each of its
masks (Lemma~\ref{key}). The canonical masks are the \emph{true} masks.

\ssec{Reports instead of guesses} Choose slightly more than half of the
intervals as the right side; each is a \emph{row}. The \emph{cut} splits the
cities into the union of the left masks and the union of the right masks.
Balanced recursion guesses the cut and solves both sides. We solve the smaller
left side and must then shorten the right solve. A \emph{report} for a row is
a candidate mask read off from the solution of a random smaller subproblem; it
is the true mask whenever the subproblem is a union of true masks. A
\emph{prefix} is an ordered list of intervals whose true masks we have
obtained. Only subproblems that reproduce the prefix are kept. This need not
make a true report more likely for every prefix, but for some prefix and some
size of the subproblem the cost of the prefix is balanced by the probability
of a true report (Lemma~\ref{stop}). The algorithm enumerates the ordered
prefixes and samples the masks; it never consults the unknown optimum.

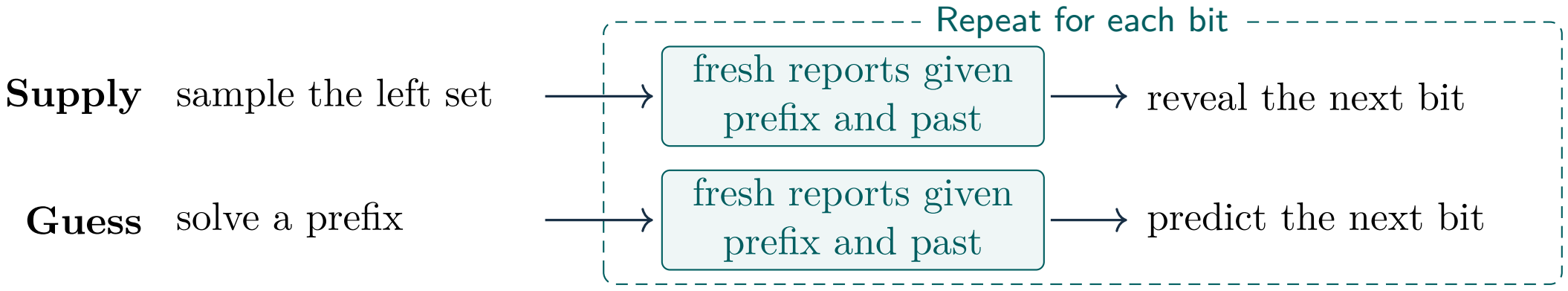
\begin{figure}[ht]
\centering
\begin{tikzpicture}[x=1cm,y=1cm,font=\small]
\node[anchor=east,font=\small\bfseries] at (0,1.10) {Supply};
\node[anchor=east,font=\small\bfseries] at (0,0) {Guess};
\draw[teal,densely dashed,rounded corners=3pt] (3.97,-.57) rectangle (12.50,1.76);
\node[fill=white,text=teal,font=\footnotesize\sffamily] at (8.23,1.76) {Repeat for each bit};
\foreach \y/\pre/\post in {1.10/{sample the left set}/{reveal the next bit},0/{solve a prefix}/{predict the next bit}} {
  \node[anchor=west] at (.03,\y) {\pre}; \node[anchor=west] at (8.67,\y) {\post};
  \draw[->,semithick,color=ink] (3.45,\y)--(4.41,\y); \draw[->,semithick,color=ink] (7.95,\y)--(8.63,\y);
  \node[align=center,text=teal,fill=sky,draw=teal,rounded corners=2pt,
        minimum width=3.40cm,inner sep=2pt] at (6.19,\y) {fresh reports given\\prefix and past};}
\end{tikzpicture}
\caption{Two orders of one experiment on the same prefix. Given the same past,
the fresh reports have the same law in both. Given the respective correct
starts, a history $h$ of probability $\mu_h$ in Supply occurs together with
the correct cut word in Guess with probability $\mu_h\pi_h$, where $\pi_h$ is
the product of the probabilities of predicting each true bit along $h$.}
\label{fig:history}
\end{figure}

\ssec{Two orders of one experiment} After the prefix, the \emph{cut word} has
one bit per remaining city, one if the city lies on the right. At each bit we
draw a fresh report per row, a \emph{pilot}, which steers the decision and is
never used as an answer. The \emph{history} $h$ lists all pilots. The order
\emph{Supply} samples the left union, solves it, and reveals each bit after
its pilots. The order \emph{Guess} obtains the prefix from a smaller solve and
predicts each bit from its pilots (Figure~\ref{fig:history}): ``right'' with
probability $3/4$ if some pilot contains the city, and $1/2$ otherwise. If a
pilot of some row contains a city of the left, the correct prediction is twice
as expensive. Supply, which knows the bit, then doubles the weight of every
report of that row without the city, among them its true mask. A different
update handles a city on the right. On every history, either the cut word is
cheap to predict or a weighted draw recovers the true mask of some row with
increased probability. One randomized attempt, a \emph{trial}, mixes both
orders by a fair bit and pays for both; only the analysis decides which to
count.

\ssec{Rates} A solver on $K$ labels (cities, after padding) has \emph{rate}
$\alpha$ if its trials take time $\Oh(2^{\chi\alpha K})$ in polynomial space.
If a trial succeeds with probability $2^{-q}$, a search with $O(2^{\chi q/2})$
repetitions finds a success; the integer $q$ is its \emph{clock}
(Lemma~\ref{weak}). Let $R>1/2$ be the fraction of labels on the right. Up to
explicit allowances, an improvement step turns rate $\alpha$ into
$(1-R)\alpha+Q/2$: a trial costs one solve of the left side and loses $Q<1$
bits of probability per label. For Theorem~\ref{main} we recover one of $250$
rows and solve the other $249$ together (Section~\ref{plan}). Recovering a
\emph{block} of rows raises $R$ and gives Theorem~\ref{headline}
(Section~\ref{sec:overview}).

\ssec{Organization} Section~\ref{sec:principle} states the principle shared
with two companion papers. Sections~\ref{tour:access}--\ref{sec:seed} give the
model, the key, the search with a clock and the seed. Section~\ref{plan}
proves Theorem~\ref{main} in full, independently of all later parameters.
Section~\ref{sec:overview} outlines the proof of Theorem~\ref{headline}, which
is in the appendices: Appendices~\ref{model:sec}--\ref{ledger:sec} give the
block construction, Appendices~\ref{parameters:check}
and~\ref{enclosure:sec} its arithmetic, and Appendix~\ref{finite:sec} the
final rate. Section~\ref{scope} says what was checked by machine. In the
companions' notation, \cite{companionSteiner} uses the same canonical
assignment and prefix, with orders \emph{prediction} and \emph{covering}.
The companion~\cite{companionInfo} abstracts one decision: rows are
\emph{sources}, the cut word is the \emph{status}, Supply is a
\emph{selector}, Guess a \emph{guesser}, and a clock $\lceil cr\rceil$ is a
\emph{cap} $c_i=cr/n$ whose call count $2^{\chi nc_i/2}$ uses our $\chi$.

\section{A general principle}\label{sec:principle}

Theorems~\ref{main} and~\ref{headline} are one instance of a principle that
we state as a hypothesis. It is not a theorem, we do not claim it in general,
and no proof here depends on it.

\begin{hypothesis}[Sampling below balanced recursion]
Let an optimization problem on $K$ labels be solved by \emph{balanced
recursion over a cut}: a level splits the instance into two halves by guessing
the $K$ bits of the cut, a search at clock $K$. The levels then cost
$K+K/2+\cdots=2K$ bits and the time is $\Oh(2^{\chi K})$, two bits of exponent
per label classically and one quantumly. Suppose the problem has a
\emph{canonical additive restriction}: a tie-broken optimum is the minimizer
of one integer that is a sum over the parts of the instance. This optimum
restricted to any union of parts is then the canonical optimum of that
union, and solving such a union recovers its parts. Then sampled
sub-solutions (\emph{reports}) can supply or predict part of the cut for less
than the cost of guessing it, and the problem has a polynomial-space algorithm
with time $\Oh(2^{\chi aK})$ for a constant $a<1$.
\end{hypothesis}

Two instances are proved.
\begin{itemize}
\item \emph{TSP (this paper).} The parts are the intervals of a tour. The
integer is the key~\eqref{eq:key}; Lemma~\ref{key} gives its restriction
property~\ref{key:restriction} and computes it by one run
value~\ref{key:run}. Reports are masks of sampled subproblems
(Lemma~\ref{raw}). They are reweighted multiplicatively along a history. In the
warm-up, on every history either the prediction of the cut or the recovery of
one row gains enough (Lemma~\ref{joinlemma}). The main result recovers a
selected block of rows instead, on accurate histories
(Proposition~\ref{completion:trial} in Appendix~\ref{completion:sec}).
\item \emph{Steiner Tree and Set Cover}~\cite{companionSteiner}. An optimal
tree is cut into small pieces, which are grouped into positions; the parts are
these positions, the integer is the canonical integer of that paper, and its
restriction lemma is the same statement. The mechanism differs: a dichotomy
between exact prediction and covering under one schedule fixed before
sampling, with no multiplicative weights. Set Cover reduces to Steiner Tree.
\end{itemize}

Each instance needs its own sampling analysis: that reports are true with
nearly break-even probability after a suitable prefix, and that a history on which prediction is expensive
makes recovery cheap. The companion~\cite{companionInfo} studies the limits of
trading selection against guessing in an abstract model. Its memory lower
bound concerns a different relation and does not apply to these algorithms,
which need only a marginal gain on one row, or on one selected block of rows
in the main result.

\section{Assigning labels to intervals}\label{tour:access}

\ssec{Model}
\begin{defn}[Instance and guarantee]\label{def:instance}\label{def:guarantee}
A \defterm{weighted TSP instance} has $k\ge1$ cities, a set of allowed start
cities and an explicit list of arcs, each with an identifier, a tail, a head,
a signed binary integer cost and the time steps in $\{1,\ldots,k\}$ at which
it is available. Arcs may be missing or parallel, and an undirected edge
stands for both orientations. The \defterm{input length} is $N$ bits. A
\defterm{tour} is an ordering $v_1,\ldots,v_k$ of the cities with $v_1$ an
allowed start and arcs $a_\tau$ from $v_\tau$ to $v_{\tau+1}$ available at
time~$\tau$ for $1\le\tau\le k$, where $v_{k+1}=v_1$; its cost is the sum of
the $k$ arc costs, including the closing arc $a_k$. An instance with a tour is
\defterm{feasible}. An algorithm \defterm{solves weighted TSP} if, given an
instance and an integer confidence parameter $\conf\ge1$, it always reports
infeasibility on an infeasible instance, outputs only tours of the instance,
by their arc identifiers, and on a feasible instance outputs a tour of minimum
cost with probability at least $1-2^{-\conf}$.
\end{defn}

\begin{defn}[Cost, $\Oh$ and $\chi$]\label{def:classical}\label{def:quantum}\label{def:ostar}
A classical algorithm is a randomized machine with random access at polynomial
cost per step; its \defterm{time} is its number of bit operations, including
address arithmetic, and its \defterm{space} its number of work bits. A quantum
algorithm is such a machine, the \defterm{host}, emitting one at a time
Hadamard, $X$, $Z$, controlled-$X$ and Toffoli gates on wires it names; the
sequence may depend on the input and on public data
(Definition~\ref{def:public}), never on the content of a quantum register. A sign or
an XOR controlled by several wires is exact in this gate set: Toffoli gates
compute the conjunction of the controls on clean work, one $Z$ or
controlled-$X$ acts, and the Toffoli gates are undone; we never control a
Hadamard gate. Its
time is the number of gates plus the host's bit operations, including those
generating inverses and disabled slots, and its space the peak number of
qubits plus host work bits. There is no qRAM: a read at an address in
superposition is a reversible scan over all addresses. Geometric routing and
fault tolerance lie outside this model. We write $\Oh(F)$ for
$F\cdot(N+\conf)^{c}$, where $c$ depends only on the fixed constants of a
construction, and put $\chi=2$ classically and $\chi=1$ quantumly: a
probability loss of $q$ bits costs $O(2^{\chi q/2})$ repetitions
(Lemma~\ref{weak}).
\end{defn}

\ssec{Labeled runs} We model a tour by a layered path so that one call on
fewer labels can solve a collection of intervals even when gaps separate them.

\begin{defn}[Labeled run]\label{def:run}
A \defterm{labeled run} on $K$ labels has lists of states for the layers
$0,\ldots,K$, of allowed endpoint pairs and of transitions, each naming a
\defterm{time step} $\tau\in\{1,\ldots,K\}$, states of layers $\tau-1$ and
$\tau$, the label it consumes and a signed binary integer cost. A
\defterm{solution} is a path from layer $0$ to layer $K$ consuming every label
exactly once, with an allowed endpoint pair; for $K=0$ it is an allowed pair
of equal endpoints. Its \defterm{witness} lists the indices of its
transitions, distinguishing parallel copies, and its \defterm{primary cost} is
the sum of their costs. The \defterm{value} of the run is the minimum primary
cost, or a reserved \defterm{sentinel} if there is no solution. A signed
integer \defterm{threshold} $T$ is \defterm{feasible} if some solution has
primary cost at most $T$.
\end{defn}

If the list has fewer than $K$ transitions we reject before expanding layers,
so $K\le N$ thereafter. We handle tours on $k\le2$ cities directly under the
given closing convention, and otherwise reject instances with fewer than $k$
listed arcs before enumerating starts. For each allowed start city $v$,
consume $v$ first for free. At time step $i\ge2$ consume the arriving city via
an arc at time $i-1$. At time step $k$ pair that arc with a closing arc to
$v$ at time $k$, adding their costs and retaining both indices. Include only
available choices. This polynomial construction on $K=k$ labels preserves
costs in both directions. Take the cheapest verified tour, reporting
infeasibility if none is returned. We use the desired confidence $\conf$ at
each start: on a feasible instance it suffices to succeed at one fixed start
admitting a global optimum.

\ssec{Canonical assignments} Cut the time steps into $t$ consecutive
\defterm{intervals} of prescribed positive lengths, numbered from one like the
labels. A \defterm{boundary description} names the boundary states of all
intervals, including the endpoints. Enumerate the $N^{O(t)}$ descriptions,
polynomially many for fixed $t$, checking legality, and fix one. Choose an
integer $C_0\ge0$ bounding absolute transition costs after any pairing and add
$C_0$ per time step. Every real path now costs between zero and $2KC_0$. For
interval $i$ and a \defterm{mask} $Y$, a label set of its prescribed size, let
$\mathsf c_i(Y)$ be the minimum shifted cost between its boundaries using
exactly $Y$, or the \defterm{penalty} $C_{\rm pen}=2KC_0+1$ if no such path
exists.

Given a set $S$ of intervals and a label set $U$ of their total length,
partition $U$ into masks $Y_i$ of the prescribed sizes to minimize the
\defterm{key}
\begin{equation}\label{eq:key}
   2^{tK}\sum_{i\in S}\mathsf c_i(Y_i)
    +\sum_{i\in S}\sum_{u\in Y_i}2^{(t-i)K+u-1}.
\end{equation}
The low $tK$ bits distinguish all tuples, so the minimizing assignment is
unique even with penalties. We call it the \defterm{canonical assignment} of
$(S,U)$.

\Needspace{5\baselineskip}
\begin{lemma}[Canonical key]\label{key}
Fix a boundary description, a set $S$ of intervals and a set $U$ of $K'$
labels, their total length.
\begin{enumerate}[label=\textup{(\roman*)}]
\item\label{key:restriction} \textup{(Restriction property.)} If $(Y_i)_{i\in
S}$ is the canonical assignment of $(S,U)$ and $S'\subseteq S$, then
$(Y_i)_{i\in S'}$ is that of $(S',\bigcup_{i\in S'}Y_i)$.
\item\label{key:run} The value of an explicit labeled run on $K'$ labels is
the minimum of \eqref{eq:key}, taken as zero for empty $S$; its low $tK$ bits
list the canonical masks.
\end{enumerate}
\end{lemma}
\begin{proof}
\ref{key:restriction} With the same penalty and bit positions, any better
assignment of the restriction would improve the key of $(S,U)$ by exactly the
same difference.

\ref{key:run} Decide whether a transition is kept at its original time step:
it must lie in a chosen interval, consume a label of $U$ and respect the
prescribed ends. Then concatenate the chosen intervals in order as the
consecutive layers $1,\ldots,K'$ of the run, each kept transition retaining
its original index, hence its arc identifiers; the bits added below use the
original interval and label numbers. Identify each exit with the
next entrance, resetting across gaps for free. Give each interval a
\defterm{chain}, a private alternative path of the same length sharing only
its ends. Allow every label of $U$ on every chain step. At length one these
alternatives are parallel transitions. Charge $2^{tK}$ times the shifted cost
on real transitions, or $2^{tK}C_{\rm pen}$ on entry to a chain and zero
thereafter. Add the bit of \eqref{eq:key} on \emph{every} transition. Renumber
$U$ only for consumption. For fixed masks the intervals are independent. In
each, a chain always works and any real path is cheaper. Reserve the padded
parent list and $K'^2$ chain records. Sums need
$O(tK+\log_2(t+1)+\log_2(C_{\rm pen}+1))$ bits. Undo child shifts, padding and
internal index fields (Lemma~\ref{seed}) before reading the key.
\end{proof}

For an original threshold $T_0$, reject $T_0+KC_0<0$ and compare the shifted
primary sum with $\min(T_0+KC_0,C_{\rm pen}-1)$. This excludes all penalties
introduced here. Chains inherited from a parent are genuine transitions of the
child. At a feasible threshold some description admits a real solution within
the bound, so its full canonical assignment does too.

\section{Search with a public clock}\label{clock}

\begin{defn}[Public data; preparation]\label{def:public}\label{def:prep}
A quantity is \defterm{public} if it is a function of the input lengths, the
fixed constants and the choices the host fixes or enumerates classically; so
are all clocks and \defterm{capacities}, the upper bounds on list lengths, bit
widths and numbers of calls. A \defterm{preparation} acts on read-only
\defterm{controls} and on work registers that start at zero: classically a
randomized procedure, quantumly a unitary $\mathcal U$ generated by the host,
with inverse generated gate by gate in reverse order. It leaves a
\defterm{flag} bit, raised on success, and its \defterm{records}, the retained
contents of the work registers, kept until the enclosing inverse. All
probabilities are for a fixed basis value of the controls.
\end{defn}

\begin{lemma}[Weak amplification]\label{weak}
Suppose a preparation raises its flag with probability $p$. For a public
integer $q\ge0$, the \defterm{clock}, we can raise the flag with probability
at least $\min\{1,2^q p\}/8$, preserving the conditional law of all original
successful records when $p>0$. Zero stays zero. This takes $O(2^{\chi q/2})$
preparations or inverses with polynomial overhead per use for polynomial-size
registers and $q\le\poly(N)$.
\end{lemma}
\begin{proof}
Classically take the first success among $2^q$ independent runs, recycling
failures. Every successful record gains the same geometric factor. The success
probability is at least $1-\exp(-2^q p)$, enough by concavity on $2^q
p\in[0,1]$ and monotonicity thereafter.

Quantumly let $S_f,S_0$ negate flagged vectors and the local zero vector,
respectively. Write $p=\sin^2\phi$, $0\le\phi\le\pi/2$. In the plane of the
normalized good and bad projections of $\mathcal U|0\rangle$, applying
$-\mathcal U S_0\mathcal U^\dagger S_f$ a total of $i$ times gives signed good
coordinate $\sin((2i+1)\phi)$~\cite{bhmt}. The endpoints $p=0,1$ are invariant
in probability. Prepare a fair bit and an independent uniform count $0\le
i<n_{\rm it}=2^{1+\lceil q/2\rceil}$. The bit chooses between no iterations
and $i$ iterations. Retain both choices. Each branch scales the same good
projection, proving the conditional law at the fixed controls.

For $p\ge1/2$ the idle branch suffices. For $0<p<1/2$ the random branch has
mean, by telescoping the cosines,
\[
 \frac1{n_{\rm it}}\sum_{i=0}^{n_{\rm it}-1}\sin^2((2i+1)\phi)
   =\frac12-\frac{\sin(4n_{\rm it}\phi)}{4n_{\rm it}\sin(2\phi)} .
\]
This is at least $1/4$ if $n_{\rm it}\sin(2\phi)\ge1$. Otherwise
$\sin(2\phi)\ge4\phi/\pi$ gives $2n_{\rm it}\phi<\pi/2$. The upper half of the
counts have angles in $[n_{\rm it}\phi,\pi/2]$. Using $\sin x\ge2x/\pi$ there
gives at least $n_{\rm it}^2\phi^2/\pi^2\ge 2^q p/8$ including the fair
choice.
\end{proof}

\ssec{Circuit and storage} A \defterm{tick} is one of the $n_{\rm it}$
iterations of a clock ($2^q$ runs classically), \defterm{active} if the fair
bit selects iterations and its index is below the sampled count. We emit every
tick, applying $S_f$, $S_0$ and the overall minus sign only on active ticks:
these are signs controlled by the reversibly computed activity bit
(Definition~\ref{def:quantum}). We run $\mathcal U^\dagger$ and $\mathcal U$
unconditionally around $S_0$ so they cancel on inactive ticks; no preparation
is ever controlled as a whole.
The zero test includes every wire prepared inside $\mathcal U$, even inner
count choices. Exclude only the read-only controls and the current
amplification's choice bit and count. Uncompute and reuse comparison and sign
scratch. Nested counters emit gates in either direction with polynomial work
per gate, without storing the iterates. We implement indexed reads by scanning
fixed addresses, including reads of input lists and earlier records.
Reversible Boolean computations copy their results and reverse. A
\defterm{padded rank} among $m\ge1$ objects uses $\lceil\log_2 m\rceil$ fair
bits and fails on overflow, giving each object probability at least $1/(2m)$.
For subsets, scan the labels, splitting the ranks by binomial counts for
inclusion and exclusion. All this arithmetic and its reversal cost polynomial
work.

Fix the capacities. A \defterm{slot} is a reserved fixed-size subcircuit, with
its registers and clocks, for one call at one public size. For a size chosen
in superposition run the polynomial list of slots and select by a scan,
retaining the records. On malformed controls use legal \defterm{dummy data} of
the same shape and \defterm{disable} the outputs: the slot runs but reports
failure. Conjoin successive tests with the previous flag. A failure stays
failed unless explicitly mapped to an ordinary report. Conditioning on a flag
may reweight the external controls.

\section{Using a solver inside a search}\label{sec:seed}

\begin{defn}[Trial; solver at rate $\alpha$]\label{def:solver}
A \defterm{trial} is one unamplified run of a preparation with a flag; inside
an outer clock it is an \defterm{amplified trial}. A \defterm{solver at rate}
$\alpha$ assigns to every labeled run on $K$ labels and every threshold $T$ a
public list of $(N+\conf)^{O(1)}$ amplified trials, again called trials, with
the following properties. \emph{Cost:} every trial and, quantumly, its
inverse take time $\Oh(2^{\chi\alpha K})$ and polynomial space at
all controls, whether or not $T$ is feasible. \emph{Completeness:} if $T$ is
feasible, some trial raises its flag with probability at least $1/16$.
\emph{Soundness:} a flag is raised only with a witness checked on fresh work
registers after all amplification: its transitions are listed, occur at their
time steps, join at their states, consume every label once, end at an allowed
pair and have primary cost at most $T$, so there is no false positive.
\emph{Form:} quantumly, a trial is a unitary preparation with unchanged inputs
and a computational-basis flag.
\end{defn}

For interval masks the check verifies the partition and recovers minimum real
paths on each interval by Lemma~\ref{seed} below, rejecting missing paths. At
the tour root it includes the closing pair. Thus even a faulty value call
cannot produce a false positive. Paths tied at a key may give different
witnesses, all with the same primary cost.

\ssec{From thresholds to values} Start with inclusive bounds $[\underline
T,\overline T]=[-KC_0,KC_0]$ and use $n_{\rm bis}=\lceil\log_2(\overline
T-\underline T+1)\rceil$ tests at $T_{\rm mid}=\lfloor(\underline T+\overline
T)/2\rfloor$. On success set $\overline T=T_{\rm mid}$, otherwise set
$\underline T=T_{\rm mid}+1$. Test $\overline T$ afresh and return the checked
witness and its cost or the sentinel. Even if a miss gives $\underline
T=\overline T+1$, subsequent tests stay in range. Allow space for that extra
unit and the sentinel.

With no misses the interval containing the optimum shrinks to a singleton in
$n_{\rm bis}$ steps. For each of the $n_{\rm test}=n_{\rm bis}+1$ tests take
the first success in $16(\conf+\lceil\log_2(n_{\rm test}+1)\rceil)$
independent \defterm{passes} through the list. Given any past, a feasible
threshold is missed with probability at most $2^{-\conf}/n_{\rm test}$, since
$(15/16)^{16}<1/2$. Thus with probability at least $1-2^{-\conf}$ a feasible
input yields an optimum. Infeasibility always gives the sentinel. Quantumly
keep all trials and decisions in fresh registers without measuring, padding to
public lengths. Later tests read earlier records only as controls, so the same
probability calculation applies.

\ssec{Coherent values} Let $\mathcal V$ be this computation at confidence
$2\omega+4$. A \defterm{value call} XORs the value of a smaller run into a
disjoint target: the \defterm{ideal} call $\mathcal X_*$ XORs the exact
answer, and the \defterm{physical} call is $\mathcal V^\dagger\mathcal
X\mathcal V$, where $\mathcal X$ XORs the computed answer. In a conditional
call only $\mathcal X$ is controlled: $\mathcal V$ and $\mathcal V^\dagger$
run unconditionally and cancel when it is off. A trial is ideal or
physical according to its calls.

\begin{propx}[Conversion]\label{prop:conversion}
Let one full amplified trial, including its fresh witness check, contain at
most a public number $1\le\nslot\le2^{\poly(N)}$ of slots of value calls,
reversed and disabled slots included, and let
$\omega=\lceil\log_2\nslot\rceil+10$. Suppose child scratch lies in a separate
\defterm{bank} of work registers, which all operations other than value calls
leave alone or use in diagonal zero tests preserving its zero subspace. Then
the ideal and physical probabilities of any event differ by at most $2^{-10}$;
in particular, ideal success at least $1/8$ gives physical success above
$1/16$.
\end{propx}
\begin{proof}
Let $\Pi_{\rm ok}$ be the projection onto a correct value or sentinel and
$\Pi_{\rm clean}$ the projection onto clean private work. Then $\|(I-\Pi_{\rm
ok})\mathcal V\Pi_{\rm clean}\|\le2^{-\omega-2}$ even with an arbitrary
reference, by orthogonality of unchanged inputs. The calls $\mathcal X$ and
$\mathcal X_*$ agree on $\Pi_{\rm ok}$ for every target, and $\mathcal V$
commutes with $\mathcal X_*$. Hence the implemented involution satisfies
\[
  \|(\mathcal V^\dagger\mathcal X\mathcal V-\mathcal X_*)\Pi_{\rm clean}\|
    =\|(\mathcal X-\mathcal X_*)\mathcal V\Pi_{\rm clean}\|
    \le 2^{-\omega-1}.
\]
Ideal calls change only their targets. Thus, by the hypothesis on the bank,
every ideal initial segment of the trial has clean call scratch even at
inverse slots, and physical remaining segments preserve norm even on dirty
work. Telescoping with these segments costs at most
$\nslot2^{-\omega-1}\le2^{-11}$ in norm, changing any event probability by at
most $2^{-10}$. Classically use fresh child coins and couple until the first
wrong value, with conditional error at most $2^{-\omega}$ per call. The
comparison applies to the whole trial, without dividing by any inner flag
probability.
\end{proof}

To obtain $\nslot$ before expanding child calls, sum over the public branches,
multiplying counts at each clock $q$ by $2^{\lceil q/2\rceil+5}$ quantumly or
$2^{q+1}$ classically. This bound sets precision only. Charge time at each
slot's actual padded size. \defterm{The conversion} is the passage from
threshold trials to values and, by Proposition~\ref{prop:conversion}, to
physical calls.

\begin{lemma}\label{seed}
There is a run solver at rate $\alpha=1.0000001$ in both models. A
deterministic reversible verifier finds and checks an optimum or certifies
infeasibility on $K'$ prescribed labels and fixed endpoints in
$2^{3K'}\poly(N)$ time and polynomial space.
\end{lemma}
\begin{proof}
For a list of capacity $n_{\rm list}$, reserve $n_{\rm low}$ low bits
comprising one \defterm{index field} of $\lceil\log_2(n_{\rm list}+1)\rceil$
bits per time step. Multiply costs by $2^{n_{\rm low}}$ and add each
transition index in the field of its step, giving the \defterm{augmented
cost}. Keep these fields fixed in all smaller solves. They add without
carries, so the augmented cost decodes a path. A primary bound $T$ becomes
$2^{n_{\rm low}}T+2^{n_{\rm low}}-1$. Take the least power of two $n_{\rm st}$
covering the largest state list and one polynomial bound $\bar n_{\rm test}$
on tests in any single bisection including the final test and all low-order
fields.

For the verifier, through length $K_{\rm dp}=\lceil\log_2(16n_{\rm st}\bar
n_{\rm test})\rceil$ use subset dynamic programming. For each used subset and
last state, minimize over incoming transitions deleting the last label. The
whole table and computation are polynomial there, including reversible scans.
At greater lengths bisect the augmented value. For each test enumerate a
middle state and a first-half label subset, splitting lengths as evenly as
possible. On valid splits compute both child values, increment a reversible
counter if both exist and their sum passes, then undo both. A nonzero count
means success. Each counter needs $K'+\log_2 n_{\rm st}+1$ bits. Retain the
counters through bisection, copy the answer and reverse. Reuse the deeper
bank. With this reversal, each split takes at most eight child calls per test.

With polynomial local work absorbed in the leaf bound, the cost is at most
$16n_{\rm st}\bar n_{\rm test}2^{K'}$ times the larger child bound. For
$K'>K_{\rm dp}$ put $n_{\rm lev}=\lceil\log_2(K'/K_{\rm dp})\rceil$. Internal
lengths along a path sum to at most $2K'+n_{\rm lev}$ by rounding up each
halving. Also $n_{\rm lev}K_{\rm dp}\le K'$ since $n_{\rm lev}\le2^{n_{\rm
lev}-1}$. This gives the claimed time as $2^{n_{\rm lev}}$ is polynomial.

For each allowed endpoint pair the faster \defterm{seed} appends the index
fields once. Use 25 balanced divisions or stop at length one, with the
verifier at the leaves. On $K'$ labels guess a middle state by padded rank and
the first label half by $K'$ fair bits. Reject invalid sizes. Obtain both
child values. Mark a split if they decode to valid paths whose sum passes the
threshold. After amplification, recheck the split, transition indices and
augmented sum on fresh work. This takes polynomial time. Only the leaves of
the seed use the deterministic optimizer. A feasible path determines a split
whose two minima sum to at most its cost. Thus ideal success has probability
at least $2^{-K'}/n_{\rm st}$ at any feasible threshold. Use clock $K'+\log_2
n_{\rm st}$ and the conversion. Up to polynomial factors we pay half the
internal lengths and at most three times the last length in units of $\chi$
binary exponents, giving
\[
   \frac K2\sum_{j=0}^{24}2^{-j}+\frac{3K}{2^{25}}+O(1)
   =(1+2/2^{25})K+O(1)\le\alpha K+O(1).
\]
We may also charge the seed at rate $1.000001$. At fixed \defterm{composition
depth}, the number of solvers nested by value calls, the child lists,
confidence parameters and retained records have polynomial size, also after
any fixed number of further applications of the conversion. All constructions
in this paper have depth $m+25$, for $m\le27$ improvement steps.
\end{proof}

\section{One sample per interval}\label{plan}

We prove Theorem~\ref{main} by one improvement step over the seed solver of
Lemma~\ref{seed}, at rate $\alpha=1.0000001$. The step cuts the run into 497
intervals, 250 on the right, and recovers one before the right solve.

We first analyze the \defterm{ideal trial}, in which every value call returns
the exact value, at a feasible threshold. For $K<2^{21}$ we can enumerate paths
in polynomial time since the number of layers is bounded. Otherwise put
\[
  \thatz=499.9995,\qquad r=\lfloor K/\thatz\rfloor,\qquad \that=K/r,
  \qquad M=250,\qquad D=247 .
\]
All decimals in this section are exact rationals. We have $r\ge4194$ and
$\thatz\le\that<\thatz(1+1/r)<500.12$. Cut the run into $M+D-1=496$
\defterm{ordinary} intervals of length $r$ and a last interval of length
$K-496r$. A \defterm{position} is the index of an interval. Fix a
\defterm{favorable} boundary description, one attained by an optimum. Its
canonical masks from~\eqref{eq:key} are the \defterm{true} masks $E_i$.

Enumerate all ordered lists of $j<D$ distinct ordinary positions. Such a list
is a \defterm{prefix}, ordered as its masks will be revealed; it is
\defterm{true} when it carries the masks $E_i$. Its positions need not be
consecutive. The first $M$ unused ordinary positions form the \defterm{right
side}; each is a \defterm{row}. This leaves $K-250r$ labels on the
left, including the prefix and the last interval. Nested counters enumerate.

The \defterm{cut} splits the labels into the union of the left masks and the
union of the right masks. Given the prefix masks, the \defterm{cut word} $y$
has one bit per remaining label in increasing order, with a one for membership
on the right. A trial mixes two \defterm{orders} by a fair bit. In both, each
row supplies at each bit one \defterm{pilot}: a report drawn only to steer the
prediction and never committed.

\panel{
\textbf{Supply.} Choose the left union by padded rank and solve its key. This
supplies the prefix masks and the entire cut word. Reveal each bit after
drawing its pilots.

\smallskip
\textbf{Guess.} Obtain the prefix masks from one smaller solve. Predict each
bit using its pilots. Solve the remaining left positions on the labels
predicted zero.
}

In either order we use the history of pilots and bits to recover one right
mask, then solve the other $249$ rows together. This drops the exponent of the
right solve from $250\chi\alpha r$ to $249\chi\alpha r$. We spend almost all of
the difference on a search at clock $\lceil cr\rceil$, where $c=1.999$ is the
\defterm{completion charge}.

\ssec{Where the strict saving occurs} The left side has $K-250r$ labels, fewer
than $K/2$ up to rounding. Both orders, including the search for a row, will
fit into the cost of this shorter solve, so a success probability of
$2^{-K}/\poly(K)$ suffices. But sampling a true row may cost \emph{more} than
$cr$ bits of probability. We bound the excess by $r\delta+516$ bits, where
$\delta\le1/4$ is the deficit of Lemma~\ref{stop}. The pilots must cover the
$r\delta$ term in one of the two orders; the outer search absorbs the rest.

\ssec{Choosing a prefix for the analysis} Let $A$ be a prefix of length $j$; we
also write $A$ for its set of positions. For a width $j\le\ell\le D$ and each
$\ell$-set $S\supseteq A$ of ordinary positions, count the $\ell r$-sets of
labels for which the canonical assignment on $S$ reproduces $E_i$ for every
$i\in A$. Write $N^{\max}_\ell(A)$ for the maximum count over $S$; it depends
only on the set of positions of $A$. The \defterm{price} is
\[
 p_\ell(A)=\frac{\log_2\binom K{\ell r}-\log_2N^{\max}_\ell(A)}r,\qquad
 \dmax=1/4,\qquad s_j=\pos{50-j}/200,
\]
where $\pos x=\max(x,0)$. Thus $rp_\ell(A)$ is the cost in bits of obtaining
these masks from the best such $S$. The restriction property (Lemma~\ref{key})
gives $1\le N^{\max}_\ell(A)\le\binom K{\ell r}$, so $0\le p_\ell(A)\le\that$.
All prices of the empty prefix vanish. The \defterm{thresholds} are $Q_0=0$ and
$Q_{j+1}=Q_j+c+s_j$.

\begin{lemma}\label{stop}
There is a prefix $A$ of length $j<D$ whose initial segments $A^{(z)}$ of
length $z$ satisfy
\[
 p_\ell(A^{(z)})\ge Q_z\qquad(0\le z\le j,\ z\le\ell\le D).
\]
Write $A+i$ for $A$ with a position $i$ appended. Every unused ordinary
position $i$ has a \defterm{blocking width} $j<\ell\le D$ with
$p_\ell(A+i)<Q_{j+1}$. For $p_0=\min_{j<\ell\le D}p_\ell(A)$ and the
\defterm{deficit} $\delta=\pos{Q_{j+1}-p_0-c}$ we have
\begin{equation}\label{eq:pay}
  0\le\delta\le\dmax,\qquad
  \delta>0\ \Longrightarrow\ p_0+250\delta\le62.5+j .
\end{equation}
\end{lemma}
\begin{proof}
Extend the list while some extension meets all its thresholds. Since
$Q_D=247c+6.375=500.128>\that$, we stop before $D$, which gives the blocking
widths. Now $p_0\ge Q_j$ implies $\delta\le s_j\le\dmax$. If $\delta>0$ then
$j<50$ and $\delta=Q_j+s_j-p_0$, so $p_0+250\delta\le Q_j+250s_j$. The latter
starts at $62.5$ and increases by $c+s_j-250/200<1$ while $j<50$.
\end{proof}

Fix this \defterm{stopped prefix} $A$ for the analysis. The algorithm takes
none of the true masks, counts, prices or blocking widths as input.

\subsection{Obtaining the prefix and sampling a row}\label{prefix}

In Guess choose $\ell$ with eight fair bits and $S$ with a 496-bit
characteristic vector. Require $j<\ell\le D$, $|S|=\ell$ and $A\subseteq S$.
Choose an $\ell r$-set of labels by padded rank and solve its key on $S$. Keep
the masks on $A$. A minimizing $\ell$ for $p_0$ and a maximizing $S$ for
$N^{\max}_\ell(A)$ give the true prefix with probability at least
$2^{-505-rp_0}$, including the guesses and rank padding. Only widths $j<\ell\le
D$ have solve slots. Invalid choices fail.

The blocking width of a row makes its true mask relatively likely among solves
reproducing the prefix. Reproducing the entire prefix at once could itself be
expensive. We therefore test it one mask at a time, repeating the smaller
solves more.

\begin{lemma}[Raw report]\label{raw}
A \defterm{report} for a row is an $r$-set, a candidate for its mask, or the
\defterm{empty report}. Given prefix masks, we can sample a report for each row
$i$ in time $\Oh(2^{\chi r\rawc})$, where $\rawc=249\alpha-\dmax/2$. Call it a
\defterm{raw report} and write $P_i$ for its law. For the true prefix we have
\[
 P_i(E_i)\ge 2^{-516-r(c+\delta)} .
\]
\end{lemma}
\begin{proof}
Choose $\ell$ with eight bits and a set $I$ of positions with 496 bits. Require
$j<\ell\le D$, $I\cap A=\varnothing$, $i\in I$ and $|I|=\ell-j$. Put $S=A\cup
I$ and $\ell_z=\ell-j+z$. Choose $(\ell-j)r$ extra labels $Z$ outside the
supplied prefix masks by padded rank. We \defterm{screen} $Z$ in
\defterm{stages}. Stage zero tests rank validity. Stage $z=1,\ldots,j$ solves
on $I\cup A^{(z)}$ using $Z$ and the supplied masks on $A^{(z)}$, and requires
the canonical assignment to reproduce all $z$ masks. By restriction, passing a
stage implies passing all earlier ones. Finally solve on $S$ to read row $i$,
even if $j=0$. Failures and invalid choices give the empty report.

\ssec{Counting survivors} Take the true prefix, a blocking width $\ell$ for $i$
and a maximizing $S$ for $N^{\max}_\ell(A+i)$. Let $n_z$ count the extra sets
surviving stage $z$, and $n^+$ those surviving stage $j$ and returning $E_i$.
All counts are positive by restriction. Removing the true prefix masks from the
favorable full label sets gives a bijection for $n^+$. At each stage adjoining
the prescribed masks is injective. Hence
\begin{align*}
 n^+&=N^{\max}_\ell(A+i)>\tbinom K{\ell r}2^{-rQ_{j+1}},\\
 n_j&\le N^{\max}_\ell(A)\le\tbinom K{\ell r}2^{-rp_0},\\
 n_z&\le N^{\max}_{\ell_z}(A^{(z)})\le\tbinom K{\ell_zr}2^{-rQ_z}\qquad(z<j).
\end{align*}

\ssec{Amplifying the stages} At each stage $z=1,\ldots,j$ conjoin the new test
with the preceding flag and apply Lemma~\ref{weak} to the whole preparation of
$Z$ and the tests so far. Hold the prefix, $\ell$ and $S$ fixed. The stage
clock is $\ctar z-\ctar{z+1}+3$, where
\[
 \ctar z=\lceil 2r(\rawc-\alpha\ell_z)\rceil\quad(1\le z\le j),\qquad \ctar{j+1}=0 .
\]
These are nonnegative since $\rawc\ge247\alpha$. The clocks from $z$ onward sum
to $\ctar z+3(j-z+1)$. Thus the solve on $\ell_zr$ labels, including all its
repetitions and inverses, fits the stated time. The rank preparation and final
read fit as well. For superposed widths give each $j<\ell\le D$ a fixed slot
for its entire chain and final read. Use legal dummy inputs for invalid
controls and disable their outputs. Select the report reversibly, keeping the
other records. This charges the maximum combined cost over widths, avoiding
separate maxima for solve size and repetitions.

Let $\flagp_z$ be the probability of survival after stage $z$. Conditional on
survival, $Z$ stays uniform among the $n_z$ possibilities because the tests are
deterministic and amplification preserves this law. Thus $\flagp_0\ge1/2$ and,
by Lemma~\ref{weak},
\[
 \frac{\flagp_z}{n_z}\ge
 \min\left\{\frac1{8n_z},
    2^{\ctar z-\ctar{z+1}}\frac{\flagp_{z-1}}{n_{z-1}}\right\}\qquad(1\le z\le j).
\]
It follows that $\flagp_j/n_j$ is at least one eighth of the minimum of $1/n_j$
and the terms $2^{\ctar{z+1}}/n_z$ for $0\le z<j$. For $j=0$ only the first
term occurs.

\ssec{Bounding all earlier stages} At these choices of $\ell,I$ the probability
of returning $E_i$ is $n^+\flagp_j/n_j$. Multiply the minimum by $n^+$. The
first term gives at least $2^{-r(c+\delta)}$ by definition of $\delta$. For
every earlier term we show the stronger bound $2^{-rc}$. Put
$m=j-z=\ell-\ell_z\ge1$. Since $\ell\le247$, $\ctar{z+1}/r\ge
2\alpha(1+m)-\dmax$. Substituting the counts and expanding $Q_{j+1}-Q_z$, it
suffices to prove
\begin{equation}\label{fee}
 \dmax+\sum_{a=z}^j s_a
 \le 2\alpha+(2\alpha-c)m+\frac{\log_2\binom K{\ell r}-\log_2\binom K{\ell_zr}}{r}.
\end{equation}
For $\ell_zr\le\nu<\ell r$ the ratio $(K-\nu)/(\nu+1)$ is at least one. Use
$\ln x\ge 2(x-1)/(x+1)$ for $x\ge1$ by differentiation, and $\ln 2<0.7$ by the
exponential series. Summing over these ratios gives
\[
 \frac{\log_2\binom K{\ell r}-\log_2\binom K{\ell_zr}}{r}
 \ge \frac{20}7 m\,\frac{\that-2\ell+m}{\that+1/r}
 \ge .034m+.0057m^2
\]
by the bounds on $\that,r,\ell$. For $m\le50$, starting the sum at zero bounds
the left side of~\eqref{fee} by $.5+.2475m-.0025m^2$. Subtracting this from
$2+.034m+.0057m^2$ gives a positive quadratic with negative discriminant. For
$m\ge50$ the left side is at most $6.625$, which also suffices. The 504 bits
for $\ell,I$ and the factor eight for survival fit the claimed constant.
\end{proof}

\subsection{Predicting the cut}\label{pilot}

The completion clock $\lceil cr\rceil$ covers $cr$ bits of the cost in
Lemma~\ref{raw}, leaving a factor $2^{-r\delta}$ up to a constant. The pilots
either raise the probability of a true report or predict the cut well enough
to absorb this loss.

Fix the prefix masks. Index the outside labels by $1,\ldots,n$ with $n=K-jr$.
On the true prefix $y$ is the true cut word. Each of its $250r$ ones has a
unique \defterm{owner}, the row whose true mask contains that label. The
algorithm never needs the owner to predict a bit.

Let $\wcap{}=2^{\lceil r/4\rceil}$ be the \defterm{cap}. Each row $i$ keeps a
\defterm{weight} $V_i(Y)$, initially one, for every report $Y$, including the
empty report. A report \defterm{hits} a label if its mask contains it. At each
label $u$:
\begin{enumerate}
\item Draw a pilot from each row independently given the past, with law
$P_i(Y)V_i(Y)/\bar V_i$ where $\bar V_i=\EE_{P_i}V_i$. Write $x_i$ for the bit
indicating whether the pilot of row $i$ hits $u$.
\item Supply takes $\bit=y_u$ from its known cut word. Guess draws $\bit$ from
a \defterm{coin}: $\bit=1$ with probability $1/2$ if all $x_i=0$, and $3/4$
otherwise.
\item For a candidate report $Y$ in row $i$ with bit $x_Y=\ind_{\{u\in Y\}}$,
use the multiplier
\[
 F_i(x_Y)=
 \begin{cases}
  1+x_i-x_Y & \bit=0,\\
  1+\dfrac{13}{64}(x_Y-x_i) & \bit=1,\ x_{i'}=0\text{ for all }i'\ne i,\\
  1 & \text{otherwise}.
 \end{cases}
\]
Update $V_i'(Y)=1+\min\{\wcap{},V_i(Y)F_i(x_Y)\}$. The update \defterm{clips}
when the minimum is $\wcap{}$.
\end{enumerate}
The weights are thus updated multiplicatively. At a true zero, even one pilot
hit cuts the probability of a correct guess from $1/2$ to $1/4$. Each row that
hits gives its true report the compensating factor $F_i(0)=2$. At a one the
update compares the candidate to the pilot only if all other rows miss.

All multipliers are nonnegative. After $u$ bits each weight lies in
$[1,\wcap{}+1]$ and is a multiple of $64^{-u}$. To evaluate a single weight we
replay the stored pilot bits and cut word on that report. The numerator uses
$O(K)$ bits. We never store a table of weights or compute $\bar V_i$.

\ssec{Drawing a pilot} Accept a fresh raw report $Y$ with probability
$V_i(Y)/(2\wcap{})$ by a binary rank comparison, allowing accepted empty
reports. Apply Lemma~\ref{weak} with clock $\lceil r/4\rceil+1$. Since $\bar
V_i\ge1$ the flag has probability at least $1/8$, and the conditional law is
the required weighted law. Write $\bitlen K=\lceil\log_2(K+1)\rceil$. Take the
first success among $8(10+\bitlen K)$ fresh \defterm{attempts}. The probability
of failure at any past is at most $1/(1000(K+1))$ since $(7/8)^8<1/2$. A
failure ends the trial. The time per pilot is $\Oh(2^{\chi r(\rawc+\dmax/2)})$.

\subsection{Prediction and recovery on the same history}\label{weights}

Consider Supply given the true left union, first drawing pilots directly from
their weighted laws. A \defterm{history} $h$ lists all pilot reports. Write
$x(u)$ for the vector of their bits at label $u$. Replay the weights along $h$
with the true cut word $y$. Let $V_i^*(Y)$ be the \defterm{peak weight} of
report $Y$, its maximum over the history including its initial weight. We can
track it during replay. Put
\[
 C_K=1000(K+1)^2,\quad V^*_h=\max_i V_i^*(E_i),\quad
 \pi_h=\prod_{u=1}^{n}\Pr[\text{Guess coin gives }y_u\mid x(u)].
\]
We evaluate each coin along the history with the true earlier bits. To recover
a row we will weight its reports by their peaks. A large peak for a true report
helps only if we can control the average peak used to normalize the draw.

\begin{lemma}\label{mean}
Under this Supply law, with probability at least $3/4$ every row satisfies
$\EE_{P_i}V_i^*\le C_K$.
\end{lemma}
\begin{proof}
Condition on the past and the other rows' current pilots. Draw a second
independent sample from row $i$'s weighted law and let $x'_i$ be its bit. The
bits $x_i,x'_i$ are exchangeable. In Supply the bit $\bit=y_u$ is the fixed
true bit, and the event that no other row hits is fixed as well. Thus
$F_i(x'_i)$ has conditional mean one in every branch. The second sample
represents the raw expectation weighted by $V_i$, so clipping gives
\[
 \EE[\bar V_i'\mid\text{past}]
 \le 1+\bar V_i\,\EE[F_i(x'_i)\mid\text{past}]=1+\bar V_i .
\]
After $u$ bits the mean of $\bar V_i$ is at most $u+1$. Bounding each peak by
the sum over times gives $\EE_h\EE_{P_i}V_i^*\le(K+1)^2$. Apply Markov's
inequality and sum over the 250 rows.
\end{proof}

\Needspace{6\baselineskip}
\begin{lemma}\label{product}
For every history, with weights replayed on the true cut word, either $V^*_h\ge
2^{r\dmax}$ or $\pi_h\,(V^*_h)^{250}\ge 2^{-K+(j+62.5)r}$.
\end{lemma}
\begin{proof}
If a true report reaches $\wcap{}$ the first alternative holds. Otherwise no
true report was clipped. At a label $u$ let $\pi_{h,u}$ be the coin probability
of the true bit $y_u$ and $F_{\rm true}$ the product of the multipliers on all
true reports. At a zero, $\pi_{h,u}F_{\rm true}\ge 1/2$ since any pilot hit
gives a factor two. At a one we obtain the following values.
\begin{center}
\begin{tabular}{@{}lccc@{}}
\toprule
Pilot hits & $\pi_{h,u}$ & $F_{\rm true}$ & $\pi_{h,u}F_{\rm true}$\\
\midrule
None & $1/2$ & $77/64$ & $77/128$\\
Exactly one, in a wrong row & $3/4$ & $51/64$ & $153/256$\\
Only the owner, or at least two & $3/4$ & $1$ & $3/4$\\
\bottomrule
\end{tabular}
\end{center}
The smallest entry in the last column exceeds $2^{-3/4}$ since
$8\cdot153^4>256^4$. Multiply over all labels. Each final true weight dominates
its product of multipliers and is at most $V^*_h$. The $250r$ ones save a
quarter bit each, leaving $n-250r/4=K-(j+62.5)r$ bits.
\end{proof}

\ssec{Probability of a history} Write $\mu_h$ for the Supply probability of $h$
just analyzed and $\mu'_h$ for its probability with finite attempts, both given
the true left union. At each draw taking the first success multiplies the
required pilot law by the probability that some attempt succeeds. There are at
most $250K$ draws, so $\mu'_h\ge(3/4)\mu_h$ for each $h$. In Guess, given the
true prefix, the \emph{joint} probability of $h$ and the true cut word is exactly
\[
  \mu'_h\pi_h .
\]
Indeed, after the same past reports and correct past bits both orders use identical fresh
pilot laws with identical failure probabilities. Guess also has to choose the correct next
bit. Multiplying these conditional probabilities proves the identity without conditioning on
future guesses. In the quantum implementation the visible records are retained on orthogonal
wires and used only as controls for later draws.

\subsection{Recovering a row and completing the assignment}\label{join}

Require a cut word of weight $250r$ and a consistent left assignment. Keep the
left answer fixed. The pilots need not agree with the cut word. Choose a fresh
row by eight fair bits, failing on overflow. Holding the row and history fixed,
accept a fresh raw report $Y$ with probability $V_i^*(Y)/(2\wcap{})$ and
amplify with clock $\lceil r/4\rceil+1$. Include the empty report in this
amplification. Only afterwards require an $r$-set contained in the right union.
Solve the remaining right positions on the remaining labels. Check the
partition and the threshold using the verifier of Lemma~\ref{seed} on every
interval. This is the \defterm{completion}. Amplify all of it, starting with
the fresh row choice, at the completion clock $\lceil cr\rceil$.

Fix true preceding choices and a \defterm{good} history, one satisfying the
bound of Lemma~\ref{mean}. The chance before the completion clock of choosing a
row attaining $V^*_h$ and drawing its true report is at least
\[
 \frac1{256}\cdot\frac18\cdot\frac{2^{-516-r(c+\delta)}\,V^*_h}{C_K} .
\]
Indeed, the peak acceptance clock succeeds with probability at least $1/8$, and
the weighted law divides by the raw mean peak, at most $C_K$. By restriction
all residual solves then give the true masks, so the checks pass.
Lemma~\ref{weak} gives completion probability at least
\[
 \frac{2^{-530}}{C_K}\min\{1,2^{-r\delta}V^*_h\} .
\]
Thus the peak only needs to cover $r\delta$ bits. If it falls short, Guess covers the difference.

\begin{lemma}\label{joinlemma}
For every history,
\[
 (2^{-K}+2^{-rp_0}\pi_h)\min\{1,2^{-r\delta}V^*_h\}\ge 2^{-K}.
\]
\end{lemma}
\begin{proof}
If $V^*_h\ge2^{r\delta}$, Supply alone suffices. Otherwise $\delta>0$ since
$V^*_h\ge1$, and $V^*_h<2^{r\dmax}$ by~\eqref{eq:pay}. Apply
Lemma~\ref{product} and~\eqref{eq:pay} to obtain
\begin{align*}
 2^{-rp_0}\pi_h(2^{-r\delta}V^*_h)
 &\ge 2^{-rp_0}\pi_h(2^{-r\delta}V^*_h)^{250}\\
 &\ge 2^{-K+r(j+62.5-p_0-250\delta)}\ge 2^{-K}.
\end{align*}
\end{proof}

\ssec{Outer amplification} The true initial choice has probability at least
$2^{-512-K}$ in Supply, by padded rank, and $2^{-512-rp_0}$ in Guess. Let
$\mathcal G$ be the set of good histories. The joint law and
Lemma~\ref{joinlemma} give
\begin{align*}
 \Pr[\text{trial succeeds}]
 &\ge \frac{2^{-1042}}{2C_K}\sum_{h\in\mathcal G}
 \mu'_h(2^{-K}+2^{-rp_0}\pi_h)\min\{1,2^{-r\delta}V^*_h\}\\
 &\ge \frac12\cdot\frac34\cdot\frac34\cdot\frac{2^{-1042-K}}{C_K}.
\end{align*}
The two factors $3/4$ account for pilot availability and the probability of a
good history. The algorithm never tests which history is good. Apply
Lemma~\ref{weak} to the full trial at the outer clock
\[
 q_{\rm out}=K+1054+2\bitlen K .
\]
Since $C_K\le2^{10}(K+1)^2$, multiplying the bound by $2^{q_{\rm out}}$ gives
at least $9/8$. Thus the ideal trial succeeds with probability at least $1/8$.

\subsection{Time, space and verification}\label{ledger}

\begin{proof}[Proof of Theorem~\ref{main}]
A \defterm{charge} $\xi$ means time $\Oh(2^{\chi r\xi})$, suppressing $O(1/r)$
from rounding clocks at bounded nesting depth.
\begin{center}
\begin{tabular}{@{}ll@{}}
\toprule
Operation & Charge before the outer clock\\
\midrule
Prefix acquisition & $\le247\alpha$\\
Raw report with all stage clocks & $\rawc=249\alpha-\dmax/2$\\
Pilots and fresh peak acceptance & $\rawc+\dmax/2=249\alpha$\\
Left solve in either order & $\le\alpha(\that-250)$\\
Right solve after one row & $249\alpha$\\
Checking all masks & $\le3\max(1,\that-496)$\\
Completion including its clock & $249\alpha+c/2$\\
\bottomrule
\end{tabular}
\end{center}
The longest interval has fewer than $4.12r$ labels. Check cut word length and
weight before the remaining left solve, row size and containment before the
$249r$-label right solve, and the partition before interval checks. Use legal
dummy inputs in disabled slots. The completion clock does not repeat the left
solve or the pilots. Everything through completion fits $\alpha(\that-250)$
since $c/2=.9995\le\alpha(\that-499)$. After the outer clock the binary
exponent divided by $\chi$, up to polynomial factors, is at most
\begin{align*}
 K/2+\alpha(K-250r)
 &\le K\bigl(1/2+\alpha(1-250/\thatz)\bigr)+250\alpha\\
 &< .99999955K+250\alpha .
\end{align*}
With $\thatz=999999/2000$, the coefficient of $K$ falls short of $.99999955$ by
exactly $1/1818180000000$.

We keep polynomially many fresh pilot and attempt records. The stage clocks
have depth at most 246. Each tick uses a preparation or its inverse including
inner records, with repetitions charged by the suffix sums in Lemma~\ref{raw}.
No tick stores previous iterates. Together with Section~\ref{sec:seed} this
bounds workspace and classical generation, including scans, arithmetic and its
reversal, controls and confidence registers.

The \defterm{physical trial} replaces the ideal value calls throughout the
amplified trial by the conversion of Section~\ref{sec:seed}. The event compared
includes both the flag and a successful fresh check. Recheck the partition,
recompute interval minima with fixed transition index fields and reject missing
paths. Check the original IDs, their times, closure and signed sum. Tied minima
may give different IDs, all with the same sum and threshold decision. Return
the checked IDs. The polynomial list over descriptions and prefixes contains
the favorable trial, whose success remains above $1/16$. Every accepted witness
certifies its threshold. Bisection and the reduction of
Section~\ref{tour:access} give the theorem.
\end{proof}

\section{The stronger rates: overview}\label{sec:overview}

Section~\ref{plan} recovers one row of $250$, so the right side holds barely
more than half of the labels and the rate falls only to $0.99999955$. This
section states what the appendices add to reach Theorem~\ref{headline}. All
proofs are in Appendices~\ref{model:sec}--\ref{finite:sec}; nothing up to
Section~\ref{plan} depends on them.

\ssec{Blocks} Let $M$ of $t$ intervals lie on the right, a fraction
$R=M/t>1/2$ of the labels. As in the introduction, a trial that costs one left
solve and succeeds with probability $2^{-QK-o(K)}$ turns rate $\alpha$ into
$(1-R)\alpha+Q/2+o(1)$~\eqref{eq:improvement}, and guessing the right union
costs at most $KH(R)$ bits for the binary entropy $H$. The map
$\alpha\mapsto(1-R)\alpha+Q/2$ has the fixed point $Q/(2R)$, which is why
increasing $R$ is valuable. Section~\ref{plan} traded an improvement in the
probability of one true mask against a reduction in the cost of predicting the
cut. To shorten the right problem by a larger fraction of the labels we
recover a \emph{block}, a set of at least two right positions, together.
Increasing $R$ thus shortens the left solve but demands a larger recovered
block, which tightens both the budget for recovering it and the accuracy
required of the predictor. Many blocks are possible; each report serves
several overlapping blocks, and one predictor is trained against all of them.

\begin{theorem}[Power mean]\label{opening:tour}
For the labeled runs of Section~\ref{tour:access}, and hence for
weighted TSP, the guarantees of Theorem~\ref{main} hold at rate
$.995448$. This gives time $\Oh(3.97484^k)$ classically and
$\Oh(1.9937^k)$ quantumly for tours.
\end{theorem}

The proof composes $m=10$ improvement steps, each an application of
Proposition~\ref{completion:trial} of Appendix~\ref{completion:sec} to the
solver of the preceding step, over the $25$ levels of the seed of
Lemma~\ref{seed}. A step cuts the run into $t=32000$ intervals, $M=16073$ of
them on the right. Its subproblems span at most a fraction $d=.454$ of the
intervals, so its prefixes have fewer than $dt=14528$ of them and it nests at
most $dt+3=14531$ amplifications; its outer clock has offset
$80t+\lceil\log_2(K+1)\rceil+128$. The other two schedules of
Appendix~\ref{parameters:sec} use $m=10$, $t=18000$ and $m=14$, $t=8000$; they
show the cost of using fewer positions.

\ssec{Where the proof is} Appendix~\ref{model:sec} states what one improvement
step must achieve, and Appendix~\ref{parameters:sec} fixes the three schedules
of parameters; Table~\ref{tab:notation} there lists the symbols.
Appendix~\ref{screens:sec} finds a prefix that is cheap to acquire and samples
a report for each right position. Appendix~\ref{power:sec} bounds the cost of
predicting one bit of the cut from blocks, Appendix~\ref{scores:sec} learns
the weights of the reports, and Appendix~\ref{completion:sec} recovers a block
and assembles the trial. Appendix~\ref{ledger:sec} iterates the step and
counts time and space. Appendices~\ref{parameters:check}
and~\ref{enclosure:sec} hold the rational arithmetic.

\ssec{From Theorem~\ref{opening:tour} to Theorem~\ref{headline}}
Appendix~\ref{finite:sec} proves Theorem~\ref{headline} by the same search
with a sharper bound on the cost of predicting a bit. The bound now depends on
the fraction of the right side that a block covers. The predictions from
single reports and from whole blocks are combined by a linear mixture of
their losses, whose coefficient is updated by projected gradient steps. This
improves the permissible value of $R$. Each changed lemma is restated there in
full as a primed statement, and Table~\ref{tab:appC} lists every replacement. Theorem~\ref{finite:tour} gives four schedules; the
last has rate below $.99539930$ and already gives both rounded bases of
Theorem~\ref{headline}. Corollary~\ref{precision:bound} tightens the per-label
error bounds and gives the exponent $a=.995399213$, with $t=9\cdot10^{8}$
positions, $M=452073003$ of them on the right, and $m=27$ improvement steps.
The proof of Theorem~\ref{headline} follows that of the corollary in
Appendix~\ref{precision:sec}.

\ssec{Composition depth} Every construction has constant composition depth
$m+25$ (Lemma~\ref{seed}): $35$, $35$ and $39$ for the three schedules of
Theorem~\ref{opening:tour}, and $52$ for Theorem~\ref{headline}. One
improvement step nests at most $dt+3$ clocks: fewer than $dt$ stage clocks as
in Lemma~\ref{raw}, then one clock for a weighted draw, one for passing from
individual to block weights, the completion clock and the outer clock. None of
these numbers depends on $k$, $K$ or $N$. Beyond its rate, a level multiplies
the time of its child calls by a polynomial in $N+\conf$, so at constant depth
the factor hidden in $\Oh$ is a polynomial of degree $O(mt)$
(Appendix~\ref{ledger:sec}).

\section{Limits and verification}\label{scope}

The gain is tiny: Theorem~\ref{headline} lowers the exponent by under half a percent, and
the polynomial hidden in $\Oh$ has degree $O(mt)$, $mt>2\cdot10^{10}$. The algorithms are
randomized with bounded error: verification excludes infeasible witnesses but cannot certify
optimality. That guarantee comes from the probability bound for a fixed optimum, and nothing
deterministic follows. See~\cite{companionInfo} for limits of the mechanism and the
introduction for the subexponential results of 2026.

Appendices~\ref{parameters:check}, \ref{enclosure:sec} and~\ref{finite:checks} specify the
parameter certificates, including the directions in which logarithms are rounded. The supplementary checker \texttt{verify.py} uses integer and
rational arithmetic. It checks the inequalities for the one-sample construction and the nine
schedules of the block constructions. It does not simulate the search.

\ssec{What has been verified in Lean} For the one-sample construction the formal development
defines weighted TSP instances, tours and optima, and proves that the output distribution of the ideal algorithm meets the guarantee of Theorem~\ref{main}: it never outputs a non-tour, reports infeasibility with certainty, and returns an optimal tour with probability at least $1-2^{-\conf}$. This covers tie handling, the two orders of observation, optimal witnesses, bisection and selection across starts. Amplification enters only through its effect on probabilities, in a classical first-success version and a quantum version; no classical machine and no running time are part of this statement. The
principal declaration is \term{Solo.Window.Road.finite\_correctness}. It uses exact optimum values for smaller runs, so the recursion and the seed are not part of the formal statement, and below $2^{21}$ cities the formal law is exhaustive search. Its list of choices permits extra incidence choices, a fixed
factor, with all those bits zero for the trial used here. A separate theorem,
\term{Solo.Time.both\_bounds}, bounds a cost recurrence for $K\ge2^{21}$ with a supplied allowance for local work. The recurrence is written as a definition in the formal development; that the algorithm obeys it is proved in this paper and not in Lean. The 282 Lean modules (about 1,800 theorems and 800 definitions; 5,060 kernel declarations including automatically generated ones) were independently
rebuilt and replayed with \texttt{leanchecker} and Lean4Lean, depending only on the axioms
\term{propext}, \term{Classical.choice} and \term{Quot.sound}.

The finite circuit of \term{Solo.Pulse.finite\_circuit} demonstrates realizability of the ideal quantum law at fixed positive input dimensions and a specified tie rule, counting qubits, Hadamard gates and calls to signs of arbitrary Boolean predicates. It can expand truth tables and lose the
exponential saving. Further lemmas implement a supplied Boolean circuit reversibly and
control the error of replacing ideal value calls under explicit clean-work and accuracy
hypotheses. The efficient generation, composition, time and space analysis of the actual
recursive circuits use the arguments in this paper. The block constructions are proved on
paper. We make no claim of end-to-end formal verification of either complexity bound: no time or space bound of Theorem~\ref{main} or Theorem~\ref{headline} is a Lean theorem, and nothing about the block constructions is formalized.

\ssec{AI disclosure} The idea of the method is the author's. Under the author's
direction, OpenAI language models generated the proofs and wrote the code and Lean proofs, and
helped to draft the manuscript. Anthropic's Claude was used for an independent review of
every proof section and literature checks. The Lean supplement and
\texttt{verify.py} verify the finite statements and arithmetic inequalities listed above; all
other proofs are on paper. The author checked the proofs, wrote the paper together with these
systems and accepts full responsibility for its correctness and for the accuracy of its
citations.

\clearpage
\appendix
\section{From one interval to a block}\label{model:sec}

Appendices~\ref{model:sec}--\ref{ledger:sec} prove Theorem~\ref{opening:tour},
stated in Section~\ref{sec:overview}, where the roadmap is. This appendix states what one
improvement step must achieve. A \emph{block} is a set of at least two right positions,
recovered together.

\subsection{The cost of one improvement}

Suppose we already have a solver of rate $\alpha$. Fix an integer $t$ and round the positive
number of labels up to a multiple $K=tr$ of $t$, adding fewer than $t$ forced zero-cost time
steps on new labels, each preserving the final state. We use $K$ for this padded length until
returning the answer. Split the run into $t$ \emph{positions}, intervals of $r$ consecutive
time steps, and enumerate their boundary states as before. A set of positions has \emph{mass}
equal to its size divided by $t$.

The $M$ right positions, the \emph{rows}, have mass $R=M/t>1/2$. Suppose a trial,
including the acquisition of the cut and all necessary checks, takes time
$\Oh(2^{\chi\alpha(1-R)K})$ and succeeds with probability at least $2^{-QK-o(K)}$.
Then a search at this probability would give rate
\begin{equation}\label{eq:improvement}
       (1-R)\alpha+Q/2+o(1).
\end{equation}
We will use an explicit \emph{allowance} for the last term. Choosing the right union without
any information costs at most $KH(R)$ bits, where $H(x)=-x\log_2x-(1-x)\log_2(1-x)$, with
$0\log_20=0$, is binary entropy. With $Q$ just above $H(R)$, the rate \eqref{eq:improvement}
is below one for $\alpha$ close to one. The work is to meet both premises at once.

\ssec{Recovery budget}
Solving all right positions would cost rate $\alpha R$. If a block
of mass $P$ is supplied, the residual call costs $\alpha(R-P)$.
The \emph{recovery budget} for finding the block is therefore
\[
             2\alpha\bigl(P-(2R-1)\bigr)K
\]
bits of amplification. It covers the whole completion, including the residual call.
Any remaining loss in the probability of finding the block has to come out of the $QK$
bits available for finding the cut.

\ssec{Access and prediction}
A \emph{window} is a subproblem on a set of positions and as many labels as they consume.
We generate reports by \emph{screening}: sampled windows are tested for consistency with a
supplied \emph{prefix}, an ordered list of positions with their masks, as in
Section~\ref{prefix}. The cost of a raw true block can exceed the recovery budget by
$\delta PK$ bits, apart from constants. A stopping argument produces a favorable prefix,
a bound on its acquisition cost and this single \emph{deficit} $\delta$. The updated
distribution of reports then pays back part of the deficit, and a one-bit inequality bounds
the cost of predicting the cut by the amount paid back.
Proposition~\ref{completion:trial} combines the two bounds.

We keep the names Supply and Guess for the two orders of the experiment. The right positions
need no prescribed time order. All calls use the fixed penalty and tie rule of \eqref{eq:key}.
The solver starts with the same threshold interface as in Section~\ref{sec:seed}.
We analyze exact value calls first. Symbols are as in Table~\ref{tab:notation}.

\section{A reproducible choice of parameters}\label{parameters:sec}

This appendix fixes the parameters of an improvement step and lists the inequalities
\eqref{parameters:clock} and~\eqref{parameters:line} that the later appendices use; it
proves nothing, and Appendices~\ref{parameters:check} and~\ref{enclosure:sec} verify these
inequalities. We need a threshold for the price of acquiring the left prefix and a budget for producing
reports on the right. A steeper threshold makes a long prefix rarer but can make an individual
report less likely to be useful. A \emph{schedule} is one complete set of parameters with all
data derived from it. The following three schedules solve the resulting inequalities; the last
two show the cost of using fewer positions.
\begin{center}
\begin{tabular}{rrrrrr}
\toprule
\(t\)&\(M\)&\(a\)&Steps&\(q(d)-\overline{H(d)}>\)&Final rate \(<\)\\
\midrule
32000&16073&.995448&10&.00011386&.995447529\\
18000& 9041&.995455&10&.00004985&.995454449\\
 8000& 4018&.995506&14&.00043570&.995505878\\
\bottomrule
\end{tabular}
\end{center}
Here \(a\) is a floor on the input rate \(\alpha\) of an improvement step, and the
\emph{surplus} \(q(d)-\overline{H(d)}\), with \(\overline{H(d)}\) a certified upper bound on
\(H(d)\), is the margin by which the prefix is forced to stop. We start with \(1.000001\), use
\(\alpha\in[a,1.001]\) throughout and stop as soon as the certified output falls below \(a\).
The implementation uses fixed rational data. A reader interested in the search can use the
following specifications directly and return to the verification in Appendix~\ref{parameters:check}.

\ssec{Two groups of windows}
Write
\[
 \begin{aligned}
 h&=1/t,& R&=M/t,& b&=2a,& g&=2R-1,\\
 d&=.454,& x_0&=.18,& \xp&=.13,& \slope&=.06,\\
 L&=2.88539,& Q&=1-L(R-1/2)^2 .
 \end{aligned}
\]
All decimals are exact rationals. In particular \(L\) is the rational \(288539/100000\),
chosen with \(L\ln2<2\); it is not \(2/\ln2\). We have \(H(R)\le Q\) since
\(H''(w)=-1/(w(1-w)\ln 2)\le-2L\). Table~\ref{tab:notation} lists the symbols.
A prefix of length \(j\) has mass \(x=jh\) and a window of width \(\ell\) has mass
\(w=\ell h\), with \(x\le w\le d\). Such a pair belongs to one of two \emph{groups}, each with
a maximum window mass \(d_G\) and a \emph{quota} \(Z_G\), the least mass of right positions
required in a group that is used:
\[
   d_1=.400,\quad Z_1=.094,\qquad d_2=d,\quad Z_2=R-d-4h
\]
(superseded in Appendix~\ref{finite:windows}, see Table~\ref{tab:appC}).
Use group 1 if \(x<x_0\) and \(w\le d_1\), and group 2 otherwise.
All cut points and quotas are integer multiples of \(h\).
We have \(0<Z_2<Z_1<1-x_0-R,\ Z_1+Z_2<R\) and \(d<1-R\).

\begin{table}[t]\centering\footnotesize
\caption{Symbols of Appendices~\ref{parameters:sec}--\ref{ledger:sec} and the constants changed in
Appendix~\ref{finite:sec}. An entry spanning columns is common to them. All decimals are
exact rationals ($L=288539/100000$); only the surplus and final-rate columns of the
schedule tables are one-sided certified bounds.}\label{tab:notation}
\begin{tabularx}{\linewidth}{@{}Xlll@{}}
\toprule
Symbol and meaning & Theorem~\ref{opening:tour} & Theorem~\ref{finite:tour} & Corollary~\ref{precision:bound}\\
\midrule
\(t,M,a,m\): positions, rows, rate floor, improvement steps & table above & \multicolumn{2}{l}{tables in the statements}\\
\(h,R,b,g,Q\) & \multicolumn{3}{l}{\(1/t,\ M/t,\ 2a,\ 2R-1,\ 1-L(R-1/2)^2\ge H(R)\)}\\
\(C,d\): cells per unit mass, maximum window mass & \(500,\ .454\) & \multicolumn{2}{l}{per schedule, \(d\) a multiple of \(1/C\)}\\
\(d_1,d_2\); \(\slope,L\): group maxima; group-1 slope, curvature & \multicolumn{3}{l}{\(.4,\ d\); \(.06,\ 2.88539\)}\\
\(x_0,\xp\): cut points & \(.18,\ .13\) & \multicolumn{2}{l}{\(.18,\ .13\) rounded to multiples of \(1/C\)}\\
\(Z_1,Z_2\): quotas (in Appendix~\ref{finite:sec} they set only \(\rawr\); the quota is \(P_Gt\)) & \(.094,\ R-d-4h\) & \multicolumn{2}{l}{\(h\lfloor.094/h\rfloor,\ R-d-(h/b)(b+\Omega_2+6h)\)}\\
\(\mu,\nu\): tangent slope, intercept & \(\mu\le32\), \(0\le\nu\le2\) & \multicolumn{2}{l}{\(\mu\le8\), \(0<\nu<2\)}\\
\(\beta,J,\sigma\): reward factor, surcharge, discount & \(\beta<1.05\), \(\sigma<.035\) & \multicolumn{2}{l}{\(\beta<1.08\), \(\sigma<.045\)}\\
\(\delta,s\): deficit, slope excess; upper bound & \(1.035\) & \multicolumn{2}{l}{\(1.045\)}\\
\(\scr{1}\): constant in \eqref{screens:slack} & \(.34^2/(4L)\) & \multicolumn{2}{l}{\(.35^2/(4L)\)}\\
\(\Omega_1,\Omega_2\): cap exponents per label & \(3,\ 3\) & \multicolumn{2}{l}{\(3\), and \(1.81<\Omega_2<3\) per cell}\\
\(\rawr\): raw budget & \(\alpha(R-Z_G)-3h/2\) & \multicolumn{2}{l}{\(\alpha(R-Z_G)-\Omega_Gh/2\)}\\
constant in the raw law \eqref{screens:raw} & \(40\) (the proof gives \(32\)) & \(56\) & \(64\)\\
\(\wcap{i}\): cap on an individual weight & \(2^{3r+48}\) & \(2^{\lceil\Omega_Gr\rceil+64}\) & \(2^{\lceil\Omega_Gr\rceil+72}\)\\
\(\wcap{B}\): cap on a block weight; clipping value & \(2^{\lceil1.1P_BK\rceil}\); none & \multicolumn{2}{l}{\(2^{\lceil1.5P_BK\rceil}\); \(2^{\lceil1.05P_BK\rceil}\)}\\
\(\tau,\varepsilon,\Lambda\): weight floor, tolerance, multiplier cap & \multicolumn{2}{l}{\(2^{-80},\ 2^{-110},\ 2^{40}\)} & \(2^{-96},\ 2^{-160},\ 2^{60}\)\\
clock of a tilted draw & \multicolumn{2}{l}{\(\log_2\wcap{a'}+82\)} & \(\log_2\wcap{a'}+98\)\\
\(\bitlen{K}\); \(\nsmp\): samples per estimate & \multicolumn{2}{l}{\(\lceil\log_2(K+1)\rceil\); \(2^{220}(\bitlen{K}+30)\)} & \(2^{320}(\bitlen{K}+64)\)\\
bisections for the multiplier; error of the prediction cost & \(120\); \(2^{-32}\) & \(132\); \(2^{-32}\) & \(176\); \(2^{-52}\)\\
comparison cost per cyclic start (nats) & \(\ln2+n\tsc\), \(\tsc=2^{-80}\) & \(2^{74}+\cdots\) \eqref{finite:regret} & \(2^{111}+\cdots\)\\
error term of the coding bound \eqref{scores:bound} & \(32t+10^{-9}K\) & \(2^{78}t+10^{-9}K\) & \(2^{115}t+10^{-12}K\)\\
completion loss \eqref{completion:loss} without gains & \(43n_B+\bitlen{K}+24\) & \(59n_B+33\) & \(67n_B+39\)\\
Guess acquisition constant (Lemma~\ref{screens:acquisition}) & \(16\) & \(25\) & \(31\)\\
offset of the outer clock; allowance \(\allow\) & \(80t+\bitlen{K}+128\); \(10^{-9}\) & \(2^{79}t+256\); \(10^{-9}\) & \(2^{116}t+256\); \(10^{-12}\)\\
bounds used on \(t\) and \(dt\) & \(t<2^{15}\), \(dt<2^{14}\) & \(t<2^{24}\), \(dt<2^{23}\) & \(t<2^{30}\), \(dt<2^{29}\)\\
\bottomrule
\end{tabularx}
\end{table}

\ssec{Setting the recovery budget}
Divide \([0,d]\) into 227 \emph{cells} of length \(1/C\), where \(C=500\) is the number of cells
per unit mass; a cell endpoint is a \emph{knot}. At a knot use the cell to the right for the
next extension of the prefix. Each extension, of mass \(h\), fits in one closed cell. Choose
\(v\in(1,2]\) by the bisection of Appendix~\ref{parameters:check} and form the tangent coefficients
\[
 \mu=v\ln(v/(v-1)),\qquad
 \nu=\frac{(v-1)\ln(v/(v-1))-(\mu-1)\ln v}{\ln 2}
\]
(superseded in Appendix~\ref{finite:price}, see Table~\ref{tab:appC}). They are used in the
analysis of Appendix~\ref{power:sec}. Obtain the rational reward factor \(\beta\), surcharge
\(J\) and discount \(\sigma\) of that appendix by the formulas of Appendix~\ref{enclosure:sec}
at the \emph{contact frequency} \(X=1/v\). This needs only \(v\), the constants above and upper
bounds for two logarithms. No later choice is used. For group \(G\) form its block mass \(P_G\)
and its \emph{completion charge} \(c_G\), the bits of the completion clock per label of a block, by
\[
     P_G=h\left\lfloor\frac{Z_Gb}{(b+\sigma)h}\right\rfloor,\qquad
     c_G=\flr{b(1-g/P_G)} .
\]
Here \(\flr{z}=\lfloor 10^9z\rfloor/10^9\) and \(\clr{z}\) is the analogous ceiling.
The following checks for \(G=1,2\) control all the later clocks
(superseded in Appendix~\ref{finite:windows}, see Table~\ref{tab:appC}).
\begin{equation}\label{parameters:clock}
 \begin{gathered}
  0\le\sigma<.035,\qquad g<P_0\le P_G\le Z_G<R,\qquad
  1<c_G,\qquad c_G+1.035<3,\\
  c_GP_G\le b(P_G-g),\qquad \sigma P_G\le b(Z_G-P_G),\qquad
  1.1P_G\le b(Z_G-g),\qquad 3h<a(R-Z_1).
 \end{gathered}
\end{equation}
Here \(P_0\) is the conservative block mass of Appendix~\ref{enclosure:sec}.
In particular \(tP_G\ge2\), and \(1.035+\sigma<1.1\).

The \emph{threshold} \(q\), with which prices are compared, is continuous with \(q(0)=0\).
In each cell \(q'=c_2+s\), where the \emph{slope excess} \(s\) is affine decreasing within the
cell. In group 2 use \(q_2(x)=q(x),\ s_2(x)=s(x)\). In group 1 use
\(q_1(x)=q(x)+\slope x,\ s_1(x)=s(x)-.12x\). The certified inequalities are
\begin{equation}\label{parameters:line}
 \begin{gathered}
 q(d)>H(d),\qquad q(x)+R[\mu(s(x)-\sigma)+\nu]\le Q,\qquad
 \sigma\le s(x)\le1.035,\\
 s(x)>0,\quad s(x)>.12x_0\ \text{if }x<x_0,\qquad
 c_2+\slope+.12x_0<c_1,\qquad .12R\ge\slope
 \end{gathered}
\end{equation}
(superseded in Appendix~\ref{finite:windows}, see Table~\ref{tab:appC}).
Each cell uses its own coefficients on both endpoints for these comparisons.

The inequalities on $c_GP_G$ and $\sigma P_G$ in \eqref{parameters:clock} reserve time for the
residual solve and for switching from individual to block weights. The first inequality of
\eqref{parameters:line} forces the prefix construction to stop. Its second inequality links
the cost of the prefix to that of predicting the right union. The remaining conditions
ensure that the sampling and verification steps fit their budgets.

\section{Acquiring a prefix and sampling a right row}\label{screens:sec}

This appendix proves the three statements about access: a favorable prefix
exists (Lemma~\ref{screens:successor}), it is cheap to acquire
(Lemma~\ref{screens:acquisition}), and screened windows give each right
position a report with a lower bound on its true mask
(Lemma~\ref{screens:report}). It uses Lemmas~\ref{key} and~\ref{weak} and the
inequalities of Appendix~\ref{parameters:sec}.

Fix one of the three schedules of Appendix~\ref{parameters:sec}.
There are $t$ positions of length $r$, with $K=tr>0$. We seek a
prefix of left positions that is cheap to acquire and makes the mask
of each right position sufficiently likely to appear in a smaller
solve. We first choose the positions for the analysis. The algorithm
enumerates the choices and samples the masks.

Fix boundaries admitting a solution at the given threshold. Write
$E_i$ for the mask of position $i$ in the full canonical assignment
of \eqref{eq:key}. It uses only real paths and meets the threshold,
since a penalty exceeds the total shifted cost of any real solution.
In each call to Lemma~\ref{key} concatenate the chosen positions in
time order, keeping the original index fields, label bits and penalties.
Restriction to any positions and their true label union recovers
their $E_i$. We analyze ideal values throughout, with the conversion
of Section~\ref{sec:seed} applied to the entire amplified trial.

\ssec{Windows}
A \emph{prefix} $A$ lists $j$ distinct positions and their masks in order
of selection; its items are its \emph{entries}. It is \emph{true} when every
mask is $E_i$ at its position. Write $A^{(z)}$ for the first $z$ entries and $A+i$ for
the extension by $(i,E_i)$. A \emph{window} of \emph{width} $\ell$ consists of an
unordered set of $\ell$ positions and a set of $\ell r$ labels.
It \emph{extends} $A$ if it contains the listed positions and its canonical
assignment agrees with $A$ there. Let $N_\ell(A)$ count such windows.
Section~\ref{plan} maximized a count of label sets over the position
sets. Here we sum over those sets, so we can sample the positions too.
Put $D=dt$, $x=jh$ and $w=\ell h$. For true $A$, $j\le\ell\le D$ and
$f=\ell-j$ define the \emph{price}
\begin{equation}\label{screens:price}
 p_\ell(A)=H(w)+\frac1K\log_2\frac{t^f/f!}{N_\ell(A)} .
\end{equation}
Restriction and counting the two sets give
$1\le N_\ell(A)\le\binom{t-j}{f}\binom K{\ell r}\le(t^f/f!)\,2^{KH(w)}$.
Thus prices are nonnegative. At $\ell=j$ only the prefix union
works, so $p_j(A)=H(x)$. The factor $f!$ cancels the orderings
in the sampler. A low price means many windows reproduce the prefix.
A small price increase when we append a row means many of these
windows also reproduce that row.

Write $q(x,w)=q_G(x)$ for the threshold, with $G=1$ if $x<x_0$
and $w\le d_1$, and $G=2$ otherwise. Recall $q_2=q$ and
$q_1(x)=q(x)+\slope x$. For $x<w$, using the cell to the right of a knot,
\begin{align}
 q(x+h,w)-q(x,w)&\le h(c_G+s_G(x)),\label{screens:step}\\
 q_G(x)+R[\mu(s_G(x)-\sigma)+\nu]&\le Q,\qquad
 0<s_G(x)\le1.035 .\label{screens:line}
\end{align}
Indeed the extension lies in one closed cell with $q'=c_2+s$ and
decreasing $s$. For group 1 use $s_1=s-.12x$ and
$c_2+\slope+.12x_0<c_1$. Switching at $x_0$ can only lower the endpoint
threshold. Both groups use the same $\mu,\nu,\sigma$. The group 1
line follows from \eqref{parameters:line} by adding
$\slope x-.12R\mu x\le0$, and $s>.12x_0$ gives $s_1>0$ there.

\begin{lemma}[Successors and their charge; superseded in
Appendix~\ref{finite:windows}, see Table~\ref{tab:appC}]\label{screens:successor}
There is a true prefix $A$ of length $j<D$ satisfying
\[
 p_\ell(A^{(z)})\ge q(zh,\ell h)
 \qquad(0\le z\le j,\ z\le\ell\le D).
\]
Each unused position $i$ has a \emph{blocking width} $j<\ell\le D$, one with
$p_\ell(A+i)<q(x+h,\ell h)$. Assign $i$ the group at $(x,\ell h)$.
We can select $M$ unused positions for the right, with at least
$Z_Gt$ in each group represented there. Call these groups \emph{retained}.
All unselected positions form the left.

Write $p_0=\min_{j<\ell\le D}p_\ell(A)$ for the acquisition price.
There is a common $0\le\delta\le1.035$ such that at every chosen
blocking width
\begin{equation}\label{screens:increment}
 p_\ell(A+i)-p_\ell(A)\le h(c_G+\delta).
\end{equation}
If $\delta>0$, then
\begin{equation}\label{screens:charge}
 p_0+R[\mu(\delta-\sigma)+\nu]\le Q .
\end{equation}
In this case, for any retained group $G$ and any real $\delta'\le\delta$,
$p_0+R[\mu(\delta'-\sigma)+\nu]+P_G(\delta-\delta')\le Q$.
\end{lemma}

\begin{proof}
Start empty, where the thresholds vanish. Append any true entry
that preserves the inequalities at all remaining widths. At length
$D$ the diagonal would fail since $q(d,d)=q(d)>H(d)$. Thus we
stop earlier and every possible next entry fails at some width.

For $x<x_0$ discard a group with fewer than $Z_Gt$ unused positions.
Both cannot be deficient since $Z_1+Z_2<R<1-x$. Discarding one
leaves more than $M$ positions since $Z_2<Z_1<1-x_0-R$. For
$x\ge x_0$ only group 2 occurs and $1-x>1-d>R$. Take the integral
quotas from the retained groups and fill to $M$ from their remainder.

Over all groups active at $x$, including any discarded group, put
\[
 \delta=\max\left(0,\ \max_G
 \left\{s_G(x)-\frac{\pos{p_0-q_G(x)}}{h}\right\}\right).
\]
At a blocking width $p_\ell(A)\ge\max(p_0,q_G(x))$, so strict
failure and \eqref{screens:step} give \eqref{screens:increment}.
If $\delta>0$, take a maximizing group. Substituting $p_0,\delta$
for $q_G(x),s_G(x)$ in \eqref{screens:line} adds
$p_0-q_G(x)-(R\mu/h)\pos{p_0-q_G(x)}\le0$ since $R\mu\ge h$.
This proves \eqref{screens:charge}. The last claim uses $R\mu\ge P_G$.
\end{proof}

Enumerate the ordered prefix positions, groups of unused positions and right sets as public
trials; with the boundaries, one such choice is a \emph{public pattern}. Require legal
populations and nonempty width ranges for the groups used. This costs a fixed factor for fixed
$t$. The masks, blocking widths, prices and $\delta$ are unknown to the trial.
Fix a public pattern from the lemma.

\begin{lemma}[Acquisition; superseded in Appendix~\ref{finite:windows},
see Table~\ref{tab:appC}]\label{screens:acquisition}
Supply obtains the true left masks and the \emph{cut word}, which has one bit per label
outside the prefix masks, set on the right union, with probability at least $2^{-KH(R)-1}$.
Guess obtains the true prefix with probability at least $2^{-Kp_0-16}$. Given that prefix and
the true cut word, it can recover the same left masks. Both use solves on at most $(1-R)K$ labels.
\end{lemma}

\begin{proof}
Supply chooses the left union by padded rank and solves its key.
The true union has probability at least $1/(2\binom K{RK})\ge
2^{-KH(R)-1}$. Restriction gives the masks and complementation
gives the cut word.

Guess uses padded ranks for a width $j<\ell\le D$, a set of $\ell$
positions containing the prefix positions and an $\ell r$-set of
labels. It solves the window and reads the prefix masks. At a width
minimizing the price, the favorable probability is at least
\[
 2^{-14}\frac{N_\ell(A)}
 {4\binom{t-j}{\ell-j}\binom K{\ell r}}
 \ge 2^{-16-Kp_0}
\]
by $D<2^{14}$ and \eqref{screens:price}. Once the cut word is available,
check sizes and solve the remaining left positions on the leftover
labels. Restriction gives agreement, and $d<1-R$ gives the size
bound. Keep acquisition records separate. Later estimates use only
the prefix and the history so far, independently of unused window
data and future supplied bits.
\end{proof}

\subsection{Two tests and three counts}\label{screens:counts}

To sample a right row $i$ in group $G$, choose by padded rank a
width from $\mathcal W_G$, the widths $j<\ell\le D$ in that group
at $x$. Hold $\ell$ fixed through all tests and put $f=\ell-j$.
By two independent padded ranks choose an \emph{ordered} list of
$f$ distinct positions outside the prefix and an unordered set of
$fr$ labels outside its masks. Call these the \emph{extras}. At stage zero
require valid ranks and solve the extras alone. Store their masks
in the sampled order.

At each \emph{stage} $z=1,\ldots,j$ of this screening conjoin the previous
flag with the results of all applicable tests.
\begin{enumerate}
\item Solve on the extras together with $A^{(z)}$, using their
combined label union. Require agreement on all $z$ prefix masks.
This tests successively longer prefixes up to the desired window.
\item If $z<j$ and $f_z=f+z-j>0$, take each of the $f$ cyclic lists
of $f_z$ consecutive extras. Solve on its positions together with
\emph{all} of $A$, using the stored masks and prefix masks for the
label union. Require agreement on both sets of masks. This \emph{cyclic
test} checks the full prefix early at the same solve size, since $j+f_z=f+z$.
\end{enumerate}
Report the stored mask of $i$ if present and successful, and the
empty report otherwise. At $j=0$ read the initial solution directly.

Let $n_z$ count pairs of an ordered list and a label set surviving
through stage $z$, and let $n^+$ count final pairs reporting $E_i$.
For the true prefix,
\begin{equation}\label{screens:exact}
 n_0=\frac{(t-j)!}{(t-\ell)!}\binom{K-jr}{fr},\qquad
 n_j=f!\,N_\ell(A),\qquad n^+=f!\,N_\ell(A+i).
\end{equation}
Indeed, delete the prefix union from any extending window. Restriction
gives the stored masks and every tested agreement. Conversely the
last prefix test gives an extending window whose extra masks agree
with the initial solve by restriction. The same correspondence holds
for $j=0$. All $f!$ orders work, even for a favorable window since
$i$ may occur in any coordinate. All counts are positive.

For $0\le z<j$ put $y=zh$, $\gap=x-y$, $w_0=w-x=fh$ and
$w_z=w-\gap=(f+z)h$. We claim
\begin{equation}\label{screens:countsbound}
 \begin{gathered}
 n_z\le t^f2^{K\cexp{z}},\\
 \cexp{z}=\min\left\{H(w_z)-q(y,w_z),\
 (1-x)H\left(\frac{w_0}{1-x}\right),\
 \frac{w_0}{w_0-\gap}\big[H(w_z)-q(x,w_z)\big]\right\},
 \end{gathered}
\end{equation}
omitting the last term unless $z>0$ and $w_0>\gap$.

\ssec{Shorter prefix and available labels}
Adjoining $A^{(z)}$ gives an extending window by the first test
or empty agreement at $z=0$. It recovers the extra label set by
subtraction and the positions up to order. Lemma~\ref{screens:successor}
gives $n_z\le f!N_{f+z}(A^{(z)})\le t^f2^{K[H(w_z)-q(y,w_z)]}$.
Ignoring both tests gives the second bound from
$n_z\le n_0\le t^f\binom{K-jr}{fr}$.

\ssec{Cyclic projections}
Suppose $z>0$ and $f_z=(w_0-\gap)t>0$. On a uniform survivor let $\mathbf X$ be
the ordered tuple of extra positions with their stored masks. Its
Shannon entropy in bits is $\log_2 n_z$ since union recovers the label
set. For each cyclic index set $I$ of length $f_z$, adjoining $A$ to
$\mathbf X_I$ gives a window extending $A$. The second test ensures that the
window determines the projected masks too. Thus $\mathbf X_I$ has at most
$f_z!N_{j+f_z}(A)$ values.

Apply the entropy chain rule in order $1,\ldots,f$ even for sets
crossing the end. Conditioning only on preceding coordinates in $I$
gives at least the entropy conditioned on all preceding coordinates.
Each coordinate occurs $f_z$ times, so
\[
 f_z\log_2 n_z\le\sum_I H_{\rm Sh}(\mathbf X_I)
 \le f\log_2\!\big(f_z!N_{j+f_z}(A)\big).
\]
Since $(j+f_z)h=w_z$, the support bound is at most
$t^{f_z}2^{K[H(w_z)-q(x,w_z)]}$. Raising to $f/f_z$ gives $t^f$
times the third exponential in \eqref{screens:countsbound}.

\subsection{Paying for earlier stages}\label{screens:analysis}

The final count controls the chance of a correct mask among survivors.
Earlier counts control how much amplification we need to reach them.
Put $\scr{1}=.34^2/(4L)$ and $\scr{2}=0$. The slack
verified in Appendix~\ref{parameters:check} is
\begin{equation}\label{screens:slack}
 \scr{G}+b(d_G+Z_G-R)\le-7h
\end{equation}
(superseded in Appendix~\ref{finite:windows}, see Table~\ref{tab:appC}).

\begin{lemma}[Earlier counts; superseded in Appendix~\ref{finite:windows},
see Table~\ref{tab:appC}]\label{screens:earlier}
At every $0\le z<j$, with $G$ the group at $(x,w)$,
\begin{equation}\label{screens:bound}
 q(x,w)-H(w)+\cexp{z}-b(\gap+d_G-w)\le\scr{G} .
\end{equation}
\end{lemma}

\begin{proof}
Use $H_0=.266208652<H'(d)$, $H'(d_1)>.58$ and
$H''(\xi)=-1/(\xi(1-\xi)\ln2)\le-2L$. Hence
$H(w)-H(w-\gap)\ge H'(w)\gap+L\gap^2$.
In group 1 the earlier width also uses group 1. Take the first
count in \eqref{screens:countsbound} and integrate $q'+\slope$ from
$y$ to $x$. Since $c_2+1.035+\slope-b-.58<.34$ in every cell, the
left side of \eqref{screens:bound} is at most $.34\gap-L\gap^2\le\scr{1}$.

In group 2 we have $q(x,w)=q(x)$. Inside cells the certified bounds are
\begin{equation}\label{screens:derivatives}
 \begin{aligned}
 q'(\xi)&\le b+H_0+2L\pos{x_0-\xi},\\
 q'(\xi)&\le b+H_0+.124+3.5\pos{\xp-\xi} &&(\xi<x_0).
 \end{aligned}
\end{equation}
If $x\ge x_0$, integrate the first bound with $\pos{x_0-\xi}\le x-\xi$
on $[y,x]$. Then $q(x)-q(y)\le(b+H_0)\gap+L\gap^2$, enough by the first
count since $q(y,w_z)\ge q(y)$. If $\xp\le x<x_0$ and $\gap\ge d-d_1$,
then $w_z\le d_1$ and $q(y,w_z)=q(y)+\slope y$. Integrating the second bound
with $\pos{\xp-\xi}\le x-\xi$ leaves at most
$(.124+\slope)\gap-(L-1.75)\gap^2-\slope\xp<0$ by
$(.124+\slope)^2<4\slope\xp(L-1.75)$.

\ssec{Available labels}
In the remaining cases $x<x_0$. Set $A_1=1.139235797$,
$A_2=.867523669$ and $T(x)=(q(x)-A_1x-A_2x^2)/b$.
For fixed $w$, the difference $H(w)-(1-x)H((w-x)/(1-x))$
starts at zero. Its derivative $\log_2((1-x)/(w-x))$ has initial
value at least $\log_2(1/d)\ge A_1$ and increases at rate
\[
 \frac{1-w}{(1-x)(w-x)\ln2}\ge\frac{1/d-1}{\ln2}\ge 2A_2 .
\]
Thus the second count proves \eqref{screens:bound} when
$\gap+d-w\ge T(x)$. This includes stage zero, since
$c_2+1.035-A_1<b$ in every cell gives $T(x)<x$ for $x>0$.

\ssec{Using the cyclic tests}
Suppose $\gap+d-w<T(x)$ and put
\[
 F_x(v_0)=H(d)-q(x)-(d-x)(H_0+Lv_0)-b(d-x-v_0).
\]
For $x<x_0$, Appendix~\ref{parameters:check} gives
\begin{equation}\label{screens:projections}
 \begin{aligned}
 2T(x)&<d-x,\qquad F_x(\min\{x,d-d_1\})<0,\\
 F_x(T(x))&<\frac{\slope x(d-x)}{T(x)}
                 \qquad (x<\xp,\ T(x)>d-d_1).
 \end{aligned}
\end{equation}
Thus $w_0>d-x-T(x)+\gap>2\gap$. Stage zero is settled, so the third
count applies. Put $\Delta_{\rm thr}=q(x,w_z)-q(x)\ge0$. Multiplying the left
side of \eqref{screens:bound} by $(w_0-\gap)/\gap$ gives at most
\[
 H(w)-q(x)-w_0\frac{H(w)-H(w-\gap)}{\gap}
 -\frac{w_0\Delta_{\rm thr}}{\gap}-b(\gap+d-w)\frac{w_0-\gap}{\gap} .
\]
Replace the secant by its lower bound $H'(w)+L\gap$.
The function $H(w)-(w-x)(H'(w)+L\gap)$ increases up to $d$ from this
$w$ since its derivative is at least $2L(w-x)-L\gap>0$. Also
\[
 (\gap+d-w)\frac{w_0-\gap}{\gap}-(d-x-\gap)=\frac{(d-w)(w_0-2\gap)}{\gap}\ge0 .
\]
The resulting bound is at most $F_x(\gap)-w_0\Delta_{\rm thr}/\gap$. The slope of $F_x$
is $b-L(d-x)>0$ since $b>Ld$. For $\gap\le d-d_1$ use $\gap\le x$ and the
first line of \eqref{screens:projections}. Otherwise $x<\xp$, $w_z<d_1$
and $\Delta_{\rm thr}=\slope x$. Writing $T=T(x)$, we have $w_0T/\gap\ge w_0+T-\gap>d-x$
by $(w_0-\gap)(T-\gap)\ge0$ and $\gap+d-w<T$. Hence
$F_x(\gap)-w_0\Delta_{\rm thr}/\gap\le F_x(T)-\slope x(d-x)/T<0$.
\end{proof}

\subsection{Clocks and the unconditional law}\label{screens:clocks}

The law $D_i$ below plays the role of $P_i$ in Section~\ref{plan}; from Appendix~\ref{model:sec} on, $P$ is a block mass.

\begin{lemma}[Sampling a right row; superseded in Appendix~\ref{finite:windows},
see Table~\ref{tab:appC}]\label{screens:report}
Let $i$ be a retained right row in group $G$. Given the acquired prefix, one preparation
returns an $r$-set or the empty report with unconditional law $D_i$; one sample from $D_i$ is
a \emph{raw draw}. For the public pattern of Lemma~\ref{screens:successor} and the true prefix,
\begin{equation}\label{screens:raw}
 D_i(E_i)\ge 2^{-40-r(c_G+\delta)} .
\end{equation}
With input solve rate $a\le\alpha\le1.001$, the preparation and
its quantum inverse cost $\Oh(2^{\chi K\rawr})$ in polynomial space
on every prefix, where the \emph{raw budget} is $\rawr=\alpha(R-Z_G)-3h/2$.
\end{lemma}

\begin{proof}
By \eqref{screens:slack} and $2\alpha\ge b$ we have
$\rawr\ge\alpha d_G+2h$. At fixed width set
\[
 \ctar{z}=\left\lceil2K\big(\rawr-\alpha(f+z)h\big)\right\rceil
 \quad(1\le z\le j),\qquad \ctar{j+1}=0 .
\]
With the prefix and width held fixed, at stage $z$ apply
Lemma~\ref{weak} with the \emph{stage clock} $\ctar{z}-\ctar{z+1}+3$ to
the preparation from the two extra ranks through the new tests.
The clocks are nonnegative since $(f+j)h=w\le d_G$ and the
$\ctar{z}$ decrease weakly.

\ssec{Survival law}
Let $\flagp_z$ be the flag probability after stage $z$. The two initial
ranks give $\flagp_0\ge1/4$ with uniform conditional law on valid pairs.
Every test is deterministic on the pair, and amplification preserves
the conditional law. Thus survivors remain uniform. For any nonempty
mask $Y$, let $n_j(Y,\ell)$ count final pairs reporting it at width
$\ell$. Restoring width dependence gives
\[
 D_i(Y)=2^{-\lceil\log_2|\mathcal W_G|\rceil}
   \sum_{\ell\in\mathcal W_G} \flagp_j(\ell)
         \frac{n_j(Y,\ell)}{n_j(\ell)} .
\]
All remaining probability goes to the empty report. This holds even on
a well-formed false prefix, with a zero summand for an impossible
flag since zero stays zero.

On the true prefix all counts are positive. Before amplification
the new flag has probability $\flagp_{z-1}n_z/n_{z-1}$, so
\[
 \frac{\flagp_z}{n_z}\ge
 \min\left\{\frac{1}{8n_z},\
       2^{\ctar{z}-\ctar{z+1}}\frac{\flagp_{z-1}}{n_{z-1}}\right\}.
\]
The three extra clock bits pay the factor eight in the second term.
Unrolling gives the probability of reporting $E_i$ at this width,
\[
 \frac{n^+\flagp_j}{n_j}\ge
 \frac18\min\left\{\frac{n^+}{n_j},\
     \min_{0\le z<j}\frac{2^{\ctar{z+1}}n^+}{n_z}\right\}.
\]
At $j=0$ keep only the first term.

\ssec{A blocking width}
Use \eqref{screens:price} and \eqref{screens:exact} at the blocking
width of $i$. The increment bound \eqref{screens:increment} and
strict failure at the successor give, respectively,
\begin{align*}
 \frac{n^+}{n_j}
 &=\frac{t^{f-1}/(f-1)!}{t^f/f!}\,
   2^{-K[p_\ell(A+i)-p_\ell(A)]}
 \ge \frac ft\,2^{-r(c_G+\delta)},\\
 n^+&> f!\,\frac{t^{f-1}}{(f-1)!}\,2^{K[H(w)-q(x+h,w)]}
       =\frac ft\,t^f\,2^{K[H(w)-q(x+h,w)]}.
\end{align*}
For each earlier term \eqref{screens:countsbound} gives
$2^{\ctar{z+1}}n^+/n_z\ge(f/t)2^{-K\Delta_z}$, where
\[
 \Delta_z=q(x+h,w)-H(w)+\cexp{z}-2\rawr+2\alpha(w_z+h).
\]
The next stage solves on $(w_z+h)K$ labels. By
\eqref{screens:step} and \eqref{screens:bound},
\begin{align*}
 \Delta_z
 &\le h(c_G+s_G(x)+3)+\scr{G}+b(\gap+d_G-w)
      +2\alpha(w_z+h+Z_G-R)\\
 &\le h(c_G+s_G(x)+3+b)+\scr{G}+b(d_G+Z_G-R)\le hc_G .
\end{align*}
Indeed $w_z+h\le w\le d_G<R-Z_G$ permits replacing $2\alpha$ by $b$.
Use \eqref{screens:slack} and $1.035+3+b<7$ for the last inequality.
The width rank gives this width probability at least $2^{-14}$. Thus
$D_i(E_i)\ge 2^{-14}\tfrac{f}{8t}2^{-r(c_G+\delta)}\ge 2^{-32-r(c_G+\delta)}\ge2^{-40-r(c_G+\delta)}$
since $t<2^{15}$ and $f\ge1$; we keep the weaker constant for round numbers.
This proves \eqref{screens:raw} including failed ranks, failed flags and missing rows.

\ssec{Worst-case cost}
Stage $z$ uses at most $f+1$ key solves on $(f+z)r$ labels plus
reversals. Its clocks through the last stage sum to $\ctar{z}+3(j-z+1)$.
Including inverses the multiplicity is at most $2^{\chi\ctar{z}/2+O(t)}$,
and $\alpha(f+z)h+\ctar{z}/(2K)\le\rawr+1/(2K)$. For $j>0$ the initial
solve costs rate $\alpha fh$ with the same multiplicity as stage one.
At $j=0$ its rate is $\alpha w\le\rawr$ without a clock.

Give each width a separate slot for the entire chain with its own public rounded clocks.
Scan to select the result and retain all other records. Use the same public size convention
in acquisition. On malformed controls use legal dummy inputs of the prescribed size and
disable the output. Generate ranks by binomial counts and scans, removing successive choices
for ordered lists. Keep the records needed for reversal. At fixed external controls the
quantum zero test covers every wire prepared inside the call, including inner clock choices.
Emit ticks and inverses by counters and reuse work as in Lemma~\ref{weak}. The numbers of
slots, stages and projections depend only on $t$. These costs include generation and require no qRAM.
\end{proof}

\section{Pricing a bit with overlapping blocks}\label{power:sec}

This appendix builds the coin with which Guess predicts one bit of the
cut word: whether a label outside the prefix lies in the right union,
where exactly one right position owns it. A \defterm{tuple}, one report
per position of a block, hits a label if its masks are all present,
pairwise disjoint and cover the label. The \defterm{individual test}
predicts from single reports, the \defterm{joint test} from a tuple,
which earns more per hit but pays a \defterm{surcharge} at
\emph{every} one. We define the losses of both tests and of their
mixtures, bound the coin's prediction cost (Lemma~\ref{power:lemma})
and compute it; Appendix~\ref{scores:sec} learns the mixture per block.

\ssec{Losses and rewards}
Let $\mathcal I$ consist of at most $t$ positions. Take a finite
indexed collection $\mathcal B$ of blocks $B\subseteq\mathcal I$,
allowing repetitions, with $n_B=|B|\ge2$ and weights $w_B\ge0$ with
$\sum_{B\ni i}w_B=1$ for every $i\in\mathcal I$. Thus
$\sum_B w_B n_B=|\mathcal I|$.

Fix a \defterm{reward factor} $\beta\ge1$, a surcharge $J\ge0$ and
$\Lambda\ge2$. Before the bit, take arbitrary hit estimates
$p_i,p_B\in[0,1)$ and \defterm{mixing coefficients} $y_B\in[0,1]$.
Write $a'$ for a position or a block, with $\gamma_i=1$ and
$\gamma_B=\beta$. At \defterm{multiplier} $\lambda\in[1/\beta,\Lambda]$
a miss gets factor one; a hit gets factor zero on bit zero and
$\lambda\gamma_{a'}$ on bit one. The \defterm{losses}, negative
logarithms in nats of the estimated mean factors, are
\[
 \Lloc{a'}{0}=-\ln(1-p_{a'}),\qquad
 \Lloc{a'}{1}=-\ln(1-p_{a'}+\lambda\gamma_{a'}p_{a'}).
\]
For a bit $\bit\in\{0,1\}$ set
\begin{equation}\label{power:loss}
 \begin{gathered}
 \Lind{B}{\bit}=\sum_{i\in B}\Lloc{i}{\bit},\qquad
 \Ljoint{B}{\bit}=\Lloc{B}{\bit}+\bit J,\\
 \Lmix{B}{\bit}=-n_B\ln\big((1-y_B)\exp(-\Lind{B}{\bit}/n_B)
        +y_B\exp(-\Ljoint{B}{\bit}/n_B)\big),\\
 \Ltot{\bit}(\lambda)=\bit\ln\lambda+\sum_B w_B\Lmix{B}{\bit}.
 \end{gathered}
\end{equation}
Thus $\exp(-\Lmix{B}{\bit})$ is the weighted power mean of order
$1/n_B$ of the individual product $\exp(-\Lind{B}{\bit})$ and the
surcharged tuple factor $\exp(-\Ljoint{B}{\bit})$ (a linear mixture in
Appendix~\ref{finite:price}, see Table~\ref{tab:appC}). Roots let us
compare cumulative losses by multiplying scores. The $\ln\lambda$ on a
one splits among the blocks containing its owner, whose weights sum to
one, so $\Ltot{\bit}$ needs no knowledge of the owner.

\ssec{An entropy bound}
The \defterm{prediction cost} of a coin is $-\log_2$ of its
probability of the true bit. We want cost at most
$\mu\Ltot{\bit}/\ln2+\bit\nu$ bits for outcome $\bit$, up to rounding
and truncation. To see why the tangent of
Appendix~\ref{parameters:sec} works, test the losses on a bit that is
one with probability $\rho\in(0,1)$. With
$\Hnat(\rho)=-\rho\ln\rho-(1-\rho)\ln(1-\rho)$, the entropy in bits
per one at $\rho=2^{-s}$ is
\[
 \Eper(s)=\frac{\Hnat(2^{-s})}{2^{-s}\ln2}
     =2^s s-(2^s-1)\log_2(2^s-1) \quad(s>0),\qquad \Eper(0)=0.
\]
Take the tangent $\mu s+\nu$ at $s=\log_2 v$, $1<v\le2$, and
put $X=1/v$. Differentiation gives
\[
 \Eper'(s)=\phi(2^{-s}),\qquad
 \phi(z)=\frac{-\ln(1-z)}z=\int_0^1\frac{d\xi}{1-\xi z}\quad(0<z<1).
\]
The integral makes $\phi$ increasing and convex, with limit one at
zero. Thus $\Eper$ is concave, $\mu=\phi(X)\ge1$ and
$0\le\nu=\Eper(\log_2 v)-\mu\log_2 v\le\Eper(1)=2$.
The excess of the tangent over the entropy, in nats per bit, is
$F(\rho)=\mu\rho\ln(1/\rho)+\nu\rho\ln2-\Hnat(\rho)\ge0$, with $F(X)=0$ and
\begin{equation}\label{power:slope}
 \big(F(\rho)/(\mu\rho)\big)'=(\phi(\rho)/\mu-1)/\rho .
\end{equation}
A multiplier $1/\rho$ would pay for the entropy using only the
explicit term of $\Ltot{\bit}$ and the intercept. Above $X$ we spend
some of the excess to reduce the multiplier, making the tuple reward
easier to afford. For the proof set
\begin{equation}\label{power:trial}
 \texp=\begin{cases}
 0 & \rho\le X,\\
 \min\{\ln\beta,F(\rho)/(\mu\rho)\} & \rho>X,
 \end{cases}
 \qquad \beta'=\beta\exp(-\texp),\qquad \lambda_0=\exp(-\texp)/\rho .
\end{equation}
Then $1\le\beta'\le\beta$, $\lambda_0\ge1/\beta$ and
$\rho\lambda_0\le1$. The algorithm never needs $\rho$.
The next lemma is superseded in Appendix~\ref{finite:price}, where
Lemma~\ref{finite:cross} takes the place of \eqref{power:bound} (Table~\ref{tab:appC}).

\begin{lemma}[One-bit price]\label{power:lemma}
Suppose that for all blocks and $0<\rho<1$, with $\invn{B}=1/(n_B-1)$,
\begin{equation}\label{power:bound}
 J\ge \int_0^{\beta'-1}\frac{z\,dz}{(1+z)(1-\rho+z)}
        +\frac{\invn{B}(\beta'-1)^2}{2(1-\rho)} .
\end{equation}
Choose $\lambda\in[1/\beta,\Lambda]$ with $\Ltot{1}(\lambda)$ within
$\zeta\ge0$ of its maximum. For all estimates and coefficients above,
\[
 \sum_{\bit=0}^1\exp\big(-\mu\Ltot{\bit}(\lambda)-\bit\nu\ln2\big)
 \le\exp\big(\Lambda^{-\mu}+\mu\zeta\big).
\]
\end{lemma}

\begin{proof}
At $\lambda_0$, temporarily allowed to exceed $\Lambda$, we claim
\begin{equation}\label{power:tests}
 \begin{aligned}
 (1-\rho)\exp(-\Lind{B}{0}/n_B)+\rho\exp(-\Lind{B}{1}/n_B)&\le1,\\
 (1-\rho)\exp(-\Ljoint{B}{0}/n_B)+\rho\exp(-\Ljoint{B}{1}/n_B)&\le1 .
 \end{aligned}
\end{equation}
For the first line bound each geometric mean by its arithmetic
mean. This gives $1+(\rho\lambda_0-1)\sum_{i\in B}p_i/n_B\le1$.

For the second line put $\tilde\rho=\rho/\beta'$, $\eta_0=1-p_B$,
$\eta_1=1-p_B+p_B/\tilde\rho$ and
$\Delta=\ln((1-\tilde\rho)/(1-\rho))\ge0$. Since
$(1-\tilde\rho)\eta_0+\tilde\rho\eta_1=1$, the vector with entries
$((1-\tilde\rho)\eta_0)^{1/n_B}$ and $(\tilde\rho\eta_1)^{1/n_B}$ has
$n_B$-norm one. H\"older with conjugate exponent $n_B/(n_B-1)$ gives
\[
 (1-\rho)\eta_0^{1/n_B}+\rho(\exp(-J)\eta_1)^{1/n_B}
 \le\big((1-\rho)\exp(-\invn{B}\Delta)
     +\rho\exp(\invn{B}(\ln\beta'-J))\big)^{(n_B-1)/n_B}.
\]
Writing $\varpi=(1-\rho)/\rho$, the right side is at most one if
\[
 J\ge\ln\beta'-f(\invn{B})/\invn{B},\qquad
 f(z)=\ln\big(1+\varpi(1-\exp(-z\Delta))\big).
\]
Here $f(0)=0$, $f'(0)=\varpi\Delta$, and for $z\ge0$,
\[
 f''(z)=\frac{-\varpi(1+\varpi)\Delta^2\exp(-z\Delta)}
                  {(1+\varpi(1-\exp(-z\Delta)))^2}
 \ge-\varpi(1+\varpi)\Delta^2\ge-\frac{(\beta'-1)^2}{1-\rho}.
\]
The last step uses $\Delta\le\rho(\beta'-1)/(\beta'(1-\rho))$.
Integrating twice gives
\[
 \ln\beta'-f(\invn{B})/\invn{B}\le
 \ln\beta'-\varpi\Delta+\frac{\invn{B}(\beta'-1)^2}{2(1-\rho)}.
\]
As a function of $z=\beta'-1$, the difference $\ln\beta'-\varpi\Delta$
vanishes at zero and has derivative $z/((1+z)(1-\rho+z))$. Thus
\eqref{power:bound} proves the second line of \eqref{power:tests}.

Mix the two lines with weights $1-y_B,y_B$. Convexity of $-\ln$ gives
\[
 (1-\rho)\Lmix{B}{0}+\rho\Lmix{B}{1}
 \ge -n_B\ln\big((1-\rho)\exp(-\Lmix{B}{0}/n_B)
        +\rho\exp(-\Lmix{B}{1}/n_B)\big)\ge0.
\]
This bound persists at $\lambda_c=\min(\lambda_0,\Lambda)$ because
decreasing the multiplier can only increase $\Lmix{B}{1}$ and leaves
$\Lmix{B}{0}$ fixed. At $\lambda_c$ we obtain
\begin{equation}\label{power:entropy}
 \mu\big((1-\rho)\Ltot{0}+\rho\Ltot{1}\big)+\nu\rho\ln2
 \ge \Hnat(\rho)-\Lambda^{-\mu}.
\end{equation}
Indeed, without capping, $\mu\rho\ln\lambda_0
=\mu\rho\ln(1/\rho)-\mu\rho\texp$ and $\mu\rho\texp\le F(\rho)$.
With capping, $-(1-\rho)\ln(1-\rho)\le\rho$ yields
$\Hnat(\rho)-\mu\rho\ln\Lambda-\nu\rho\ln2
\le\rho(1-\ln\rho-\mu\ln\Lambda)\le\Lambda^{-\mu}$,
where the last bound maximizes over positive $\rho$.

Both total losses are continuous on the feasible interval, and
$\Ltot{0}$ is constant. Thus a single maximizer of $\Ltot{1}$
satisfies \eqref{power:entropy} for all $\rho$, and the chosen
$\lambda$ loses at most $\mu\zeta$. Put
$m_\bit=\exp(-\mu\Ltot{\bit}(\lambda)-\bit\nu\ln2)$ and substitute
$\rho=m_1/(m_0+m_1)$, for which
$\Hnat(\rho)+(1-\rho)\ln m_0+\rho\ln m_1=\ln(m_0+m_1)$.
\end{proof}

For the cells of Appendix~\ref{parameters:sec},
Lemma~\ref{enclosure:lemma} supplies rational $\beta,J,\sigma$
satisfying \eqref{power:bound} and $P_B\ln\beta-RJ\ge P_B\sigma\ln2$
for every block with $P_0\le P_B=n_B/t\le R$ (superseded in
Appendix~\ref{finite:price}, see Table~\ref{tab:appC}). The latter
turns the tuple reward, net of the surcharge, into a
\defterm{discount} of $\sigma$ bits per label owned by the block.

\subsection{Computing the coin}

Here $t\le32000$, there are at most $t$ indexed blocks, and we use
$\Lambda=2^{40}$, $p_{a'}\le1-2^{-110}$, $1\le\beta<1.05$,
$0\le J\le1$, $1+2^{-30}\le v\le2$ and $\mu\le32$ (Table~\ref{tab:appC}
lists the constants of Appendix~\ref{finite:sec}). The estimates,
mixing coefficients, weights and $\beta,J,v$ are rational. We retain
the exact tangent in all cost bounds.

To obtain $\zeta=2^{-60}$, let $\partial$ denote the derivative in
$\ln\lambda$. Each $\Lloc{a'}{1}$ is concave with $\partial\Lloc{a'}{1}
=-\lambda\gamma_{a'}p_{a'}/(1-p_{a'}+\lambda\gamma_{a'}p_{a'})$
in $[-1,0]$. Let $\tilde y_B$ be the share of the joint term in the
mixture \eqref{power:loss} at bit one. Then
\[
 \begin{gathered}
 \partial\Lmix{B}{1}=(1-\tilde y_B)\partial\Lind{B}{1}
        +\tilde y_B\partial\Ljoint{B}{1},\\
 \partial^2\Lmix{B}{1}=(1-\tilde y_B)\partial^2\Lind{B}{1}
   +\tilde y_B\partial^2\Ljoint{B}{1}-\tilde y_B(1-\tilde y_B)
   (\partial\Lind{B}{1}-\partial\Ljoint{B}{1})^2/n_B\le0 .
 \end{gathered}
\]
Thus $\Ltot{1}$ is concave in $\ln\lambda$ with derivative of
magnitude at most $1+\sum_B w_B n_B\le1+t$.

Bisect in $\lambda$ at most 120 times, enclosing the derivative in
$\ln\lambda$ at each midpoint to width $2^{-72}$. If the enclosure
contains zero, stop there: concavity bounds the loss by
$2^{-72}\ln(\Lambda\beta)<2^{-66}$. Otherwise the sign shows which
half retains a maximizer, possibly an endpoint. After 120 halvings the
width is at most $2^{-80}$, and either endpoint loses at most
$2^{-64}$ since the derivative in $\lambda$ has magnitude at most
$\beta(1+t)<2^{16}$. Rounding the chosen value to mesh $2^{-80}$ and
clipping to $[1/\beta,\Lambda]$ costs at most another $2^{-64}$.

Divide the two terms of Lemma~\ref{power:lemma} by $\exp(2^{-34})$.
Their sum is at most one since
$\Lambda^{-\mu}+\mu\zeta\le2^{-40}+32\cdot2^{-60}<2^{-34}$.
Round each down to a positive dyadic within $2^{-60}$ in natural
log and assign the remaining probability to zero. Since
$(2^{-34}+2^{-60})/\ln2<2^{-32}$, the resulting coin satisfies
\begin{equation}\label{power:coin}
 -\log_2\coin{\bit}\le\frac{\mu\Ltot{\bit}(\lambda)}{\ln2}
                      +\bit\nu+2^{-32}\qquad(\bit=0,1).
\end{equation}

For explicit precision, $\exp(-\Lind{B}{\bit}/n_B)$ and
$\exp(-\Ljoint{B}{\bit}/n_B)$ lie in $[2^{-112},2^{41}]$ by the bounds
on $p_{a'}$ and $\lambda\gamma_{a'}$, with $\exp(-J/n_B)\ge\exp(-1)$;
so does the mixture, even at $y_B=0,1$. Thus
$|\Ltot{\bit}|\le(40+112t)\ln2$ and the divided terms exceed
$2^{-2^{27}}$. Enclosing each to width $2^{-(2^{27}+64)}$ and flooring
the lower endpoint to that mesh loses at most $2^{-63}$ in relative
value, enough for the log tolerance. A uniform binary rank on this
mesh implements the probability of one.

All evaluations use rational intervals. For $\ln z$, remove powers of
two to reach $1\le z\le2$, then use twice the odd series for
$\operatorname{arctanh}((z-1)/(z+1))$ with tail bounded by a geometric
series of ratio $1/9$. For exponentials, halve the argument into
$[-1,1]$, use the degree-$i$ Taylor polynomial with error at most
$3/(i+1)!$, then square back. With rational mixing coefficients as
inputs, the log arguments and divisors have fixed positive lower
bounds, so precision and term counts do not depend on the history.

\section{Learning which reports to use}\label{scores:sec}

We use two kinds of weights. A \defterm{report weight} changes the law
from which a mask or tuple is drawn. A block also keeps two
\defterm{scores}, one per test, each the running product of that
test's factors; their relative sizes give the mixing coefficient $y_B$
in \eqref{power:loss} for the next bit. We describe the update at a
label, draw from the weighted laws at a fixed history
(Lemma~\ref{scores:draw}) and compare each block with the better of
its two tests, even when blocks favor different tests.
Proposition~\ref{scores:comparison} then bounds the prediction cost of
the true cut word by the gains in report weight of the true reports.

Fix a public pattern from Lemma~\ref{screens:successor} and use ideal
value calls at input rate $a\le\alpha\le1.001$. An updated trial, one
with pilots and weight updates, begins with Supply or Guess from
Lemma~\ref{screens:acquisition}. We index the labels outside the
acquired prefix in public order by $u=1,\ldots,n$, where $n=K-jr$. A bit
says whether the current label belongs to the right union. For the
analysis fix the true canonical masks $E_i$. The true cut word contains
$RK$ ones, each owned by a unique right position. The updates need
neither the true masks on the right nor $\delta$.

\ssec{Overlapping blocks}
Order the right positions of each retained group $G$ cyclically in
public order. There are at least $Z_Gt$ of them and $P_G\le Z_G$, so
we may take the $P_Gt$ consecutive positions beginning at each
position, the \defterm{cyclic start}. Keep all cyclic starts,
including those giving equal subsets, as the indexed collection
$\mathcal B$ of blocks. For a block $B$ of group $G$ put $P_B=P_G$,
$Z_B=Z_G$, $c_B=c_G$, $n_B=P_Bt$ and $w_B=1/n_B$. Each position
belongs to exactly $n_B$ blocks of its group. Hence
\begin{equation}\label{scores:cover}
 \sum_{B\ni i}w_B=1,\qquad
 \sum_B w_BP_B=R,\qquad
 \sum_B w_B n_B=|\mathcal B|=Rt\le t .
\end{equation}

Use the raw law $D_i$ from Lemma~\ref{screens:report} for a position
and the product law $D_B=\prod_{i\in B}D_i$ for a block. A tuple whose
masks are not all present and pairwise disjoint gets the empty mask,
as for an empty individual report. We keep every tuple, so there is no
conditioning on compatibility. The true tuple $E_B=(E_i)_{i\in B}$
hits exactly $n_Br=P_BK$ labels, all at ones.

\subsection{The update at a label}

For a position or block $a'$, let $V_{a',u}$ be the weight function
on its raw reports after $u$ bits. Set $V_{a',0}=1$ and denote the
final function by $V_{a'}=V_{a',n}$. Use caps
$\wcap{i},\wcap{B}$, the largest weights allowed, and constants
\[
 \wcap{i}=2^{3r+48},\qquad \wcap{B}=2^{\lceil1.1P_BK\rceil},\qquad
 \tau=2^{-80},\qquad\varepsilon=2^{-110},\qquad\Lambda=2^{40}
\]
(superseded in Appendix~\ref{finite:learning}, see
Table~\ref{tab:appC}). Start the two scores
$S_B^{\rm ind},S_B^{\rm joint}$ of each block at one. Just before
label $u$ take $y_B=S_B^{\rm joint}/(S_B^{\rm ind}+S_B^{\rm joint})$.

Draw fresh pilots, samples used only for estimates, for each $a'$,
separately for overlapping blocks. Their target law is the
\defterm{tilt}
\begin{equation}\label{scores:tilt}
 \frac{D_{a'} V_{a',u-1}}{\EE_{D_{a'}}V_{a',u-1}} .
\end{equation}
Let $p^*_{a'}$ be its probability of hitting the current label. From the
empirical frequency $\widehat p_{a'}$ compute the \defterm{estimate}
\[
 p_{a'}=\min\{1-\varepsilon,\max(0,\widehat p_{a'}-\varepsilon)\}.
\]
When $|\widehat p_{a'}-p^*_{a'}|\le\varepsilon$ we have
$p_{a'}\le p^*_{a'}\le p_{a'}+2\varepsilon$.

Use these estimates and mixing coefficients in \eqref{power:loss}.
By Lemmas~\ref{enclosure:lemma} and~\ref{power:lemma} we can use
the rational multiplier $\lambda$ of Appendix~\ref{power:sec},
within $2^{-60}$ in value of the maximum of $\Ltot{1}$.
The coin of \eqref{power:coin} satisfies
\begin{equation}\label{scores:coin}
 -\log_2\coin{\bit}
 \le \frac{\mu\Ltot{\bit}(\lambda)}{\ln 2}+\bit\nu+2^{-32}.
\end{equation}
Only now does Supply read the prescribed bit or Guess draw the
coin. Both orders use the same multiplier for the following updates.

For the observed bit $\bit$, let the factor $F_{a'}$ on a report
be one on a miss and $\bit\lambda\gamma_{a'}$ on a hit, with
$\gamma_i=1$ and $\gamma_B=\beta$. Update exactly by
\begin{equation}\label{scores:update}
 \begin{aligned}
 \bar F_{a'}&=\begin{cases}
 1-p_{a'} &(\bit=0),\\
 1+(\lambda\gamma_{a'}-1)p_{a'}+4\Lambda\varepsilon &(\bit=1),
 \end{cases}\\
 V_{a',u}&=\tau+\min\{\wcap{a'},(1-\tau)V_{a',u-1}F_{a'}/\bar F_{a'}\}.
 \end{aligned}
\end{equation}
A report \emph{clips} when the second argument of the minimum is at
least $\wcap{a'}$. On every history
$\tau\le V_{a',u}\le\wcap{a'}+\tau$. We store the update data and
evaluate a weight by replaying the updates on a single report.

The two score factors from the mixture are
$f_{B\bit}^{\rm ind}=\exp(-\Lind{B}{\bit}/n_B)$ and
$f_{B\bit}^{\rm joint}=\exp(-\Ljoint{B}{\bit}/n_B)$. For
$o\in\{\mathrm{ind},\mathrm{joint}\}$ multiply $S_B^o$ exactly by
a positive dyadic $\widehat f_{B\bit}^o$ satisfying
\begin{equation}\label{scores:round}
 \exp(-\tsc)f_{B\bit}^o\le\widehat f_{B\bit}^o\le f_{B\bit}^o,\qquad
 \tsc=2^{-80}.
\end{equation}
The current coin uses the unrounded factors. The next mixing
coefficient uses the actual updated scores.

\subsection{Sampling at a fixed history}

\begin{lemma}[Conditional draws]\label{scores:draw}
Given a history through label $u$, clock $\log_2\wcap{a'}+82$ gives
a flag with probability at least $1/8$ and conditional law exactly
$D_{a'}V_{a',u}/\EE_{D_{a'}}V_{a',u}$. The rates for an individual
and a block in the group of $B$ are at most
\[
 \alpha(R-Z_B),\qquad
 \alpha(R-Z_B)+1.1P_B/2\le\alpha(1-R),
\]
respectively. This holds even on inaccurate histories (superseded in
Appendix~\ref{finite:learning}, see Table~\ref{tab:appC}).
\end{lemma}
\begin{proof}
Clear denominators by a single positive integer $\mathrm{den}$ for
all reports of this law at the given history. Starting at one,
multiply at each label by the denominators of both possible factors
$(1-\tau)F_{a'}/\bar F_{a'}$ and of $\tau$. The cap is integral.

Draw from the raw law, including its empty outcomes. Use
$\lceil\log_2(2\wcap{a'}\mathrm{den})\rceil$ fair bits and flag a rank
starting at zero if it is below $\mathrm{den}\,V_{a',u}$. The
acceptance probability is $V_{a',u}/(2\wcap{a'})$ times a common
factor greater than $1/2$. This common padding preserves the tilt even
when the denominator in lowest terms depends on the report. Since
$V_{a',u}\ge\tau$, the initial flag probability is at least
$\tau/(4\wcap{a'})$, and Lemma~\ref{weak} gives the claim.

Lemma~\ref{screens:report} gives raw rate $\alpha(R-Z_B)-3h/2$. Taking
at most $t$ independent raw draws for a tuple costs only a constant
factor. The clock adds $(\log_2\wcap{a'})/(2K)$ in rate up to constant
factors in time. For individuals use $r=hK$. For blocks use
$1.1P_B\le2a(Z_B-(2R-1))$ from \eqref{parameters:clock} and
$\alpha\ge a$.
\end{proof}

Use
\[
 \nsmp=2^{220}(\bitlen{K}+30),\qquad
 \natt=8\lceil\log_2(16tK\nsmp)\rceil
\]
samples per estimate and independent attempts per sample,
respectively. Take the first flag, counting a miss if all attempts
fail. Given the past, the probability of any shortage in one
estimate is at most $\nsmp(7/8)^{\natt}\le1/(16tK)$ since
$(7/8)^8<1/2$. Given that all samples for this estimate are
available, they are independent with law \eqref{scores:tilt}. The
probability of a frequency error exceeding $\varepsilon$ is at most
\[
 2\exp(-2\nsmp\varepsilon^2)=2\exp(-2(\bitlen{K}+30))\le1/(16tK)
\]
since $K<2^{\bitlen{K}}$ and $t\le32000$. Indeed, for a centered hit
indicator $\tilde x$ the function $\kappa(\theta)=\ln\EE\exp(\theta\tilde x)$ satisfies
$\kappa(0)=\kappa'(0)=0$. Its second derivative is the variance of a Bernoulli
variable under an exponential tilt, at most $1/4$. Thus $\kappa(\theta)\le\theta^2/8$,
and Markov's inequality for the exponential of the sum at
$\theta=\pm4\varepsilon$ gives the two tails. An \emph{accurate} history has
all samples present and all frequencies within tolerance. The
conditional union bound over at most $2tK$ estimates gives such
histories probability at least $3/4$ in Supply given true acquisition.

Let the history $\hist$ record the empirical estimates and availability
at each label, and write $\Psup(\hist)$ for its probability in Supply
given true acquisition. This is the probability written $\mu_h$ in
Section~\ref{plan}; from Appendix~\ref{parameters:sec} on $h=1/t$ and
$\mu$ is the tangent slope. On $\hist$ let $\pi_{\hist}$ be the product
of the actual guessing probabilities of the true bits. Then
\begin{equation}\label{scores:history}
 \PP_{\rm Guess}(\hist,\text{true cut word}\mid\text{true prefix})
      =\Psup(\hist)\,\pi_{\hist}.
\end{equation}
Indeed, after each common past the pilots use only the prefix, public
pattern and observed history and bits. The two orders have identical
conditional laws for these samples. Multiplying those probabilities and,
in Guess, the probabilities of choosing the prescribed bits proves the
identity. In the quantum implementation retain the records on orthogonal
wires and use only the indicated controls for fresh work. The identity
gives joint probability before conditioning on correct guesses.
Acquisition probabilities enter separately.

\subsection{From scores to gains in report weight}

Fix an accurate history on the true cut word. In \eqref{scores:update},
$\bar F_{a'}$ bounds the mean factor $F_{a'}$ under \eqref{scores:tilt}
from above, at zero by $p_{a'}\le p^*_{a'}$. At one the estimation
error is at most $2\varepsilon|\lambda\gamma_{a'}-1|\le4\Lambda\varepsilon$,
also when $\lambda<1$. Multiplying by the previous raw mean gives
\begin{equation}\label{scores:mean}
 \EE_{D_{a'}}V_{a',u}
 \le\tau+(1-\tau)\EE_{D_{a'}}V_{a',u-1}\le1
\end{equation}
by induction. For an individual law in a group $G$,
\eqref{screens:raw} gives
\[
 \log_2(\wcap{i}D_i(E_i))\ge8+r(3-c_G-\delta)>0
\]
since $\delta\le1.035$ and $c_G+1.035<3$. Thus a true individual
report cannot clip. Its contribution alone would exceed one.

Every true report $E_{a'}$ has a positive factor, since it can
hit only at a one. At an unclipped update on bit $\bit$,
\begin{equation}\label{scores:increment}
 \ln\frac{V_{a',u}(E_{a'})}{V_{a',u-1}(E_{a'})}
 \ge \ln F_{a'}(E_{a'})+\Lloc{a'}{\bit}-\xi,\qquad
 \xi=2\tau+8\Lambda\varepsilon .
\end{equation}
Indeed $-\ln(1-\tau)\le2\tau$, and the denominator before padding
at one is at least $1/\beta>1/2$. Adding $4\Lambda\varepsilon$
increases its log by at most $8\Lambda\varepsilon$.

\ssec{Comparing the tests}
The next argument works on every realized history. Let $\bit_u$ be
the observed bit at label $u$ and mark a loss taken there by $(u)$.
Write $S_B=S_B^{\rm ind}+S_B^{\rm joint}$ and $S'_B$ for the
updated sum. Our choice of $y_B$ and \eqref{scores:round} give
\[
 \frac{S'_B}{S_B}
   =(1-y_B)\widehat f_{B\bit_u}^{\rm ind}
       +y_B\widehat f_{B\bit_u}^{\rm joint}
   \le \exp\big(-\Lmix{B}{\bit_u}(u)/n_B\big).
\]
The product of these ratios is the final sum divided by two.
Bound that sum below by either final score, a product of its own
rounded factors. The lower bound in \eqref{scores:round} then gives
\begin{equation}\label{scores:telescope}
 \sum_u\Lmix{B}{\bit_u}(u)
 \le \min\Big\{\sum_u\Lind{B}{\bit_u}(u),
               \sum_u\Ljoint{B}{\bit_u}(u)\Big\}
       +n_B\ln2+n_Bn\tsc .
\end{equation}
Multiplying by $w_B=1/n_B$ leaves $\ln2+n\tsc$ per cyclic start. Thus
apart from rounding this \defterm{regret}, the excess over the better
test, costs one bit per cyclic start before applying the slope $\mu$
(superseded in Appendix~\ref{finite:learning}, see
Table~\ref{tab:appC}). The choice of test can depend on the entire
history and requires no independence across blocks.

\ssec{Handling a clipped tuple}
Return to an accurate history on the true cut word. Let $u_B=n$
if the true tuple never clips, and otherwise take any label where
it clips. Use its weight immediately after that update. Define
\defterm{gains}, the logarithms of the weights of true reports, by
\[
 \Gind{B}=\sum_{i\in B}\log_2 V_i(E_i),\qquad
 \Gjoint{B}=\log_2 V_{B,u_B}(E_B).
\]
In Appendix~\ref{completion:sec} we will draw from the individual
tilts and test the tuple using a weight ratio capped at
$2^{\lceil\sigma P_BK\rceil}$. Accordingly put
\begin{equation}\label{scores:gain}
 \Gmin{B}=\min\{\Gjoint{B},\Gind{B}+\sigma P_BK\},\qquad
 \Gbar=\frac{\sum_B w_B\Gmin{B}}{RK}.
\end{equation}
Here $\Gbar$ is the normalized gain. Since $\sum_B w_BP_B=R$, some
block has $\Gmin{B}/(P_BK)\ge\Gbar$. The selected label and these
gains occur only in the analysis.

\begin{prop}\label{scores:comparison}
On every accurate history $\hist$ on the true cut word, either some
$\Gind{B}\ge\delta P_BK$, or
\begin{equation}\label{scores:bound}
 -\log_2\pi_{\hist}
 \le RK[\mu(\Gbar-\sigma)+\nu]+32t+10^{-9}K
\end{equation}
(superseded in Appendix~\ref{finite:learning}, see Table~\ref{tab:appC}).
\end{prop}
\begin{proof}
Assume $\Gind{B}<\delta P_BK$ for every block. Let $\ind_{B,u}$
indicate that $\bit_u=1$ and the true owner lies in $B$. Then
$\sum_B w_B\ind_{B,u}=\bit_u$ and $\sum_u\ind_{B,u}=P_BK$. Write
$\lambda^{\rm own}_B=\sum_u\ind_{B,u}\ln\lambda_u$ using the common
multiplier $\lambda_u$ at each label. By \eqref{power:loss},
\[
 \sum_u\Ltot{\bit_u}(\lambda_u)
  =\sum_B w_B\Big(\lambda^{\rm own}_B+\sum_u\Lmix{B}{\bit_u}(u)\Big).
\]
Add the same $\lambda^{\rm own}_B$ to the two comparisons in
\eqref{scores:telescope}. The individual true reports have total
log factor $\ind_{B,u}\ln\lambda_u$ in $B$ at label $u$.
Since none clips, summing \eqref{scores:increment} gives
\[
 \lambda^{\rm own}_B+\sum_u\Lind{B}{\bit_u}(u)
 \le\Gind{B}\ln2+n_BK\xi.
\]
If the true tuple never clips, its factor includes $\beta$ at each of
its $P_BK$ hits. The joint loss includes $J$ at all $RK$ ones. Thus
\eqref{scores:increment} and \eqref{enclosure:discount} give
\[
 \begin{aligned}
 \lambda^{\rm own}_B+\sum_u\Ljoint{B}{\bit_u}(u)
 &\le\Gjoint{B}\ln2-P_BK\ln\beta+RKJ+K\xi\\
 &\le(\Gjoint{B}-\sigma P_BK)\ln2+K\xi .
 \end{aligned}
\]
The lesser bound is at most $(\Gmin{B}-\sigma P_BK)\ln2+n_BK\xi$. If the
tuple clips, then $\Gjoint{B}\ge1.1P_BK>\Gind{B}+\sigma P_BK$ since
$\delta\le1.035$ and $\sigma<.035$. Then
$\Gmin{B}-\sigma P_BK=\Gind{B}$, so the individual comparison alone
gives the same bound.

Weight \eqref{scores:telescope} with the added term by $w_B$ and
sum. By \eqref{scores:cover} and $n\le K$,
\[
 \sum_u\Ltot{\bit_u}(\lambda_u)
 \le RK(\Gbar-\sigma)\ln2+t\ln2+Kt(\xi+\tsc).
\]
Summing \eqref{scores:coin} counts the intercept $\nu$ exactly $RK$
times and the comparison at most $\mu t\le32t$ bits. The error per
label is at most
\[
 2^{-32}+\frac{32\cdot32000}{.69}
     (2\tau+8\Lambda\varepsilon+\tsc)<10^{-9}
\]
since $\ln2>.69$. This proves \eqref{scores:bound}.
\end{proof}

\ssec{Precision and work}
The score factors lie in $[2^{-112},2^{41}]$ by Appendix~\ref{power:sec}.
Enclose each to width $2^{-210}$ and floor the lower endpoint to mesh
$2^{-210}$. The relative loss is at most $2^{-97}$ and the log loss at
most $2^{-96}$ nats, proving \eqref{scores:round}. Store the products
exactly with denominator $2^{210u}$ at label $u$. Both numerators have
$O(K)$ bits, so we use the exact ratio $y_B$ even when the two scores
differ by an exponential factor.

The estimates have denominators dividing $2^{110}\nsmp$. The multiplier
has bounded bit length, and $\bar F_{a'}$ is at least $\varepsilon$ at
zero and $1/\beta$ at one. Thus the rational updates and the common
denominator of Lemma~\ref{scores:draw} use polynomially many bits.
Reserve a public upper bound for each rank width, using the required
initial bits on each history. Replaying the updates by scans, updating
scores and generating these operations take polynomial overhead. Execute
every attempt even after a flag. Each amplification holds the preceding
history fixed and includes all private records and scratch in its zero
test. We count each pilot slot and its inverse wherever used.

\section{Completing a block of right positions}\label{completion:sec}

This appendix recovers a block (Lemma~\ref{completion:success}) and assembles
the complete trial (Proposition~\ref{completion:trial}) from the raw law of
Lemma~\ref{screens:report}, the weighted draws of Lemma~\ref{scores:draw} and
the comparison of Proposition~\ref{scores:comparison}.
The scores compare two ways of weighting a tuple. To use the comparison we
must produce the tuple within the time left for verification. We start with
independent individual draws. A second test can use the block weight from any
earlier update, at the cost of a small additional clock. Its probability bound
holds for a specified tuple even if the test rarely passes.

Use the parameters of Appendix~\ref{parameters:sec}, an input solver at rate
$a\le\alpha\le1.001$ and ideal value calls. For the analysis fix a feasible
threshold, boundaries admitting a solution at that threshold, the resulting
true masks and a public pattern from Lemma~\ref{screens:successor}. The loss of
probability $p>0$ is $-\log_2 p$ bits. By Lemma~\ref{weak}, a clock $q$ at
fixed controls adds $q/(2K)$ to the rate including inverse calls, up to
polynomial factors.

\ssec{A test using a saved weight} Fix an accurate history on the true cut
word and a block $B$. Use the product law $D_B$ of Appendix~\ref{scores:sec}.
For a tuple $\mathbf Y=(Y_i)_{i\in B}$ put
\[
 V^{\otimes}_B(\mathbf Y)=\prod_{i\in B} V_i(Y_i),\qquad
 \bar V^{\otimes}_B=\EE_{D_B}V^{\otimes}_B=\prod_{i\in B}\EE_{D_i}V_i.
\]
The floor and \eqref{scores:mean} give $0<\bar V^{\otimes}_B\le1$. For a label
index $u\in\{1,\ldots,n\}$ use the block weight $V_{B,u}$ immediately after
its update. Set
\begin{equation}\label{completion:snapshot}
 \qsig=\lceil\sigma P_BK\rceil,\qquad
 \widehat V_{B,u}(\mathbf Y)
 =\min\{V_{B,u}(\mathbf Y),\,2^{\qsig}V^{\otimes}_B(\mathbf Y)\}.
\end{equation}
In particular $\EE_{D_B}\widehat V_{B,u}\le1$ by \eqref{scores:mean}. We
evaluate both weights on the same tuple by replaying the stored updates.

\begin{lemma}\label{completion:ratio}
On these controls a \defterm{direct draw}, a tuple drawn from the individual
tilts, is flagged and equal to the true tuple $E_B$ with probability at least
$8^{-n_B}D_B(E_B)2^{\Gind{B}}$. A \defterm{second draw}, a direct draw
followed by a ratio test against the block weight saved at label index $u$, is
flagged and equal to $E_B$ with probability at least
\[
 8^{-n_B}D_B(E_B)\widehat V_{B,u}(E_B)/16 .
\]
The direct draw has rate at most $\alpha(R-Z_B)$. The second draw has rate at
most $\alpha(R-P_B)$.
\end{lemma}
Appendix~\ref{finite:sec} replaces \eqref{completion:snapshot} and this lemma (Table~\ref{tab:appC}).
\begin{proof}
Take independent fresh draws for all $i\in B$ using Lemma~\ref{scores:draw}
with their final weights and clocks $\log_2\wcap{i}+82$. The joint probability
$\flagp_{\rm all}$ of all flags is at least $8^{-n_B}$. Conditional on these
flags the tuple has law $D_B V^{\otimes}_B/\bar V^{\otimes}_B$. The direct
bound follows since $V^{\otimes}_B(E_B)=2^{\Gind{B}}$.

For the second draw require all these flags and an additional acceptance with
target probability $\widehat V_{B,u}/(2^{\qsig}V^{\otimes}_B)$. All weights
are positive. For a rational target $\mathrm{num}/\mathrm{den}$ in $[0,1]$,
use $\lceil\log_2\mathrm{den}\rceil$ bits and accept a rank below
$\mathrm{num}$. The acceptance probability is between half the target and the
target. The rank length may depend on the tuple, using an initial segment of a
register of public capacity. The product and ratio have polynomial bit length
since the factors do and $n_B\le t$. Here we need only the two inequalities.
The common padding in Lemma~\ref{scores:draw} is what made the preceding
conditional law exact.

Let $\flagp$ be the probability of the combined flag and $\flagp_E$ the
probability that it is raised with the tuple $E_B$. Then
\[
 \flagp\le\frac{\flagp_{\rm all}\EE_{D_B}\widehat V_{B,u}}
               {2^{\qsig}\bar V^{\otimes}_B},\qquad
 \flagp_E\ge\frac{\flagp_{\rm all}D_B(E_B)\widehat V_{B,u}(E_B)}
               {2^{\qsig+1}\bar V^{\otimes}_B}>0
\]
by \eqref{screens:raw}. Apply clock $\qsig$ to the whole draw, including the
individual flags, with $u$ fixed. The resulting probability of the true tuple
is at least
\[
 \frac{\flagp_E}{8}\min\{2^{\qsig},1/\flagp\}
 \ \ge\ \frac{\flagp_{\rm all}D_B(E_B)\widehat V_{B,u}(E_B)}
   {16\max\{\bar V^{\otimes}_B,\flagp_{\rm all}\EE_{D_B}\widehat V_{B,u}\}}
 \ \ge\ \frac{\flagp_{\rm all}D_B(E_B)\widehat V_{B,u}(E_B)}{16}.
\]
The estimate also holds for $\qsig=0$. All block pilots precede this clock.

There are at most $t$ individual draws. By Lemma~\ref{scores:draw} and
$2a(Z_B-P_B)\ge\sigma P_B$ from Appendix~\ref{parameters:sec}, the rate
including the additional clock is at most
\[
 \alpha(R-Z_B)+\sigma P_B/2\le\alpha(R-P_B)
\]
since $\alpha\ge a$. Ceilings here and below cost constant factors in time.
\end{proof}

\ssec{Choosing a group, a block and a label index} A \defterm{plain trial} is
Supply with independent raw reports from $D_B$ and no weights; an
\defterm{updated trial} is Supply or Guess with pilots and weight updates.
Once the left masks have been obtained, choose a retained group with one fair
bit if there are two. Within it choose a cyclic start by padded rank. In an
updated trial choose the direct draw or the second draw fairly. For the latter
choose $u$ by padded rank among the $n$ label indices. These \defterm{choice
bits} number at most $1+15+1+\bitlen{K}$ since $t\le32000$ and $1\le RK\le
n\le K$. Overflow fails.

Keep the choice bits and the acquisition and pilot records fixed during the
\defterm{completion}, which runs from the block draw through verification as
follows. Make the indicated draw, requiring its flag in the updated trial.
Require all masks to be present, of the prescribed size, pairwise disjoint and
contained in the acquired right union. Solve the remaining right positions on
the remaining labels. Check real paths for all positions, their joining
states, the full label set and the threshold, excluding unavailable paths. On
the true left masks and true tuple, the restriction property gives the true
residual assignment. The interval verifier recovers real paths attaining the
required costs.

Use the \defterm{completion clock} $\lceil c_B P_BK\rceil$ on this entire
completion. In particular the group choice is outside this clock. Use separate
slots for the groups, each with its own sizes and clocks, and select by a
scan. Keep each unselected record and use legal dummy inputs with failure
flags on malformed controls. The residual costs $\alpha(R-P_B)$ in rate. The
interval checks fit since $3h\le\alpha(R-Z_B)$, and the plain raw draws fit by
Lemma~\ref{screens:report}. By Appendix~\ref{parameters:sec},
\[
 c_B P_B\le 2a(P_B-(2R-1))\le 2\alpha(P_B-(2R-1)).
\]
Thus the completion costs at most $\alpha(R-P_B)+c_B P_B/2\le\alpha(1-R)$ in
rate. The earlier pilots stay outside the clock $\qsig$ and this clock.

\begin{lemma}\label{completion:success}
Given true left masks, the plain trial at $\delta=0$ succeeds in completion
with loss at most $43t+\bitlen{K}+24$ bits. In an updated trial, on each
accurate history on the true cut word, the same bound holds if some
$\Gind{B}\ge\delta P_BK$. Otherwise there is a block $B$ for which the loss is
at most
\begin{equation}\label{completion:loss}
 43n_B+\bitlen{K}+24+P_BK\pos{\delta-\Gbar} .
\end{equation}
These bounds include the random choices of group and cyclic start.
\end{lemma}
Appendix~\ref{finite:sec} replaces the choice bits and this lemma (Table~\ref{tab:appC}).
\begin{proof}
For every block, independence and \eqref{screens:raw} give
\[
 D_B(E_B)\ge 2^{-40n_B-(c_B+\delta)P_BK}
\]
since $n_B r=P_BK$. In the updated trial take the direct draw for a block with
$\Gind{B}\ge\delta P_BK$ if one exists. In the other case, by
\eqref{scores:cover} and \eqref{scores:gain}, some block satisfies
$\Gmin{B}\ge\Gbar P_BK$. For that block use the second draw with the label
index $u_B$ of \eqref{scores:gain}, which can be the last. By
\eqref{completion:snapshot},
\[
 \log_2\widehat V_{B,u_B}(E_B)
 =\min\{\Gjoint{B},\qsig+\Gind{B}\}\ge\Gmin{B} .
\]
These choices only identify favorable ranks in the analysis.

Write $\Gamma'_B=\Gind{B}$ for the direct choice and $\Gamma'_B=\Gmin{B}$ for
the second. By Lemma~\ref{completion:ratio}, before the completion clock,
verification on the favorable choices has probability at least
\[
 2^{-43n_B-4-(c_B+\delta)P_BK+\Gamma'_B}.
\]
This also holds for the plain draw with $\Gamma'_B=0$. The completion clock
gives at least $2^{-43n_B-4-3-\pos{\delta P_BK-\Gamma'_B}}$. Counting the
choice bits adds at most $17+\bitlen{K}$ to the loss. This proves the claims,
including when the favorable group or label index varies with the history.
\end{proof}

\ssec{Paying for the acquisition}
\begin{prop}\label{completion:trial}
At each feasible threshold some public pattern gives an ideal trial with
success probability at least $1/8$ at rate at most
\[
 \alpha(1-R)+Q/2+10^{-9}.
\]
\end{prop}
Appendix~\ref{finite:sec} replaces this proposition and
\eqref{completion:outer} (Table~\ref{tab:appC}).
\begin{proof}
Use the pattern of Lemma~\ref{screens:successor}. Choose plain or updated by a
fair bit. The plain trial uses Supply. The updated trial chooses Supply or
Guess fairly. By Lemma~\ref{screens:acquisition} the true left choice in
Supply has probability at least $2^{-KH(R)-1}$ and the true prefix in Guess
has probability at least $2^{-Kp_0-16}$. Here $H(R)\le Q$. Guess completes the
left solve after choosing the cut word. A true prefix and cut word give the
same left masks as true Supply.

If $\delta=0$, the plain trial alone contributes at least
$2^{-KQ-43t-\bitlen{K}-26}$ by Lemma~\ref{completion:success}. Suppose
$\delta>0$. For each accurate supplied history $\hist$, consider its
probability in the updated trial. At true acquisition the Supply contribution
before completion has history factor $\Psup(\hist)$. In Guess the joint factor
for this history and the true cut word is $\Psup(\hist)\pi_{\hist}$ by
\eqref{scores:history}. In both orders the pilots see only the acquired
prefix, the public pattern and the already observed history and bits. Retain
private acquisition records separately. The identity concerns joint
probability before any conditioning on a correct guess. It therefore permits
the choice of which order to count to depend on the entire history.

Count Supply if some $\Gind{B}\ge\delta P_BK$ or if $\Gbar\ge\delta$. In this
case the completion loss is at most $43t+\bitlen{K}+24$. Otherwise count Guess
and use the block in \eqref{completion:loss}. By
Proposition~\ref{scores:comparison} and \eqref{scores:bound},
\[
 -\log_2\pi_{\hist}
 \le RK\big[\mu(\Gbar-\sigma)+\nu\big]+32t+10^{-9}K .
\]
Since $\Gbar<\delta$ and $R\mu\ge P_B$, \eqref{screens:charge} gives
\[
 \begin{aligned}
 p_0+R\big[\mu(\Gbar-\sigma)+\nu\big]+P_B(\delta-\Gbar)
 &\le p_0+R\big[\mu(\delta-\sigma)+\nu\big]\\
 &\le Q .
 \end{aligned}
\]
Including the two fair bits and using $n_B\le t$, the order counted on this
history contributes success probability at least
\[
 \Psup(\hist)\,2^{-K(Q+10^{-9})-75t-\bitlen{K}-42}.
\]
The accurate histories have Supply probability at least $3/4$. Summing gives a
success probability of at least $2^{-K(Q+10^{-9})-75t-\bitlen{K}-43}$, also
valid in the plain case. The algorithm never tests $\delta$, accuracy or true
gains.

Finally apply the outer clock
\begin{equation}\label{completion:outer}
 \lceil K(Q+10^{-9})\rceil+80t+\bitlen{K}+128
\end{equation}
to the whole preparation including the choices of orders, pilots and the
choice bits of the completion. This gives the stated ideal success. The
acquisitions, pilots and completions each fit rate $\alpha(1-R)$ by
Lemmas~\ref{screens:acquisition} and~\ref{scores:draw} and the completion
charge above. The number of pilot attempts is polynomial and $t$ is fixed.
Thus the additional rate of \eqref{completion:outer} is at most
$(Q+10^{-9})/2$ up to polynomial factors, proving the bound.
\end{proof}

\section{Iteration and the cost of a complete search}\label{ledger:sec}

This appendix proves Theorem~\ref{opening:tour}: it iterates
Proposition~\ref{completion:trial} over the seed of Lemma~\ref{seed} and
bounds time, space and composition depth.

\begin{proof}[Proof of Theorem~\ref{opening:tour}]
Start with the seed of Lemma~\ref{seed}. It has rate $1.0000001$; we start the
iteration from the weaker bound $\alpha^{(0)}=1.000001$. An improvement step
applies Proposition~\ref{completion:trial} to the solver of the preceding
step. We check that the interface of a solver is preserved.

\ssec{Costs before the outer search} At the favorable public pattern a
threshold test with ideal value calls has success at least $1/8$ after
\eqref{completion:outer}. Every public pattern obeys the time bound,
regardless of its success. The following table lists the largest relevant
rates on a branch with block $B$.
\begin{center}
\begin{tabular}{@{}ll@{}}
\toprule
Operation & Rate charged on $K$ labels\\
\midrule
Acquire the cut or finish the left assignment & $\alpha(1-R)$\\
Individual reports with updates & $\alpha(R-Z_B)$\\
Updated block draw and residual solve & $\alpha(R-P_B)$\\
Check all intervals with fixed masks & $3h$\\
Completion including its search & $\alpha(R-P_B)+c_B P_B/2$\\
\bottomrule
\end{tabular}
\end{center}
The preparation also pays for block estimates in Appendix~\ref{scores:sec}.
They fit the left-side rate by Lemma~\ref{scores:draw}. The acquisition and
pilot work is outside the completion clock. The completion rate is at most
$\alpha(1-R)$, as proved in Appendix~\ref{completion:sec}. Thus the outer
search adds its cost to the exponent of the costliest operation on a branch.

\ssec{From ideal to physical trials} For a threshold $T_0$ use the shifted
test from Section~\ref{tour:access}. After search, check the actual masks and
reconstruct each interval by the exact verifier of Lemma~\ref{seed}. It uses
the original time steps and returns minimizing paths with transition
identifiers. Verify their concatenation, including the closing arc at the
root. Paths on the private chains of the current level are excluded by the
shifted threshold. Chains inherited from a parent are genuine transitions of
the child. These checks use the same $3h$ rate. Retain the output only if the
final check passes.

Count the slots for child values, including all attempts, every pilot, test,
reversed preparation, disabled branch, and the final check. Use the public
stage clocks of Appendix~\ref{screens:clocks} and the full outer clock
\eqref{completion:outer} when computing the bound $\nslot$ of
Section~\ref{sec:seed}. Its binary length is polynomial. With
$\omega=\lceil\log_2\nslot\rceil+10$, the conversion of that section applies
to the final event, including its fresh check. Thus the favorable trial has
success above $1/16$, and any accepted trial supplies a witness. This
justifies threshold bisection and coherent use of the resulting value in the
next improvement step.

\ssec{Generation and space} The number of groups, cyclic starts, window widths
and stages of nested amplification depends on $t$ alone. The boundary
descriptions are enumerated one at a time. At each public size we reserve the
registers for its records and dummy branches, generate the gates by nested
counters and use fixed-address scans. The reflection in each clock tests all
new work, including inner counters and histories, as in Section~\ref{clock}.
No iteration requires storage proportional to the number of repetitions. The
number of attempts at fixed history, bit lengths for evaluating weights and
number of live records are polynomial. This includes the large fixed
coefficient in the number of samples per estimate. Padding each positive child
length by fewer than $t$ changes its time by at most a constant factor at each
level. Empty instances are handled directly. No decrease of the padded length
is needed for termination, since each improvement step calls the preceding
solver.

\ssec{Composition depth} The composition depth (Section~\ref{sec:seed}) is
constant: 25 seed levels, one per balanced division, plus $m=10$, $10$ and
$14$ improvement steps for the three schedules of
Appendix~\ref{parameters:sec}, that is $35$, $35$ and $39$ levels. One
improvement step nests at most $D+3$ clocks, where $D=dt$: at most $D-1$ stage
clocks (Lemma~\ref{screens:report}; $j<D$ by Lemma~\ref{screens:successor}),
then the clock of Lemma~\ref{scores:draw}, the clock $\qsig$, the completion
clock and the outer clock. Thus $D+3=14531$, $8175$ and $3635$; a seed level
has one clock. None of these numbers depends on $k$, $K$ or $N$. Beyond its
rate, a level multiplies the time of its child calls by a polynomial in
$N+\conf$: $N^{O(t)}$ boundary descriptions, a number of public patterns
bounded in terms of $t$, polynomially many bisection tests, passes, attempts
and slots, and a constant for each nested clock (Lemma~\ref{weak}). At
constant depth these factors multiply to a polynomial, of degree $O(mt)$, and
list lengths and confidence parameters stay polynomial.

\ssec{Rates} By \eqref{completion:outer}, the increase due to the outer clock
is $(Q+10^{-9})/2$ up to polynomial factors. Round the bound upwards and
iterate
\begin{equation}\label{eq:iterate}
      \alpha^{(i+1)}=Q/2+(1-R)\alpha^{(i)}+10^{-9},
\end{equation}
where $\allow=10^{-9}$ is the \defterm{allowance} of an improvement step. The
rational checks of Appendix~\ref{parameters:check} verify
$a\le\alpha^{(i)}\le1.001$ at every input and the final rates of
Appendix~\ref{parameters:sec}. The first schedule gives
$\alpha^{(10)}<.995448$. The same directed logarithms give
$\log_2(1.9937)>.995448$ and $\log_2(3.97484)>2(.995448)$. This proves the
theorem.
\end{proof}

\section{Verifying the window schedules}\label{parameters:check}

We specify the arithmetic used for Appendix~\ref{parameters:sec};
Table~\ref{tab:appC} lists what Appendix~\ref{finite:sec} changes. The
accompanying \texttt{verify.py} uses integer and rational operations for the
decisions; it writes \texttt{E}, \texttt{K\_SLOPE}, \texttt{p}, \texttt{V} and
\texttt{U} for $d_1$, $\slope$, $\xp$, $10^9$ and $\overline{\ln(v/(v-1))}$.
The following recurrence and endpoint checks also specify the certificate
independently of the program.

\ssec{Directed logarithms} At scale \(10^{20}\), for \(1\le z\le2\) put
\(u_*=\lfloor10^{20}(z-1)/(z+1)\rfloor\), \(u_0=u_*\) and \(u_{i+1}=\lfloor
u_i u_*^2/10^{40}\rfloor\). A lower bound for \(10^{20}\ln z\) is
\(\sum_{i=0}^{24}\lfloor2u_i/(2i+1)\rfloor\). Adding 126 gives an upper bound.
Indeed, writing \(u=(z-1)/(z+1)\) in this paragraph only, we have
\(0\le10^{20}u^{2i+1}-u_i\le2\) by induction, using \(u\le1/3\) and
\(10^{20}u^{2i+1}(u^2-u_*^2/10^{40})\le2/9\). Each term loses at most five
units and the positive remaining series is bounded by
\(2\cdot10^{20}\cdot3^{-51}/(51(1-1/9))<1\). Use the series at two for the
base constant $\ln2$. For any other evaluation, including a logarithm with
argument two, divide $z$ by $2^{\lfloor\log_2 z\rfloor}$ to enter $[1,2)$ and
add $\lfloor\log_2 z\rfloor$ copies of the bounds on $\ln2$. Write lower and
upper endpoints with underlines and overlines after division by \(10^{20}\).
Use the positive denominator's opposite endpoint for base conversion.

\ssec{Tangent and threshold update} Let \(l\) be the left knot of a cell and
\(l^+=l+1/C\) its right knot. Choose \(v\) by integer bisection in units
\(2^{-30}\). Initialize the lower and upper integers to \(2^{30},2^{31}+1\).
At the floor midpoint test
\[
 \frac{\overline{\ln v}+(v-1)\overline{\ln\frac{v}{v-1}}}{\underline{\ln2}}
      \le (Q-q(l))/R-10^{-8}.
\]
Replace the lower integer on a pass and the upper on a failure until
consecutive. Use the lower integer divided by \(2^{30}\). The final
inequalities are checked directly, so the selection rule need not find a
global maximum. Use
\[
 \underline\mu=v\underline{\ln\tfrac{v}{v-1}},\quad
 \bar\mu=v\overline{\ln\tfrac{v}{v-1}},\qquad
 \bar\nu=\frac{(v-1)\overline{\ln\frac{v}{v-1}}
               -(\underline\mu-1)\underline{\ln v}}
                 {\underline{\ln2}} .
\]
Check \(1<\underline\mu\le\bar\mu<32,\ 0\le\bar\nu\le2\). After obtaining
\(c_2,\sigma\), set
\[
 \begin{aligned}
 s_l&=\flr{\underline{\ln v}/\overline{\ln2}}+\flr{\sigma},&
 \delta_s&=\clr{(c_2+s_l)/(CR\bar\mu)},\\
 s(x)&=s_l-C\delta_s(x-l),&
 q(l^+)&=q(l)+(c_2+s_l-\delta_s/2)/C .
 \end{aligned}
\]
Check \(0<\delta_s<s_l\le1.035\), the endpoint lower bounds on \(s\) and
\(q(l)+R[\bar\mu(s_l-\sigma)+\bar\nu]\le Q\). The upper threshold is
nonincreasing since \(C\delta_s R\bar\mu \ge c_2+s_l\). This proves the cell
inequality in~\eqref{parameters:line}, using \(s(x)-\sigma\ge0\). The extra
group 1 inequality uses the true slope in Appendix~\ref{screens:sec}.

\ssec{Tests for earlier stages} The remaining comparisons are used in
Appendix~\ref{screens:analysis}. The log bounds give
\[
 \begin{gathered}
 H_0=.266208652<H'(d),\quad .58<H'(d_1),\quad L\ln2<2,\\
 A_1=1.139235797\le\log_2(1/d),\qquad
 A_2=.867523669\le(1/d-1)/(2\ln2).
 \end{gathered}
\]
Check both upper bounds on \(q'\) in \eqref{screens:derivatives} by taking the
right knot \(l^+\) on the right-hand side and \(c_2+s_l\) on the left. For the
second line check only \(l<x_0\). Check \eqref{screens:slack} directly for
each group and check
\[
 \begin{gathered}
 c_2+1.035+\slope-b-.58<.34,\qquad c_2+1.035-A_1<b,\\
 (.124+\slope)^2<4\slope\xp(L-1.75),\qquad b>Ld .
 \end{gathered}
\]
For \eqref{screens:projections} use cells with \(l<x_0\) and put
\[
  T^+=\frac{q(l^+)-A_1 l-A_2 l^2}{b},\quad
  F^+(v_0)=\overline{H(d)}-q(l)
             -(d-l^+)(H_0+Lv_0)-b(d-l^+-v_0) .
\]
Here \(\overline{H(d)}\) uses the weighted upper logs of \(1/d,1/(1-d)\). Then
\(T(x)\le T^+\) and \(F_x(v_0)\le F^+(v_0)\) for \(v_0\ge0\). The latter upper
bound is increasing in \(v_0\). Check \(0<2T^+<d-l^+\) and
\(F^+(\min\{l^+,d-d_1\})<0\). If \(l<\xp\) and \(T^+>d-d_1\), check
\(F^+(T^+)<\slope l(d-l^+)/T^+\). This last comparison is required only where
\(T(x)>d-d_1>0\). These substitutions prove both projection comparisons,
including at the cuts. The smallest slack in the two derivative and two \(F\)
comparisons over the three schedules of Appendix~\ref{parameters:sec} exceeds
.002. There are 227 cells per schedule, 209 with positive discount. The
terminal thresholds $q(d)$ exceed \(\overline{H(d)}\) by at least the
surpluses in the table of that appendix. The last rate column follows by the
iteration in Appendix~\ref{ledger:sec}.

\section{Certifying the discount for the power mean}\label{enclosure:sec}

We give the promised rational choice of $\beta,J,\sigma$ for each cell of
Appendix~\ref{parameters:sec}. The first term of \eqref{power:bound} depends on
a continuous frequency $\rho$. The second term depends also on the block size.
We bound it using a preliminary lower bound on that size, so the discount can
be computed before choosing the blocks.

\ssec{Rational tests} With $X=1/v$, $h=1/t$ and $b=2a$, put
\[
 P_0=h\left\lfloor\frac{Z_2 b}{(b+.075(1-X))h}\right\rfloor,
 \qquad n_{\min}=tP_0,\qquad d_0=P_0/R.
\]
Check $n_{\min}>1$ and $0<d_0<1$. After computing the discount and the group
masses, check $P_0\le P_B\le R$ for each block mass $P_B=n_B/t$. If $X\ge.98$,
use $\beta=1$ and $J=\sigma=0$.

For $X<.98$, use the rational upper bounds $\overline{\ln\frac{v}{v-1}}$ on
$-\ln(1-X)$ and $\overline{\ln2}$ on $\ln2$ from Appendix~\ref{parameters:check}. Set
\[
 \begin{aligned}
 \eta&=d_0(1-X),& \beta&=1+\eta,&
 m&=\frac1{(1-X)\overline{\ln\frac{v}{v-1}}}-\frac1X,\\
 H_1&=\frac{m(1-X)}{2d_0},&
 H_2&=\frac{H_1}{X+(1-X)/H_1},&
 \invn{\max}&=\frac1{n_{\min}-1}.
 \end{aligned}
\]
Here $m$ is local and unrelated to the number $m$ of improvement steps. Check
$0<\eta<.05$ and $H_1>1$, which implies $H_2>H_1$. At scale $10^9$ compute
\[
 r_0=\frac{\lfloor10^9\sqrt{4-3/H_2}\rfloor}{10^9},\qquad
 y_0=\frac{2-r_0}{3},\qquad
 G^+=\frac{(1-H_2(y_0-10^{-9})^2)^2}{1-y_0}.
\]
Use the integer square root of $\lfloor10^{18}(4-3/H_2)\rfloor$ for $10^9r_0$.
Check $r_0^2\le4-3/H_2<(r_0+10^{-9})^2$, $10^{-9}<y_0$ and $H_2 y_0^2<1$.
Finally put
\[
 \begin{gathered}
 C_*=\frac{2d_0}{3(1+d_0)}
       \left(1+\frac{(1-X)(1-1/H_1)}{1+\eta}\right),\\
 j_0=G^+(1+\invn{\max}-C_*),\qquad
 J=\frac{j_0\eta^2}{2(1-X)},\qquad
 \sigma=\frac{\eta-\eta^2/2-J/d_0}{\overline{\ln2}}.
 \end{gathered}
\]
Check $j_0\ge(1+\invn{\max})(1-1/H_1)$ and $0<\sigma<.035$.

\begin{lemma}\label{enclosure:lemma}
Under these checks, every block in the cell satisfies \eqref{power:bound} for
all $0<\rho<1$. Also $1\le\beta<1.05$, $0\le J<1$ and
\begin{equation}\label{enclosure:discount}
 P_B\ln\beta-RJ\ge P_B\sigma\ln2 .
\end{equation}
\end{lemma}
Appendix~\ref{finite:sec} replaces these tests and the lemma (Table~\ref{tab:appC}).

\begin{proof}
For $\beta=1$, \eqref{power:bound} and \eqref{enclosure:discount} hold with
equality. Otherwise $J>0$ and $\ln(1+\eta)\ge\eta-\eta^2/2$ gives
\[
 \ln\beta-\frac{R}{P_B}J
 \ge\eta-\frac{\eta^2}2-\frac{J}{d_0}
 =\sigma\overline{\ln2}\ge\sigma\ln2 .
\]
In particular $J\le(P_B/R)\ln\beta<1$.

For $\rho\le X$, \eqref{power:trial} gives $\beta'=\beta$, so the right side
of \eqref{power:bound} increases with $\rho$. It suffices to treat
$X\le\rho<1$. The case $\beta'=1$ is immediate. For $\beta'>1$ put
\[
 \bar\rho=1-\rho,\qquad y=\frac{\rho-X}{1-X},\qquad
 v_0=1-y=\frac{\bar\rho}{1-X},\qquad f=\frac{\beta'-1}{\eta}.
\]
Here $\texp=F(\rho)/(\mu\rho)$. Direct differentiation gives
\[
 \frac{\phi'(X)}{\phi(X)}
 =\frac1{(1-X)(-\ln(1-X))}-\frac1X\ge m .
\]
Since $\mu=\phi(X)$, convexity of $\phi$, \eqref{power:slope} and $F(X)=0$
yield
\[
 \texp\ge\int_X^\rho \frac{m(z-X)}{z}\,dz
    \ge\frac{m(\rho-X)^2}{2\rho}.
\]
On $[0,\texp]$ the derivative of $\beta\exp(-z)$ is at most $-1$. Hence
$\beta'-1\le\eta-\texp$ and $0<f\le1-H_1y^2/\rho$.

If $y\ge1/H_1$, then $f\le1-y=v_0$. Bound the integrand in \eqref{power:bound}
by $z/\bar\rho$ and use $\invn{B}\le\invn{\max}$. The right side is at most
\[
 \frac{\eta^2}{2(1-X)}(1+\invn{\max})\frac{f^2}{v_0}
 \le\frac{\eta^2}{2(1-X)}(1+\invn{\max})(1-1/H_1)\le J.
\]

For $0\le y<1/H_1$ we need a sharper bound on the integral. Now $\rho\le
X+(1-X)/H_1$ implies $0<f\le1-H_2y^2$, hence $y<1/\sqrt{H_2}$. Consider
\[
 G(y)=\frac{(1-H_2y^2)^2}{1-y}
        \qquad(0\le y\le1/\sqrt{H_2}).
\]
In the interior its derivative has the sign of $1-4H_2y+3H_2y^2$. This
quadratic is positive at zero and negative at $1/\sqrt{H_2}$. The maximum
occurs at the smaller root $y_*=(2-\sqrt{4-3/H_2})/3$. Since $y_0-10^{-9}\le
y_*\le y_0$, using the numerator at the left endpoint and the denominator at
the right gives $1=G(0)\le G(y_*)\le G^+$.

Increase the integration limit to $z_*=\eta\max(f,v_0)$ and replace $\beta'-1$
by $z_*$ in the quadratic term as well. Both changes can only increase the
bound. This choice ensures
\[
 d_0\bar\rho\le z_*\le\eta,\qquad
 \frac{z_*^2}{\bar\rho}
 \le\frac{\eta^2}{1-X}\max\{G(y),v_0\}
 \le\frac{\eta^2}{1-X}G^+.
\]
For $0\le z\le z_*$ use
\[
 \frac{\bar\rho}{(1+z)(\bar\rho+z)}
 =1-z\frac{1+\bar\rho/(1+z)}{\bar\rho+z}
 \le1-z\frac{1+\bar\rho/(1+z_*)}{\bar\rho+z_*}.
\]
Multiplying by $z/\bar\rho$, integrating and adding the quadratic term bounds
the right side of \eqref{power:bound} by
\[
 \frac{z_*^2}{2\bar\rho}
 \left[1+\invn{\max}-\frac{2z_*}{3(\bar\rho+z_*)}
                    \left(1+\frac{\bar\rho}{1+z_*}\right)\right].
\]
Since $z_* /(\bar\rho+z_*)\ge d_0/(1+d_0)$ and $\bar\rho\ge(1-X)(1-1/H_1)$,
the bracket is at most $1+\invn{\max}-C_*$. This upper bound is positive by
the check on $j_0$. We obtain $G^+(1+\invn{\max}-C_*)\eta^2/(2(1-X))=J$.
\end{proof}

\section{A sharper price from the block masses}\label{finite:sec}

Theorem~\ref{finite:tour} gives the construction for Theorem~\ref{headline},
and Corollary~\ref{precision:bound} gives the parameters for the final rate.
We keep the cyclic window tests of Appendix~\ref{screens:sec} and change how we
predict membership on the right. Appendix~\ref{scores:sec} mixed the scores of
two predictions, one based on the individual reports and one on the whole
block. Here we average their \emph{losses} and learn the mixing coefficient by
projected gradient steps. This lets the tangent slope depend on the fraction
of the right side covered by a block, at a large constant cost per cyclic
start and a small loss per label. We also vary the raw budget with the prefix,
and a single \defterm{clipping indicator} removes the choice of a past update
in completion.

\ssec{Roadmap}
Table~\ref{tab:appC} lists every earlier statement that changes. Each changed
lemma is restated in full with its new constants as a primed statement
(Lemma~\ref{screens:successor}$'$ replaces Lemma~\ref{screens:successor}),
followed by the changes to its proof. Everything else in
Appendices~\ref{model:sec}--\ref{ledger:sec} is used verbatim.
Appendices~\ref{finite:price}, \ref{finite:windows} and~\ref{finite:learning}
treat the prediction cost, the windows, and learning with completion.
Appendix~\ref{finite:checks} gives the rational checks, and
Appendices~\ref{finite:cost} and~\ref{precision:sec} prove
Theorems~\ref{finite:tour} and~\ref{headline}.

\begin{table}[ht]\centering\small
\caption{Earlier statements changed in this appendix, with the
constants of Theorem~\ref{finite:tour} and, in brackets, those of
Corollary~\ref{precision:bound} where they differ.}\label{tab:appC}
\begin{tabularx}{\linewidth}{@{}>{\raggedright\arraybackslash}p{.27\linewidth}
  >{\raggedright\arraybackslash}p{.2\linewidth}
  >{\raggedright\arraybackslash}X@{}}
\toprule
Earlier statement & Replaced by & New constants\\
\midrule
Tangent $\mu,\nu$ of Appendix~\ref{parameters:sec}; exponent
\eqref{power:trial} & \eqref{finite:line}; $\texp$ before
Lemma~\ref{finite:cross} & $\mu=\phi(X)/\phi(d_0X)$, $1<\mu\le8$ (was
$\le32$), $0<\nu<2$\\
Lemma~\ref{power:lemma} with \eqref{power:loss}, \eqref{power:bound};
Lemma~\ref{enclosure:lemma} & Lemmas~\ref{finite:cross}, \ref{finite:coin},
\ref{enclosure:lemma}$'$ & linear mixture; $1<\beta<1.08$, $0<J<1$,
$0<\sigma<.045$ (were $1.05$, $.035$)\\
$d,\xp,x_0,Z_G$; \eqref{parameters:clock}, \eqref{parameters:line},
\eqref{screens:step}, \eqref{screens:line} & \eqref{finite:screenmass},
\eqref{finite:clock}, \eqref{finite:capcondition} & $d=Cd/C$; $\Omega_1=3$,
$1.81<\Omega_2<3$; $1.045$ for $1.035$; $1.5P$ for $1.1P$; new $2Z_1<R$,
$P>.04$, $c_2+s(x)\le\Omega_2$\\
Lemma~\ref{screens:successor} & Lemma~\ref{screens:successor}$'$ & quotas
$P_Gt$ (were $Z_Gt$); $\delta$ from \eqref{finite:delta}, $\delta\le1.045$;
new \eqref{finite:gap}\\
Lemma~\ref{screens:acquisition} & Lemma~\ref{screens:acquisition}$'$ & Guess
loses $Kp_0+25$ $[31]$ bits (was $Kp_0+16$)\\
\eqref{screens:slack}, Lemma~\ref{screens:earlier} &
Lemma~\ref{screens:earlier}$'$ & $.35$ for $.34$; group 2 slack
$(b+\Omega_2+6h)h$; $H_0,A_1,A_2$ per schedule\\
Lemma~\ref{screens:report}, \eqref{screens:raw} &
Lemma~\ref{screens:report}$'$, \eqref{finite:raw} &
$\rawr=\alpha(R-Z_G)-\Omega_Gh/2$; exponent $56$ $[64]$ (was $40$)\\
Caps, samples, Lemma~\ref{scores:draw} & Lemma~\ref{scores:draw}$'$ &
$\wcap{i}=2^{\lceil\Omega_Gr\rceil+64}$ $[72]$,
$\wcap{B}=2^{\lceil1.5P_BK\rceil}$; clock $+82$ $[+98]$;
$[\tau,\varepsilon,\Lambda=2^{-96},2^{-160},2^{60}$;
$\nsmp=2^{320}(\bitlen{K}+64)]$\\
Coin \eqref{power:coin}, \eqref{scores:coin} & Appendix~\ref{finite:learning}
& $132$ $[176]$ halvings (were $120$); error $2^{-32}$ $[2^{-52}]$ per label\\
Scores, \eqref{scores:round}, \eqref{scores:telescope} & gradient steps,
\eqref{finite:regret} & $2^{74}+K(256^2\,2^{-76}+2^{-88})$
$[2^{111}+K(256^2\,2^{-113}+2^{-120})]$ per cyclic start (was $\ln2+n\tsc$)\\
Clipped tuples, \eqref{scores:gain} & \eqref{finite:marker},
\eqref{finite:markedmean} & $\widetilde V_B$ with $2^{\lceil1.05P_BK\rceil}$;
$\EE\widetilde V_B\le2$\\
Proposition~\ref{scores:comparison}, \eqref{scores:bound} &
Proposition~\ref{scores:comparison}$'$, \eqref{finite:code} & error
$2^{78}t+10^{-9}K$ $[2^{115}t+10^{-12}K]$ (was $32t+10^{-9}K$)\\
\eqref{completion:snapshot}, Lemma~\ref{completion:ratio} &
Lemma~\ref{completion:ratio}$'$ & one draw, probability at least
$8^{-n_B}D_B(E_B)2^{\Gmin{B}}/32$\\
Lemma~\ref{completion:success}, \eqref{completion:loss} &
Lemma~\ref{completion:success}$'$ & $59n_B+33$ $[67n_B+39]$ (was
$43n_B+\bitlen{K}+24$)\\
Proposition~\ref{completion:trial}, \eqref{completion:outer} &
Proposition~\ref{completion:trial}$'$, \eqref{finite:outer} & offset
$2^{79}t+256$ $[2^{116}t+256]$ (was $80t+\bitlen{K}+128$)\\
\eqref{eq:iterate}; Appendix~\ref{parameters:check} &
Appendices~\ref{finite:checks}--\ref{precision:sec} & allowance $10^{-9}$
$[10^{-12}]$; contact $X=W/i_1$; $s_l$ from the charge line; new check
$c_2+s_l\le\Omega_2$\\
\bottomrule
\end{tabularx}
\end{table}

\begin{theorem}\label{finite:tour}
For labeled runs and hence for weighted TSP, each schedule below gives a
solver at rate strictly below $a$. In the construction of
Appendix~\ref{model:sec} we use $t$ positions per improvement step, $M$ on the
right, $C$ cells per unit mass, $Cd$ cells (so the maximum window mass is
$d=Cd/C$) and $m$ improvement steps.
\[
\begin{array}{rrrrrr}
\toprule
 t&M&a&C&Cd&m\\
\midrule
2662&1337&.995499&1331&603&12\\
10500&5274&.99544&500&226&10\\
472000&237087&.9954&1000&453&17\\
9782500&4913782&.99539930&2500&1132&20\\
\bottomrule
\end{array}
\]
The last schedule gives times $\Oh(3.974570^k)$ classically and
$\Oh(1.993633^k)$ quantumly. All schedules retain the space, circuit
generation, no-qRAM, witness and confidence guarantees of
Theorem~\ref{opening:tour}.
\end{theorem}

As in Appendix~\ref{ledger:sec}, a schedule composes $m$ improvement steps
over the seed and a step nests at most $dt+3$ amplifications, where $dt=1206$,
$4746$, $213816$ and $4429516$; its outer clock has offset $2^{79}t+256$.

\subsection{A price for a linear mixture of losses}\label{finite:price}

Write $R=M/t$. As in Appendix~\ref{scores:sec}, each indexed block $B$ has
$n_B=P_Bt$ positions and weight $w_B=1/n_B$. We use the covering identities
\eqref{scores:cover} and a common mass bound $0<P_0\le P_B$ with
$d_0=P_0/R<1$. The argument below replaces the one-bit estimates of
Appendices~\ref{power:sec} and~\ref{enclosure:sec}.

We measure local losses in nats and prices in bits. For $0<z<1$ put
\[
 \phi(z)=\frac{-\ln(1-z)}{z},\qquad
 \Nper(z)=\frac{\Hnat(z)}z
 =\ln(1/z)+\frac{1-z}{z}\ln\frac1{1-z},
\]
where $\Hnat$ is binary entropy in nats. Fix a contact frequency $0<X<1$ and
an intercept $\nu_*\ge0$ in nats. Define
\begin{equation}\label{finite:line}
 \mu=\frac{\phi(X)}{\phi(d_0X)},\qquad
 \texp_0(\rho)=\ln(1/\rho)+\frac{\nu_*-\Nper(\rho)}{\mu},
 \qquad \nu=\frac{\nu_*}{\ln2}.
\end{equation}
This tangent replaces that of Appendix~\ref{parameters:sec}. We will use
$1<\mu\le8$. Set
\begin{equation}\label{finite:contact}
 \begin{gathered}
 \beta'_0=\frac{1-d_0X}{1-d_0},\qquad
 \beta_0=\beta'_0\exp(\texp_0(X)),\\
 J_0=\ln\beta'_0+\frac{1-X}{X}\ln(1-d_0X).
 \end{gathered}
\end{equation}
Two tangent tests in Appendix~\ref{finite:checks} will give
\begin{equation}\label{finite:support}
 \texp_0(\rho)\ge0,\qquad
 \texp_0(\rho)+(1-\rho)/4>\beta_0-1\qquad(0<\rho<1).
\end{equation}
For the algorithm we choose rational parameters satisfying
\begin{equation}\label{finite:discount}
 \begin{gathered}
 1<\beta\le\beta_0,\qquad \beta<1.08,\qquad
 0<J<1,\qquad J\ge J_0,\\
 0<\sigma<.045,\qquad \sigma\ln2\le\ln\beta-J/d_0 .
 \end{gathered}
\end{equation}
In particular $P_B\ln\beta-RJ\ge P_B\sigma\ln2$ for every block, as in
\eqref{enclosure:discount}, since $P_B\ge P_0=d_0R$.

\ssec{Choice of slope}
To see where the price comes from, put $v=1/X$ and for $z>1$ define
\[
 \Eper_*(z)=z\log_2 z-(z-1)\log_2(z-1),\qquad
 \Delta_*(v)=\Eper_*(v/d_0)-\Eper_*(1/d_0).
\]
Here $1/d_0=R/P_0$ measures how many blocks of mass $P_0$ would fill the right
side. It can be nonintegral, and the actual blocks can overlap. Substitution
in \eqref{finite:contact} gives
\[
 \ln\beta_0-J_0/d_0=\texp_0(X)+(\ln2)\Delta_*(v)-\ln v.
\]
Thus for $\sigma_0=(\ln\beta_0-J_0/d_0)/\ln2$, the line $\mu(s-\sigma_0)+\nu$
has value $\Eper_*(v)$ at $s=\Delta_*(v)$. Its slope there is
$\Eper_*'(v)/\Delta_*'(v)=\mu$ by \eqref{finite:line}. We next prove a uniform
bound that lets us use this contact even with unequal masses and rounded
parameters.

For $0<\rho<1$ the trial exponent, replacing \eqref{power:trial}, is
\[
 \begin{gathered}
 \texp=\min\{\ln\beta,\texp_0(\rho)\},\qquad
 \beta'=\beta\exp(-\texp),\qquad \tilde\rho=\rho/\beta',\\
 \Phi(\rho)=\ln\beta'-\frac{1-\rho}{\rho}
             \ln\frac{1-\tilde\rho}{1-\rho}.
 \end{gathered}
\]
\begin{lemma}\label{finite:cross}
Under \eqref{finite:support} and \eqref{finite:discount}, $\Phi(\rho)\le J_0$
for every $0<\rho<1$.
\end{lemma}
\begin{proof}
At fixed $\rho$ the expression for $\Phi$ has derivative
$(\beta'-1)/(\beta'(\beta'-\rho))$ with respect to $\beta'\ge1$. Since
$\beta'=\max\{1,\beta\exp(-\texp_0(\rho))\}$, it suffices to set
$\beta=\beta_0$ in this expression.

The series $\phi(\rho)=\sum_{i\ge0}\rho^i/(i+1)$ gives
\[
 \texp_0'(\rho)=\frac{\phi(\rho)/\mu-1}{\rho},\qquad
 \texp_0''(\rho)=\frac{1-1/\mu}{\rho^2}
       +\frac1\mu\sum_{i\ge2}\frac{i-1}{i+1}\rho^{i-2}>0 .
\]
Thus $\texp_0<\ln\beta_0$ holds on an interval containing $X$, since
$\beta'_0>1$. Outside this interval $\Phi=0$. Inside it put
\[
 z=\frac{\rho-\tilde\rho}{1-\tilde\rho},\qquad
 d_*=\frac{z}{\rho}=\frac{\beta'-1}{\beta'-\rho}.
\]
The derivative of $\beta_0\exp(-\theta)$ is at most $-1$ for
$0\le\theta\le\texp_0(\rho)$ here. By \eqref{finite:support},
$\beta'-1\le\beta_0-1-\texp_0(\rho)<(1-\rho)/4$, so $0<d_*<1/5$. Using
$\ln((1-\tilde\rho)/(1-\rho))=-\ln(1-z)$, we get
\begin{equation}\label{finite:stationary}
 \frac{\tilde\rho'}{\tilde\rho}=\frac{\phi(\rho)}{\mu\rho},\qquad
 \Phi'(\rho)=\frac{z}{\rho^2}
      \left(\phi(z)-\frac{\phi(\rho)}{\mu}\right).
\end{equation}
At $\rho=X$ we have $\beta'=\beta'_0$, $z=d_0X$ and $\Phi(X)=J_0>0$, with
positivity by strict increase in $\beta'>1$. In particular $X$ is stationary.

We show that $\phi(\rho)/\phi(z)$ crosses $\mu$ only once. The function
\[
 \Upsilon(v)=(1-v)\frac{\phi'(v)}{\phi(v)}
 =\frac1{-\ln(1-v)}-\frac{1-v}{v}
\]
decreases from $1/2$ to zero. Indeed $\Upsilon'(v)\le0$ is equivalent to
$-\ln(1-v)\le v/\sqrt{1-v}$, which follows by setting $1-v=\exp(-2\theta)$ and
using $\theta\le\sinh\theta$. At any stationary point of $\Phi$ we have
$\tilde\rho'=\tilde\rho\phi(z)/\rho$ by \eqref{finite:stationary}, hence
\[
 (1-\rho)\frac{d}{d\rho}\ln\frac{\phi(\rho)}{\phi(z)}
 = \Upsilon(\rho)-\Upsilon(z)\big[1-(1-d_*)\phi(z)\big].
\]
For $\rho\le.99$, $\Upsilon(\rho)\ge\Upsilon(.99)>.2$ since $\ln100<4.7$ by
the first nine terms of the exponential series at $4.7$. The subtracted term
is at most $d_*/2<.1$. For $\rho>.99$ use $\phi(\rho)=\mu\phi(z)\le8/(1-z)$
and $z<1/5$ to get $\Upsilon(\rho)\ge .1-.01/.99>.089$. Since
$\phi(z)\ge1+z/2$, the subtracted term is at most
\[
 \frac{d_*}{2}\left(1-\frac{(1-d_*)\rho}{2}\right)<.061 .
\]
At every point of equality the ratio therefore crosses strictly upwards.
Continuity excludes a second crossing on this interval.
Equation~\eqref{finite:stationary} now gives the maximum at $X$.
\end{proof}

\ssec{One multiplier for both predictions}
For an index $a'$ denoting a position $i$ or a block $B$, set $\gamma_i=1$ and
$\gamma_B=\beta$. Given hit estimates $p_{a'}\in[0,1)$ and mixing coefficients
$y_B\in[0,1]$ before the current bit, take $\lambda\in[1/\beta,\Lambda]$ and
use the losses
\begin{equation}\label{finite:loss}
 \begin{aligned}
 \Lloc{a'}{0}&=-\ln(1-p_{a'}),&
 \Lloc{a'}{1}&=-\ln(1-p_{a'}+\lambda\gamma_{a'}p_{a'}),\\
 \Lind{B}{\bit}&=\sum_{i\in B}\Lloc{i}{\bit},&
 \Ljoint{B}{\bit}&=\Lloc{B}{\bit}+\bit J
 \end{aligned}
\end{equation}
of Appendix~\ref{power:sec}. For a bit $\bit\in\{0,1\}$ replace the power mean
in \eqref{power:loss} by the linear mixture
\[
 \Lmix{B}{\bit}=(1-y_B)\Lind{B}{\bit}+y_B\Ljoint{B}{\bit},\qquad
 \Ltot{\bit}(\lambda)=\bit\ln\lambda+\sum_B w_B\Lmix{B}{\bit}.
\]
The next lemma has the conclusion of Lemma~\ref{power:lemma}, with
$\bit\nu\ln2=\bit\nu_*$, for this mixture and all estimates and mixing
coefficients. Lemma~\ref{finite:cross} takes the place of the hypothesis
\eqref{power:bound}.

\begin{lemma}\label{finite:coin}
For $\Lambda\ge2$, choose $\lambda\in[1/\beta,\Lambda]$ with $\Ltot{1}$ within
$\zeta\ge0$ of its maximum. Then
\[
 \sum_{\bit=0}^1\exp(-\mu\Ltot{\bit}-\bit\nu_*)
 \le\exp(\Lambda^{-\mu}+\mu\zeta).
\]
\end{lemma}
\begin{proof}
For $0<\rho<1$ test $\lambda_0=\exp(-\texp)/\rho\ge1/\beta$, temporarily
allowing $\lambda_0>\Lambda$. Average the losses for a bit that is one with
probability $\rho$. For an individual the mean loss is convex in its estimate,
vanishes at zero and has derivative $1-\rho\lambda_0\ge0$ there. For a block,
minimizing the analogous convex function
\[
 -(1-\rho)\ln(1-p_B)-\rho\ln(1+(\beta'/\rho-1)p_B)
\]
gives $p_B=\rho(\beta'-1)/(\beta'-\rho)$. Substitution gives minimum
$-\rho\Phi(\rho)$. Thus the mean of $\Ljoint{B}{\bit}$ is at least
$\rho(J-\Phi(\rho))\ge0$ by Lemma~\ref{finite:cross}. Both losses in the
mixture have nonnegative mean.

If $\lambda_0\le\Lambda$, the explicit multiplier term gives
$\mu\rho\ln\lambda_0+\rho\nu_*\ge\Hnat(\rho)$ since $\texp\le\texp_0$. If we
reduce $\lambda_0$ to $\Lambda$, the losses in \eqref{finite:loss} can only
increase, and
\[
 \Hnat(\rho)-\mu\rho\ln\Lambda-\rho\nu_*
 \le\rho(1-\ln\rho-\mu\ln\Lambda)\le\Lambda^{-\mu}.
\]
The last bound follows by maximizing in $\rho$. Since $\Ltot{0}$ is constant
in the multiplier, the chosen $\lambda$ satisfies
\[
 \Hnat(\rho)-\mu[(1-\rho)\Ltot{0}+\rho\Ltot{1}]-\rho\nu_*
 \le\Lambda^{-\mu}+\mu\zeta
\]
for every $\rho$. Take $\rho$ equal to the second exponential in the claimed
sum divided by that sum. The left side becomes the natural logarithm of the
sum.
\end{proof}

\subsection{Windows with a variable sampling budget}\label{finite:windows}

We specify the required inequalities here and check them in
Appendix~\ref{finite:checks}. Keep $h,b,g,Q,L$ and $d_1=.4$, $\slope=.06$ of
Appendix~\ref{parameters:sec}, with $K=tr$. Use the schedule's $d=Cd/C$. Round
$.13,.18$ to the nearest multiples of $1/C$ for $\xp,x_0$, respectively,
breaking ties toward an even numerator. In every schedule $C$ divides $t$,
$dt$ is integral and $\xp<x_0<d_1<d<1-R$. For a prefix of mass $x=jh$ and a
window of mass $w=\ell h$, use group 1 when $x<x_0$ and $w\le d_1$, and group
2 otherwise. Thus $d_1=.4$ and $d_2=d$ are valid upper bounds even when $d_1t$
is nonintegral.

Partition $[0,d]$ into $Cd$ cells of length $1/C$. At a shared endpoint use
the cell on the right for the next step. Set $\Omega_1=3$ and choose
$0<\Omega_2<3$ in each cell. Use
\begin{equation}\label{finite:screenmass}
 Z_1=h\lfloor .094/h\rfloor,\qquad
 Z_2=R-d-\frac{h}{b}(b+\Omega_2+6h).
\end{equation}
Here $Z_G$ only sets the raw budget for group $G$. The quota of a retained
group is $P_Gt$, an integer. In each cell both groups share
\eqref{finite:line} and \eqref{finite:discount}. Put
\[
 P_G=h\left\lfloor\frac{Z_G b}{(b+\sigma)h}\right\rfloor,\qquad
 c_G=\flr{b(1-g/P_G)} .
\]
In place of \eqref{parameters:clock} require, suppressing the group index,
\begin{equation}\label{finite:clock}
 \begin{gathered}
 0<Z_2<Z_1<1-x_0-R,\qquad 2Z_1<R,\qquad 3h<a(R-Z_1),\\
 g<P_0\le P\le Z,\qquad P>.04,\qquad 1<c,\qquad c+1.045<3,\\
 cP\le b(P-g),\qquad \sigma P\le b(Z-P),\qquad 1.5P\le b(Z-g).
 \end{gathered}
\end{equation}
Compared with \eqref{parameters:clock}, $1.045$ replaces $1.035$, $1.5P$
replaces $1.1P$, $2Z_1<R$ replaces $Z_1+Z_2<R$, the bound $P>.04$ is new, and
the bound on $\sigma$ is now in \eqref{finite:discount}. Keep $q(0)=0$ and
$q'=c_2+s$ with $s$ decreasing affinely in each cell. Write $q_2=q$,
$q_1(x)=q(x)+\slope x$, $s_2=s$ and $s_1(x)=s(x)-.12x$. In place of
\eqref{parameters:line} require
\[
 \begin{gathered}
 q(d)>H(d),\qquad q(x)+R[\mu(s(x)-\sigma)+\nu]\le Q,\qquad
 \sigma\le s(x)\le1.045,\\
 s(x)>.12x_0\ \text{if }x<x_0,\qquad
 c_2+\slope+.12x_0<c_1,\qquad .12R\ge\slope,
 \end{gathered}
\]
which differs only in the bound $1.045$, and the new condition
\begin{equation}\label{finite:capcondition}
 c_2+s(x)\le\Omega_2.
\end{equation}
Then \eqref{screens:step} and \eqref{screens:line} hold with
$0<s_G(x)\le1.045$, by the argument given there.

\ssec{Price at a blocking width}
For the analysis fix a feasible threshold, boundaries attaining it, the
resulting canonical assignment and ideal value calls.

\begin{variant}{screens:successor}[Successors and their charge]
There is a true prefix $A$ of length $j<dt$ with $p_\ell(A^{(z)})\ge q(zh,\ell
h)$ for $0\le z\le j$ and $z\le\ell\le dt$. Each unused position $i$ has a
blocking width $j<\ell\le dt$ with $p_\ell(A+i)<q(x+h,\ell h)$. Assign $i$ the
group at $(x,\ell h)$. We can select $M$ unused positions for the right, with
at least $P_Gt$ in each group represented there, the \emph{retained} groups.
All unselected positions form the left. Let $p_0=\min_{j<\ell\le dt}p_\ell(A)$
and
\begin{equation}\label{finite:delta}
 \delta=\max\left(0,\ \max_{G\ \mathrm{retained}}
 \left\{s_G(x)-\frac{\pos{p_0-q_G(x)}}{R\mu}\right\}\right).
\end{equation}
Then $0\le\delta\le1.045$, and $p_\ell(A+i)-p_\ell(A)\le h(c_G+\delta)$ at
every chosen blocking width, as in \eqref{screens:increment}. If $\delta>0$,
then $p_0+R[\mu(\delta-\sigma)+\nu]\le Q$ as in \eqref{screens:charge}, and
$p_0+R[\mu(\delta'-\sigma)+\nu]+P_G(\delta-\delta')\le Q$ for every retained
group and real $\delta'\le\delta$. Moreover, in every retained group,
\begin{equation}\label{finite:gap}
 s_G(x)-\delta\le6h+\frac{2\log_2 t}{K}.
\end{equation}
\end{variant}
\begin{proof}
As for Lemma~\ref{screens:successor}, with four changes. \emph{Stopping.} We
stop at $j<dt$ since Appendix~\ref{finite:checks} checks $q(d)>H(d)$.
\emph{Quotas.} Discard a group with fewer than $P_Gt$ unused positions. When
$x<x_0$ there are more than $(R+Z_1)t$ unused positions by
\eqref{finite:clock}, the quotas sum to at most $2Z_1t<M$ and a discarded
group has fewer than $Z_1t$ positions. Hence at most one group is discarded
and more than $M$ positions remain. When $x\ge x_0$ only group 2 occurs and
$1-x>R>P_2$. \emph{Deficit.} In \eqref{finite:delta} the divisor is $R\mu$
instead of $h$, and the maximum is over retained groups only. At the blocking
width of a position in a retained group $G$, the price is at least
$\max\{p_0,q_G(x)\}$. Strict failure on extension and \eqref{screens:step}
give an increment at most $h(c_G+s_G(x))-\pos{p_0-q_G(x)}\le h(c_G+\delta)$
since $R\mu\ge h$. If $\delta>0$, take a maximizing group. Replacing
$q_G(x),s_G(x)$ by $p_0,\delta$ in \eqref{screens:line} adds
$p_0-q_G(x)-\pos{p_0-q_G(x)}\le0$. The claim for $\delta'$ uses $R\mu\ge P_G$.
Also $\delta\le s(x)\le1.045$. \emph{Converse.} The bound \eqref{finite:gap}
is new. In a retained group take any position $i$ and its blocking width
$\ell$, with $f=\ell-j$. Adding its entry cannot increase $N_\ell(A)$, and the
normalizations in \eqref{screens:price} have ratio $f/t\ge1/t$. By strict
failure on extension and \eqref{screens:step},
\[
 p_0\le p_\ell(A+i)+\frac{\log_2 t}{K}
 \le q_G(x)+h(c_G+s_G(x))+\frac{\log_2 t}{K}.
\]
Now use $c_G+s_G(x)<3$ and $R\mu>1/2$ in \eqref{finite:delta}.
\end{proof}

Keep the public enumeration of Appendix~\ref{screens:sec} with the quotas
$P_Gt$.

\begin{variant}{screens:acquisition}[Acquisition]
Supply obtains the true left masks and the cut word on the labels outside the
prefix with probability at least $2^{-KH(R)-1}$. Guess obtains the true prefix
with probability at least $2^{-Kp_0-25}$. Given that prefix and the true cut
word, it can recover the same left masks. Both use solves on at most $(1-R)K$
labels.
\end{variant}
\begin{proof}
As for Lemma~\ref{screens:acquisition}. Since $dt<2^{23}$ in
Theorem~\ref{finite:tour}, the width rank costs 23 bits instead of 14, and
padding the position and label ranks two more, $23+2=25$.
\end{proof}

\ssec{Earlier counts and clock costs}
Use the key of Lemma~\ref{key} and the ordered extras and cyclic sublists of
Appendix~\ref{screens:counts}. The prefix invariant gives \eqref{screens:exact}
and \eqref{screens:countsbound} unchanged. Set $\scr{1}=.35^2/(4L)$ and
$\scr{2}=0$. In place of \eqref{screens:slack} we have
\[
 \scr{1}+b(d_1+Z_1-R)\le-7h,\qquad
 b(d+Z_2-R)=-(b+\Omega_2+6h)h,
\]
the first by a check in Appendix~\ref{finite:checks} and the second by
\eqref{finite:screenmass}.

\begin{variant}{screens:earlier}[Earlier counts]
At every $0\le z<j$, with $G$ the group at $(x,w)$, $\gap=x-zh$ and $\cexp{z}$
the exponent in \eqref{screens:countsbound},
\[
 q(x,w)-H(w)+\cexp{z}-b(\gap+d_G-w)\le\scr{G} .
\]
\end{variant}
\begin{proof}
As for Lemma~\ref{screens:earlier}, whose bound \eqref{screens:bound} this is,
with $.35$ for $.34$, $1.045$ for $1.035$ and the schedule's $H_0,A_1,A_2$ of
Appendix~\ref{finite:checks} for the three decimals. That appendix checks
every inequality the proof uses at these values: $H_0<H'(d)$, $H'(d_1)>.58$,
$A_1\le\log_2(1/d)$, $2A_2\le(1/d-1)/\ln2$,
$(.124+\slope)^2<4\slope\xp(L-1.75)$, $b>Ld$, the cell bounds
$c_2+1.045+\slope-b-.58<.35$ and $c_2+1.045-A_1<b$,
\eqref{screens:derivatives} and \eqref{screens:projections}. In group 1 the
left side is then at most $.35\gap-L\gap^2\le\scr{1}$.
\end{proof}

\begin{variant}{screens:report}[Sampling a right row]
For a retained right row $i$ in group $G$ and the acquired prefix, one
preparation returns an $r$-set or the empty report with unconditional law
$D_i$. For the public pattern of Lemma~\ref{screens:successor}$'$ and the true
prefix,
\begin{equation}\label{finite:raw}
 D_i(E_i)\ge2^{-56-r(c_G+\delta)} .
\end{equation}
With input rate $a\le\alpha\le1.001$, the preparation and its quantum inverse
cost $\Oh(2^{\chi K\rawr})$ in polynomial space on every prefix, where the raw
budget is $\rawr=\alpha(R-Z_G)-\Omega_G h/2$.
\end{variant}
\begin{proof}
As for Lemma~\ref{screens:report}, with three changes. \emph{Clocks.} For
group 1 the slack and $2\alpha\ge b$ give $\rawr-\alpha d_1\ge7h/2-3h/2=2h$.
For group 2, \eqref{finite:screenmass} gives $\rawr-\alpha
d\ge(h/2)(b+\Omega_2+6h)-\Omega_2h/2=(b+6h)h/2$. Thus the clocks $\ctar{z}$
remain nonnegative, and the uniform survivor argument and worst-case
multiplicity bound apply with this $\rawr$. \emph{Earlier terms.} At a
blocking width the final count gives $n^+/n_j\ge(f/t)2^{-r(c_G+\delta)}$ by
\eqref{screens:increment}. For each earlier count write $w_z=(f+z)h$. Then
$w_z+h\le w\le d_G<R-Z_G$, and \eqref{screens:step} with
Lemma~\ref{screens:earlier}$'$ gives
\[
 \begin{aligned}
 \Delta_z
 &=q(x+h,w)-H(w)+\cexp{z}-2\rawr+2\alpha(w_z+h)\\
 &\le h(c_G+s_G(x)+\Omega_G+b)
                 +\scr{G}+b(d_G+Z_G-R).
 \end{aligned}
\]
For group 1 this is at most $hc_1$ by $1.045+3+b<7$. For group 2 it equals
$h(c_2+s_2(x)-6h)$, hence is at most $h(c_2+\delta)+2h\log_2(t)/K$ by
\eqref{finite:gap}. The last error costs $2h\log_2 t<1$ bit. \emph{Constant.}
In Theorem~\ref{finite:tour}, $t<2^{24}$ and $dt<2^{23}$. The width rank costs
at most 23 bits, the factor $f/t$ at most 24, Lemma~\ref{weak} three and the
earlier-count error one, and $23+24+3+1=51\le56$. As before, the bound
includes every failed rank, failed preparation and missing report.
\end{proof}

\subsection{Learning and completion without a time index}
\label{finite:learning}

Order each retained group cyclically and take $P_Gt$ consecutive positions at
each cyclic start, as in Appendix~\ref{scores:sec}. Keep all $M$ cyclic starts,
including equal subsets with multiplicity. There are enough positions by
Lemma~\ref{screens:successor}$'$, so \eqref{scores:cover} holds. The laws
$D_i$, $D_B=\prod_{i\in B}D_i$ and the hit rule for tuples are those of
Appendix~\ref{scores:sec}.

\ssec{Pilot weights}
Index the labels outside the prefix by $u=1,\ldots,n$ in the same order, and
use the tilts \eqref{scores:tilt}, estimates $p_{a'}$ and updates
\eqref{scores:update} of Appendix~\ref{scores:sec}, with fresh samples for
every estimate, including for overlapping blocks. Take
\[
 \begin{gathered}
 \wcap{i}=2^{\lceil\Omega_G r\rceil+64},\qquad
 \wcap{B}=2^{\lceil1.5P_BK\rceil},\\
 \tau=2^{-80},\qquad\varepsilon=2^{-110},\qquad\Lambda=2^{40}.
 \end{gathered}
\]
\begin{variant}{scores:draw}[Conditional draws]
Given a history through label $u$, clock $\log_2\wcap{a'}+82$ gives a flag
with probability at least $1/8$ and conditional law exactly
$D_{a'}V_{a',u}/\EE_{D_{a'}}V_{a',u}$. The rates for an individual and a block
in the group of $B$ are at most
\[
 \alpha(R-Z_B),\qquad
 \alpha(R-Z_B)+1.5P_B/2\le\alpha(1-R),
\]
respectively. This holds even on inaccurate histories.
\end{variant}
\begin{proof}
As for Lemma~\ref{scores:draw}. With its common denominator the raw acceptance
probability is at least $\tau/(4\wcap{a'})=2^{-82}/\wcap{a'}$. For an
individual the clock adds at most $(\Omega_Gr+147)/(2K)$ in rate, where
$\Omega_Gr/(2K)=\Omega_Gh/2$ is the term subtracted in the raw budget of
Lemma~\ref{screens:report}$'$ and the rest is a constant factor in time. For a
block use $1.5P_B\le b(Z_B-g)\le2\alpha(Z_B-g)$ from \eqref{finite:clock}.
\end{proof}
We perform these estimates outside the completion clocks.

Keep the counts $\nsmp=2^{220}(\bitlen{K}+30)$ and
$\natt=8\lceil\log_2(16tK\nsmp)\rceil$ of Appendix~\ref{scores:sec}. Its
shortage bound $\nsmp(7/8)^{\natt}\le1/(16tK)$ is unchanged, and its frequency
bound $2\exp(-2\nsmp\varepsilon^2)=2\exp(-2(\bitlen{K}+30))\le1/(16tK)$ now
uses $16t\le2^{30}$ in place of $t\le32000$. Hence accurate histories again
have supplied probability at least $3/4$, and the identity
\eqref{scores:history} holds as before.

On accurate histories \eqref{scores:mean} and \eqref{scores:increment} still
apply since $\beta<1.08<2$. Every weight has raw mean at most one, and each
unclipped true update loses at most $\xi=2\tau+8\Lambda\varepsilon$ nats in
\eqref{scores:increment}. Since $\delta\le s(x)$, $c_1+1.045<3$ and
\eqref{finite:capcondition} give $c_G+\delta\le\Omega_G$. Hence
$\wcap{i}D_i(E_i)\ge2^8$ by \eqref{finite:raw}. Clipping a true individual
report would contradict the mean bound.

\ssec{Choosing a multiplier and a coin}
Start each $y_B$ at $1/2$. Using the current mixing coefficients and
$p_{a'}\in[0,1-\varepsilon]$, we maximize $\Ltot{1}$ to fixed accuracy. The
derivative of $\Lloc{a'}{1}$ in $\ln\lambda$ is
$-\lambda\gamma_{a'}p_{a'}/(1-p_{a'}+\lambda\gamma_{a'}p_{a'})$. It is
nonincreasing and lies in $[-1,0]$. Thus $\Ltot{1}$ is concave in
$\ln\lambda$, and \eqref{scores:cover} bounds the derivative in magnitude by
$1+t$. Bisect in $\lambda$ by the sign of this derivative, retaining a
maximizer. For rational arguments the sign is an exact rational comparison.
After 132 halvings either endpoint has objective error at most $\zeta=2^{-60}$
since the interval has width at most $2^{40-132}=2^{-92}$ and
$\beta(1+t)<2^{25}$ bounds the derivative in $\lambda$. The pilots use the
previous weights. Their estimates determine this multiplier. Use it for the
coin and, once the bit is known, for the update \eqref{scores:update}.

Divide the two terms in Lemma~\ref{finite:coin} by $\exp(2^{-34})$, using
$\Lambda^{-\mu}+8\cdot2^{-60}<2^{-34}$. Round each down to a positive dyadic
within $2^{-60}$ in natural log, then allocate all spare probability to zero.
Since $(2^{-34}+2^{-60})/\ln2<2^{-32}$, we recover \eqref{scores:coin},
\[
 -\log_2\coin{\bit}
 \le \frac{\mu\Ltot{\bit}(\lambda)}{\ln2}+\bit\nu+2^{-32}.
\]

For a uniform precision bound, $|\Lloc{a'}{\bit}|\le110\ln2$ and
$|\Ltot{\bit}|\le(41+112t)\ln2$. With $t<10^7$, $\mu\le8$ and $\nu\le2$, both
divided terms exceed $2^{-2^{34}}$. Enclose each to width $2^{-(2^{34}+64)}$
and floor its lower endpoint to the same mesh. This loses at most $2^{-63}$ in
relative terms, enough for the asserted log accuracy. Logarithms and
exponentials are enclosed at fixed precision as in Appendix~\ref{power:sec}, by
the bounded ranges of the arguments and the positive lower bounds on
denominators and logarithm inputs.

\ssec{Learning the mixture}
After observing the bit $\bit$ at label $u$, let
\[
 \begin{gathered}
  \nabla_B=\frac{\Ljoint{B}{\bit}-\Lind{B}{\bit}}{n_B},\qquad
  |\widehat\nabla_B-\nabla_B|\le2^{-88},\qquad\etagd=2^{-75},\\
  y_B\ \gets\ \min\{1,\max\{0,y_B-\etagd\widehat\nabla_B\}\}.
 \end{gathered}
\]
Take $\widehat\nabla_B$ dyadic on a fixed mesh and use the exact new mixing
coefficient at the next label. Both gradient magnitudes are below 256 since
$220\ln2+1<256$ by the log loss bounds. Write $y_B(u)$ for the value before
label $u$. For either $y^{\star}\in\{0,1\}$, projection onto $[0,1]$ cannot
increase the squared distance to $y^{\star}$. Expanding the square before
projection gives
\[
 (y_B(u)-y^{\star})\nabla_B(u)\le
 \frac{(y_B(u)-y^{\star})^2-(y_B(u+1)-y^{\star})^2}{2\etagd}
      +\frac{\etagd}{2}256^2+2^{-88}.
\]
Summing over the $n\le K$ labels and using $|y_B(1)-y^{\star}|\le1$ and
$1/(2\etagd)=2^{74}$ gives
\begin{equation}\label{finite:regret}
 \sum_{u=1}^{n}(y_B(u)-y^{\star})\nabla_B(u)
 \le 2^{74}+K\left(256^2\,2^{-76}+2^{-88}\right).
\end{equation}
The left side is exactly $w_B$ times the excess of $\sum_u\Lmix{B}{\bit_u}(u)$
over $\sum_u\Lind{B}{\bit_u}(u)$ for $y^{\star}=0$, and over
$\sum_u\Ljoint{B}{\bit_u}(u)$ for $y^{\star}=1$, where $\bit_u$ is the
observed bit. Thus \eqref{finite:regret} is \eqref{scores:telescope}
\emph{after} weighting by $w_B$, with its error $\ln2+n\tsc$ per cyclic start
replaced by the right side. It holds on every history and allows a separate
choice of $y^{\star}$ for each block.

\ssec{Recording whether a tuple ever clips}
For completion alone, replay the stored updates on a tuple and use
\begin{equation}\label{finite:marker}
 \widetilde V_B=
 \begin{cases}
  2^{\lceil1.05P_BK\rceil} & \text{if a block update ever clips},\\
  V_B & \text{otherwise}.
 \end{cases}
\end{equation}
Fix an accurate history on the true cut word. The set of tuples clipping at
any one label has raw probability at most $1/\wcap{B}$ since their weights
just after the update are at least $\wcap{B}$ and \eqref{scores:mean} holds. A
union bound gives
\begin{equation}\label{finite:markedmean}
 \EE_{D_B}\widetilde V_B\le 1+K2^{1-.45P_BK}\le2.
\end{equation}
Indeed $.45P_B>.45\cdot.04>1/60$, and $2^{K/60}>2K$ for $K\ge t\ge2600$ by
monotonicity of $2^{K/60}/K$ in this range.

Define the gains as in \eqref{scores:gain} using this final weight,
\[
 \begin{gathered}
  \Gind{B}=\sum_{i\in B}\log_2 V_i(E_i),\qquad
  \Gjoint{B}=\log_2\widetilde V_B(E_B),\\
  \Gmin{B}=\min\{\Gjoint{B},\Gind{B}+\sigma P_BK\},\qquad
  \Gbar=\frac{\sum_B w_B\Gmin{B}}{RK}.
 \end{gathered}
\]
\begin{variant}[Proposition]{scores:comparison}
On every accurate history $\hist$ on the true cut word, either some
$\Gmin{B}\ge\delta P_BK$, or the product $\pi_{\hist}$ of the coin
probabilities of the true bits satisfies
\begin{equation}\label{finite:code}
 -\log_2\pi_{\hist}\le
 RK[\mu(\Gbar-\sigma)+\nu]+2^{78}t+10^{-9}K .
\end{equation}
\end{variant}
\begin{proof}
As for Proposition~\ref{scores:comparison}, with \eqref{finite:regret} for
\eqref{scores:telescope}, \eqref{finite:marker} for the choice of a clipping
label and \eqref{finite:discount} for \eqref{enclosure:discount}. Suppose all
$\Gmin{B}<\delta P_BK$. Every true tuple that clips has
$\Gjoint{B}\ge1.05P_BK>\delta P_BK>\Gmin{B}$, hence $\Gmin{B}=\Gind{B}+\sigma
P_BK$, and for this block we use \eqref{finite:regret} with $y^{\star}=0$
alone. Let $\lambda^{\rm own}_B$ sum $\ln\lambda_u$ over the ones whose owners
lie in $B$. Each one has a unique owner, so \eqref{scores:cover} gives
\[
 \sum_u\Ltot{\bit_u}(\lambda_u)
 =\sum_B w_B\Big(\lambda^{\rm own}_B+\sum_u\Lmix{B}{\bit_u}(u)\Big).
\]
Summing the true update bounds \eqref{scores:increment} gives $\lambda^{\rm
own}_B+\sum_u\Lind{B}{\bit_u}(u) \le\Gind{B}\ln2+n_BK\xi$. When the true tuple
never clips, it has $P_BK$ true hits, and $\Ljoint{B}{\bit}$ charges $J$ at
all $RK$ ones. Thus by \eqref{finite:discount},
\[
 \begin{aligned}
 \lambda^{\rm own}_B+\sum_u\Ljoint{B}{\bit_u}(u)
   &\le\Gjoint{B}\ln2-P_BK\ln\beta+RKJ+K\xi\\
   &\le (\Gjoint{B}-\sigma P_BK)\ln2+K\xi .
 \end{aligned}
\]
Taking the cheaper bound for each unclipped block and the individual bound
otherwise gives at most $(\Gmin{B}-\sigma P_BK)\ln2+n_BK\xi$ per block before
weighting. Multiply by $w_B$, add \eqref{finite:regret} once for each of the
at most $t$ cyclic starts and sum. By \eqref{scores:cover},
\[
 \sum_u\Ltot{\bit_u}(\lambda_u)\le RK(\Gbar-\sigma)\ln2+2^{74}t+
 Kt\left(\xi+256^2\,2^{-76}+2^{-88}\right).
\]
Now \eqref{scores:coin} multiplies by $\mu/\ln2\le8/\ln2$ and charges the
intercept $RK$ times. Here $8\cdot2^{74}/\ln2<2^{78}$, and the error per label
is
\[
 2^{-32}+\frac{8t}{\ln2}
   \left(\xi+256^2\,2^{-76}+2^{-88}\right)<10^{-9}
 \qquad(t\le10^7),
\]
since $\xi<2^{-66}$ and $256^2\,2^{-76}=2^{-60}$. Neither the coin nor the
update of $y_B$ uses an owner.
\end{proof}

\ssec{One completion draw}
Choose the trial type by a fair bit. The plain trial uses Supply and draws
independent raw reports. The updated trial chooses Supply or Guess fairly and
always uses the following \emph{completion draw}. Replace
\eqref{completion:snapshot} by
\[
 \qsig=\lceil\sigma P_BK\rceil,\qquad
 V^{\otimes}_B=\prod_{i\in B}V_i,\qquad
 \widehat V_B=\min\{\widetilde V_B,2^{\qsig}V^{\otimes}_B\},
\]
so that $\log_2\widehat V_B(E_B)\ge\Gmin{B}$ and no choice of a past label is
required. Take independent draws for all $i\in B$ by
Lemma~\ref{scores:draw}$'$ with the final weights. Require all flags and
accept with target probability $\widehat V_B/(2^{\qsig}V^{\otimes}_B)$,
padding its denominator within a factor two as in
Lemma~\ref{completion:ratio}. Apply clock $\qsig$ to the whole draw, including
all individual flags.

\begin{variant}{completion:ratio}
At a fixed accurate history on the true cut word, the completion draw returns
the true tuple $E_B$ with probability at least
$8^{-n_B}D_B(E_B)2^{\Gmin{B}}/32$, at rate at most $\alpha(R-Z_B)+\sigma
P_B/2\le\alpha(R-P_B)$.
\end{variant}
\begin{proof}
As for the second draw of Lemma~\ref{completion:ratio}, with $\widehat V_B$
for the weight at a chosen label. The individual draws have joint flag
probability $\flagp_{\rm all}\ge8^{-n_B}$ and conditional tuple law
$D_BV^{\otimes}_B/\bar V^{\otimes}_B$, with $\bar
V^{\otimes}_B=\EE_{D_B}V^{\otimes}_B\in(0,1]$. The total flag probability
$\flagp$ and the flagged probability $\flagp_E$ of the true tuple satisfy
\[
 \flagp\le\frac{\flagp_{\rm all}\EE_{D_B}\widehat V_B}
              {2^{\qsig}\bar V^{\otimes}_B},\qquad
 \flagp_E\ge\frac{\flagp_{\rm all}D_B(E_B)\widehat V_B(E_B)}
               {2^{\qsig+1}\bar V^{\otimes}_B}>0 .
\]
By Lemma~\ref{weak} the true tuple has probability at least
\[
 \frac{\flagp_E}{8}\min\{2^{\qsig},1/\flagp\}
 \ge \frac{\flagp_{\rm all}D_B(E_B)\widehat V_B(E_B)}
 {16\max\{\bar V^{\otimes}_B,\flagp_{\rm all}\EE_{D_B}\widehat V_B\}}
 \ge \frac{8^{-n_B}D_B(E_B)\,2^{\Gmin{B}}}{32}.
\]
Only the last inequality changes: $\EE_{D_B}\widehat V_B\le2$ by
\eqref{finite:markedmean}, where the earlier mean was at most one, so $32$
replaces $16$. The rate uses $\sigma P\le b(Z-P)$ from \eqref{finite:clock}.
\end{proof}

Choose the group by at most one fair bit and the cyclic start by padded rank,
both outside the completion clock. Check the masks, solve the residual right
instance and verify the full witness as in Appendix~\ref{completion:sec}, under
clock $\lceil c_BP_BK\rceil$ from the draw through verification. The rate is
at most $\alpha(R-P_B)+c_B P_B/2\le\alpha(1-R)$ by \eqref{finite:clock}.

\begin{variant}{completion:success}
Given true left masks and a block $B$, completion succeeds with loss at most
$59n_B+33$ bits in the plain trial at $\delta=0$, and at most
$59n_B+33+\pos{\delta P_BK-\Gmin{B}}$ bits in an updated trial on each
accurate history on the true cut word. These bounds include the choices of
group and cyclic start.
\end{variant}
\begin{proof}
As for Lemma~\ref{completion:success}, with Lemma~\ref{completion:ratio}$'$
for both draws and no choice of a label. The independent raw draws cost at
most $56n_B+(c_B+\delta)P_BK$ bits by \eqref{finite:raw}. In the updated trial
add three bits per flag and five for the ratio, less the gain $\Gmin{B}$. The
completion clock credits $c_BP_BK$ bits, leaves the positive part and costs
three bits by Lemma~\ref{weak}. The choice bits for the group and cyclic start
are $1+24$ since $t<2^{24}$. In total $56+3=59$ per position and $5+3+25=33$.
The plain trial needs no flags, ratio or gain.
\end{proof}

\ssec{Paying for the true cut word}
\begin{variant}[Proposition]{completion:trial}
At each feasible threshold some public pattern gives an ideal trial with
success probability at least $1/8$ at rate at most $\alpha(1-R)+Q/2+10^{-9}$,
by applying the outer clock
\begin{equation}\label{finite:outer}
 q_{\mathrm{out}}=\left\lceil K(Q+10^{-9})\right\rceil+2^{79}t+256
\end{equation}
to the entire preparation.
\end{variant}
\begin{proof}
As for Proposition~\ref{completion:trial}, using the primed statements. When
$\delta=0$ count the plain Supply trial using $H(R)\le Q$. For $\delta>0$
count the updated trial. On each accurate supplied history $\hist$, count
Supply if any $\Gmin{B}\ge\delta P_BK$; the earlier second condition
$\Gbar\ge\delta$ is not needed. Otherwise \eqref{finite:code} applies and
$\Gbar<\delta$. Count Guess using a block with $\Gmin{B}\ge\Gbar P_BK$, which
exists by \eqref{scores:cover}. The variable part of its loss per label is
covered by
\[
 p_0+R[\mu(\Gbar-\sigma)+\nu]+P_B(\delta-\Gbar)
 \le p_0+R[\mu(\delta-\sigma)+\nu]\le Q
\]
by $R\mu\ge P_B$ and \eqref{screens:charge}. The history has factor
$\Psup(\hist)$ in Supply and joint factor $\Psup(\hist)\pi_{\hist}$ with the
true cut word in Guess, by \eqref{scores:history}. As before, these
contributions can be summed even when the counted order and block depend on
the entire history. The algorithm tests none of the true gains.

For the constants, $59n_B\le59t$ and $59t+2^{78}t\le2^{79}t$. The remaining
$256$ covers 33 bits for completion, at most 25 for acquisition, two for the
trial type and order, and one for total accurate probability at least $3/4$.
Thus the preparation succeeds with probability at least
$2^{-q_{\mathrm{out}}}$ before amplification, and Lemma~\ref{weak} gives ideal
success at least $1/8$. The acquisitions, pilots and completions each fit rate
$\alpha(1-R)$ by Lemmas~\ref{screens:acquisition}$'$ and~\ref{scores:draw}$'$
and the completion rate above, and the outer clock adds $(Q+10^{-9})/2$ up to
polynomial factors.
\end{proof}

\subsection{Rational verification of the schedules}
\label{finite:checks}

The supplement's \texttt{verify.py} implements the checks below; there
$d_1,\slope,\xp,\beta'_0,\rho_1,\rho_2,\texp_-,\texp'_-$ are \texttt{E},
\texttt{K\_SLOPE}, \texttt{p}, \texttt{alpha0}, \texttt{y}, \texttt{Y},
\texttt{u\_lo}, \texttt{slope\_lo}. All bisections here produce candidate
parameters. We check the inequalities at the chosen values, so the proof
requires no optimality property of a bisection.

Use the directed logarithms of Appendix~\ref{parameters:check} at scale
$10^{20}$, with underlines and overlines for lower and upper bounds. For the
base constant $\ln2$ use the series directly at two. For every logarithm
evaluation on $v\ge1$ first extract $\lfloor\log_2 v\rfloor$ powers of two to
reduce to $[1,2)$, then add this many copies of the corresponding base bound.
Use this reduction even for an argument of two. In a base conversion use the
opposite endpoint for the denominator $\ln2$. Form the bounds on $\phi,\Nper$
using their positive expressions in Appendix~\ref{finite:price}. Check
$\underline{\ln2}>.69$ and $L\,\overline{\ln2}<2$, giving $H(R)\le Q$ by the
second derivative of entropy.

\ssec{Contact frequency and mass}
Use $W=2^{30}$. At the left knot $l$ of a cell let $q_l=q(l)$. Start with
integers $W,2W+1$. At the floor midpoint $i$ set $v=i/W$ and test
\[
 \frac{\overline{\ln v}+(v-1)\overline{\ln(v/(v-1))}}
      {\underline{\ln2}}\le (Q-q_l)/R-10^{-8}.
\]
Replace the lower endpoint on a pass and the upper otherwise. When
consecutive, write $i_0$ for the lower endpoint and check $i_0>W$. Put
\[
 X_0=W/i_0,\qquad
 i_1=\left\lfloor\frac{W}{X_0(1+.018(1-X_0))}\right\rfloor,
 \qquad X=W/i_1 .
\]
Check $W<i_1\le2W$. The shift $\operatorname{sh}=.018$ of the contact
frequency allows for the dependence of $c_2$ on the discount. Set
\[
 \Omega_2=\frac{\overline{\ln(1/X)}}{\underline{\ln2}}
 +\begin{cases}
  1.814+.079(1-X)&t=2662,\\
  1.88&\text{otherwise}.
 \end{cases}
\]
Use \eqref{finite:screenmass} and start with
\[
 P_0=h\left\lfloor
 \frac{Z_2 b}{h\big(b+(.076+.025X^5)(1-X)\big)}
 \right\rfloor .
\]
For this proposal perform the price calculation below and compute $P_2$. If
$P_2=P_0$, stop. Otherwise try again with $P_0=P_2$. If still unequal, try
once more with the lesser of the current $P_0,P_2$. Use the last proposal and
check $P_0\le P_G$ for both groups.

\ssec{The first tangent}
For $d_0=P_0/R\in(0,1)$ take
\[
 \underline\mu=\frac{\underline\phi(X)}{\overline\phi(d_0X)},
 \qquad
 \bar\mu=\frac{\overline\phi(X)}{\underline\phi(d_0X)} .
\]
Check $1<\underline\mu\le\bar\mu<8$. For each of the next two bisections start
at integers $W/4,W$. Test the floor midpoint divided by $W$, keeping that
integer as the lower endpoint on a pass and the upper otherwise. Use the lower
integer divided by $W$ when consecutive. First test
$\overline\phi(\rho_1)\le\underline\mu$. Check this again for the selected
$\rho_1$, together with $.4\le\rho_1<X$ and $\underline\phi(\rho_1)>1$. Put
\[
 \nu_*=(1-\rho_1)\overline\phi(\rho_1)
     -(\underline\phi(\rho_1)-1)\underline{\ln(1/\rho_1)},\qquad
 \bar\nu=\frac{\nu_*}{\underline{\ln2}} .
\]
Check $0<\bar\nu<2$ and $\nu_*<\underline{\Nper}(X)$. As a function of
$\ln(1/\rho)$, $\Nper(\rho)$ has derivative $\phi(\rho)$ and is concave. At
$\rho_1$ its tangent has slope at most $\mu$ and intercept at most $\nu_*$.
Since $\ln(1/\rho)\ge0$, this proves the first inequality of
\eqref{finite:support}.

\ssec{The second tangent}
Use \eqref{finite:contact} to enclose $\ln\beta_0$ between
\[
 \begin{aligned}
 \underline{\ln\beta_0}&=\underline{\ln\beta'_0}+\underline{\ln(1/X)}
                +\frac{\nu_*-\overline{\Nper}(X)}{\underline\mu},\\
 \overline{\ln\beta_0}&=\overline{\ln\beta'_0}+\overline{\ln(1/X)}
                +\frac{\nu_*-\underline{\Nper}(X)}{\bar\mu}.
 \end{aligned}
\]
Check $0<\underline{\ln\beta_0}\le\overline{\ln\beta_0}<.07$. For the second
bisection test $\overline\phi(\rho_2)\le\underline\mu(1+\rho_2/4)$. Verify
this at the selected $\rho_2$ and check $\nu_*<\overline{\Nper}(\rho_2)$. Take
\[
 \texp_-=\underline{\ln(1/\rho_2)}
              +\frac{\nu_*-\overline{\Nper}(\rho_2)}{\underline\mu},
 \qquad
 \texp'_-=\frac{\underline\phi(\rho_2)/\bar\mu-1}{\rho_2}.
\]
Thus $\texp_-\le\texp_0(\rho_2)$ and $\texp'_-\le\texp_0'(\rho_2)\le1/4$.
Check
\[
 \texp_-+\texp'_-(1-\rho_2)>\overline{\ln\beta_0}
   +\frac{(\overline{\ln\beta_0})^2}{2(1-\overline{\ln\beta_0})}.
\]
By convexity of $\texp_0$ we may lower bound it by its tangent at $\rho_2$.
Adding $(1-\rho)/4$ to that tangent gives an affine function minimized on
$[0,1]$ at one. Its value there is at least the left side, and the exponential
series bounds $\beta_0-1$ by the right side. This proves the second inequality
of \eqref{finite:support}.

For the rational discount use
\[
 \begin{aligned}
 J&=\overline{\ln\beta'_0}
       -\frac{1-X}{X}\underline{\ln(1/(1-d_0X))},\\
 \beta&=2^{-50}\left\lfloor
         2^{50}\sum_{i=0}^9
         \frac{(\underline{\ln\beta_0})^i}{i!}\right\rfloor,\qquad
 \sigma=\frac{\underline{\ln\beta_0}-J/d_0-10^{-12}}{\overline{\ln2}} .
 \end{aligned}
\]
Check $0<J<1$, $1<\beta<1.08$, $0<\sigma<.045$ and
$\underline{\ln\beta}-J/d_0\ge\sigma\,\overline{\ln2}$.

\begin{variant}{enclosure:lemma}
Under these checks \eqref{finite:support} and \eqref{finite:discount} hold in
the cell. In particular $1<\beta<1.08$, $0<J<1$, $0<\sigma<.045$ and
$P_B\ln\beta-RJ\ge P_B\sigma\ln2$ for every block with $P_B\ge P_0$.
\end{variant}
\begin{proof}
The two tangents give \eqref{finite:support}. The definitions give $J\ge J_0$
and $\beta\le\exp(\underline{\ln\beta_0})\le\beta_0$, and the last check gives
$\sigma\ln2\le\ln\beta-J/d_0$. Finally $P_BJ/d_0\ge RJ$.
Lemma~\ref{finite:cross} replaces the bound \eqref{power:bound} of
Lemma~\ref{enclosure:lemma}.
\end{proof}

\ssec{Extending the price through the cell}
For the final proposal test \eqref{finite:clock} in each group and
$1.81<\Omega_2<3$. Set $z=l+1/C$ and use
\[
 \begin{aligned}
 s_l&=\flr{\frac{Q-q_l-R\bar\nu}{R\bar\mu}+\sigma},&
 \delta_s&=\clr{\frac{c_2+s_l}{CR\bar\mu}},\\
 s(x)&=s_l-C\delta_s(x-l),&
 q(z)&=q_l+(c_2+s_l-\delta_s/2)/C .
 \end{aligned}
\]
The last formula integrates $c_2+s$ over the cell. Check
\[
 \begin{gathered}
 0<\delta_s<s_l\le1.045,\qquad s_l-\delta_s\ge\sigma,\qquad
 c_2+s_l\le\Omega_2,\\
 q_l+R[\bar\mu(s_l-\sigma)+\bar\nu]\le Q,\qquad
 C\delta_s R\bar\mu\ge c_2+s_l,\\
 c_2+\slope+.12x_0<c_1,\qquad .12R\ge\slope,\qquad
 s_l-\delta_s>.12x_0\quad\text{if }l<x_0 .
 \end{gathered}
\]
The second line makes the price with the upper coefficients nonincreasing on
the cell. Since $s-\sigma\ge0$, this bounds the true price. For group 1 add
$\slope x-.12R\mu x\le0$ to the true price as in Appendix~\ref{screens:sec}.
This proves the cell conditions of Appendix~\ref{finite:windows} that replace
\eqref{parameters:line}, and also \eqref{finite:capcondition}.

\ssec{Earlier stages}
Use the following positive constants for the schedule in
Lemma~\ref{screens:earlier}$'$,
\[
 \begin{gathered}
 H_0=\flr{\underline{\log_2((1-d)/d)}}-10^{-9},
 \qquad A_1=\flr{\underline{\log_2(1/d)}},\\
 A_2=\flr{(1/d-1)/(2\overline{\ln2})},\\
 \overline{H(d)}
   =d\,\overline{\log_2(1/d)}+(1-d)\overline{\log_2(1/(1-d))}.
 \end{gathered}
\]
Check the schedule inequalities
\[
 \begin{gathered}
 \underline{\log_2((1-d_1)/d_1)}>.58,\qquad
 .35^2/(4L)+b(d_1+Z_1-R)\le-7h,\\
 (.124+\slope)^2<4\slope\xp(L-1.75),\qquad b>Ld .
 \end{gathered}
\]
Group 2 satisfies its slack with equality by \eqref{finite:screenmass}. For
each cell check
\[
 \begin{gathered}
 c_2+1.045+\slope-b-.58<.35,\qquad c_2+1.045-A_1<b,\\
 c_2+s_l<b+H_0+2L\pos{x_0-z},\\
 c_2+s_l<b+H_0+.124+3.5\pos{\xp-z}\qquad(l<x_0).
 \end{gathered}
\]
These give \eqref{screens:derivatives} by taking the largest left side and the
smallest right side in each closed cell.

For $l<x_0$ use
\[
 \begin{aligned}
 T^+&=(q(z)-A_1l-A_2l^2)/b,\\
 F^+(v)&=\overline{H(d)}-q_l-(d-z)(H_0+Lv)-b(d-z-v).
 \end{aligned}
\]
Check
\[
 \begin{gathered}
 0<2T^+<d-z,\qquad F^+(\min\{z,d-d_1\})<0,\\
 F^+(T^+)<\slope l(d-z)/T^+\qquad (l<\xp,\ T^+>d-d_1).
 \end{gathered}
\]
As in Appendix~\ref{parameters:check}, $T(x)\le T^+$ and $F_x(v)\le F^+(v)$
for $v\ge0$. This last upper bound is increasing in $v$ since $b>Ld$. Whenever
the last comparison of \eqref{screens:projections} is needed, its right side
is at least $\slope l(d-z)/T^+$. These tests suffice up to both cut points.

Starting at $q_0=0$ and taking $l=i/C$ for $i=0,\ldots,Cd-1$ in order gives
the following strict bounds on the surplus and the final rate. All the
preceding tests pass. In particular $q(d)>H(d)$ in each case. The last column
uses the recurrence in Appendix~\ref{finite:cost}.
\[
\begin{array}{rrr}
 \toprule
 t & q(d)-\overline{H(d)}> & \alpha^{(m)}<\\
 \midrule
2662&.00000867&.995498792\\
10500&.00014976&.995438631\\
472000&.00000111&.995399987\\
9782500&.00000061&.995399299\\
 \bottomrule
\end{array}
\]

\subsection{Cost and iteration}\label{finite:cost}

\begin{proof}[Proof of Theorem~\ref{finite:tour}]
Use the exact verifier of Lemma~\ref{seed}. Its rate $3h$ for an interval fits
$\alpha(R-Z_B)$ by \eqref{finite:clock}. The completion clock includes the
residual solve and verification. As in Appendix~\ref{ledger:sec}, independently
check the final witness using the original identifiers and signed primary
cost, including the closing pair for tours. Thus malformed outputs and
infeasible witnesses cannot be accepted.

The multiplier uses a fixed number of bisections with rational endpoints of
bounded bit length. The estimates have denominators dividing $2^{110}\nsmp$.
The gradient approximations have a fixed dyadic mesh, so the exact projected
mixing coefficients also have one after allowing for $\etagd$. The common
denominator in Lemma~\ref{scores:draw}$'$ and the ratio ranks have polynomial
bit length. For \eqref{finite:marker} retain the update data and reversibly
compute the disjunction of the clipping comparisons on fresh work. Use
fixed-address scans for all these operations. Use the fixed attempts, retained
records, legal dummy inputs, separate slots at public sizes and reflections on
the entire new work of Appendices~\ref{screens:clocks} and~\ref{ledger:sec}.

Count every pilot attempt, reversed call and disabled branch in the public
slot bound of Appendix~\ref{ledger:sec}, using the clocks of
Appendices~\ref{finite:windows} and~\ref{finite:learning}. The clock
descriptions and the logarithm of the slot count have polynomial size. The
conversion of Section~\ref{sec:seed} therefore gives success above $1/16$ on a
favorable public pattern at a feasible threshold. We apply it to the whole
amplified trial. Repetition, signed bisection and coherent value conversion
retain the same confidence guarantees, including when a child value is
uncomputed.

For fixed $t$ the list of public patterns, padding loss per level and number
of nested stages depend only on $t$. Boundary enumeration and input processing
cost polynomial factors. The fixed offset in \eqref{finite:outer} contributes
a factor $O(2^{\chi(2^{79}t+256)/2})$ per improvement step. Each estimate
requests $\nsmp$ samples, proportional to $\log K$, and schedules $\nsmp\natt$
attempts, proportional to $(\log K)^2$, with large fixed coefficients. Coin
precision and the number of improvement steps are fixed. These are asymptotic
bounds.

By Proposition~\ref{completion:trial}$'$ an improvement step has rate at most
$Q/2+(1-R)\alpha+10^{-9}$. We use Lemma~\ref{seed}, which gives rate
$1.0000001$, with the weaker starting rate below. As in \eqref{eq:iterate},
with allowance $\allow=10^{-9}$,
\[
 \alpha^{(0)}=1.000001,\qquad
 \alpha^{(i+1)}=Q/2+(1-R)\alpha^{(i)}+10^{-9}.
\]
Rational iteration gives $a\le\alpha^{(i)}\le1.001$ for $0\le i<m$ and the
strict final bounds in Appendix~\ref{finite:checks}. For the last schedule the
same directed logarithms give $\underline{\log_2(1.993633)}>a$ and
$\underline{\log_2(3.974570)}>2a$. This proves both running times with
polynomial space and classical circuit generation included.
\end{proof}

\subsection{Two schedules at higher precision}\label{precision:sec}

\begin{cor}\label{precision:bound}
Each schedule gives a solver at rate strictly below its value of $a$, with all
guarantees of Theorem~\ref{opening:tour}. In particular we may take
$a=.995399213$.
\[
\begin{array}{rrrrrr}
\toprule
t&M&a&C&Cd&m\\
\midrule
348684&175145&.9954&1186&537&20\\
900000000&452073003&.995399213&18000&8150&27\\
\bottomrule
\end{array}
\]
\end{cor}

Here $dt=157878$ and $407500000$, an improvement step nests at most $dt+3$
amplifications and the outer clock has offset $2^{116}t+256$.

\begin{proof}
We tighten the per-label error bounds for prediction and comparison in
Theorem~\ref{finite:tour}, with the same precision for both schedules. Every
primed statement of Appendices~\ref{finite:windows} and~\ref{finite:learning}
holds with the bracketed constants of Table~\ref{tab:appC}; we list the
changes to their proofs.

\ssec{Contact and window checks}
In the proposal of Appendix~\ref{finite:checks}, after checking $i_0>W$, set
\[
 \upsilon=\underline{\ln(1/(1-X_0))},\qquad
 \operatorname{sh}=10^{-6}(12445-74\upsilon+728\upsilon^2-30\upsilon^3).
\]
Replace $.018$ in the formula for $i_1$ by $\operatorname{sh}$. Keep
$W=2^{30}$, the rounding to nine decimals, the formula for $\Omega_2$ with
$t\ne2662$ and the raw clocks. The rational checks of
Appendix~\ref{finite:checks} pass for both schedules. Their strict bounds,
using the iteration below, are
\[
\begin{array}{rrr}
\toprule
t & q(d)-\overline{H(d)}> & \alpha^{(m)}<\\
\midrule
348684&.000000206&.99539999873\\
900000000&.000000000955&.995399212995\\
\bottomrule
\end{array}
\]

Here $t<2^{30}$ and $dt<2^{29}$. In Lemma~\ref{screens:report}$'$ the width
and position factors cost at most 29 and 30 bits. With three bits for
Lemma~\ref{weak} and one for the earlier-count error, $29+30+3+1=63\le64$, so
\[
 D_i(E_i)\ge2^{-64-r(c_G+\delta)},\qquad
 \wcap{i}=2^{\lceil\Omega_G r\rceil+72}.
\]
Thus $\wcap{i}D_i(E_i)\ge2^8$ as before. In Lemma~\ref{screens:acquisition}$'$
Guess loses $Kp_0+31$ bits, by $29+2=31$. Keep $\wcap{B}$ and the clipping
indicator \eqref{finite:marker} unchanged.

\ssec{Pilot and coin precision}
Take
\[
 \tau=2^{-96},\qquad\varepsilon=2^{-160},\qquad\Lambda=2^{60},
 \qquad \nsmp=2^{320}(\bitlen{K}+64).
\]
In Lemma~\ref{scores:draw}$'$ use clock $\log_2\wcap{a'}+98$, since
$\tau/4=2^{-98}$, and keep the formula for $\natt$. Then $16t\le2^{64}$ and
$\nsmp\varepsilon^2=\bitlen{K}+64$ suffice for the same conditional
concentration bound. The estimate denominators now divide $2^{160}\nsmp$.

Take 176 derivative bisections. The objective error is below $2^{-80}$ since
$\beta(1+t)<2^{31}$ and the final interval has width at most $2^{60-176}$.
Divide the two terms of Lemma~\ref{finite:coin} by $\exp(2^{-54})$ and round
down within $2^{-80}$ in nats. Indeed $\Lambda^{-\mu}+8\cdot2^{-80}<2^{-54}$.
Now $|\Lloc{a'}{\bit}|\le160\ln2$ and $|\Ltot{\bit}|\le(61+162t)\ln2$. Since
$8(61+162t)+3<2^{41}$, the divided terms exceed $2^{-2^{41}}$. An enclosure
width and mesh of $2^{-(2^{41}+84)}$ suffice, and the prediction-cost error
per label is bounded by $(2^{-54}+2^{-80})/\ln2<2^{-52}$.

Use $\etagd=2^{-112}$ and gradient error $2^{-120}$. The normalized gradients
and their approximations have magnitude below 256 since
$320\ln2+1+2^{-120}<256$. The right side of \eqref{finite:regret} becomes
\[
 2^{111}+K(256^2\,2^{-113}+2^{-120}).
\]
Thus Proposition~\ref{scores:comparison}$'$ holds with error
$2^{115}t+10^{-12}K$ in \eqref{finite:code}, using
$8\cdot2^{111}/\ln2<2^{115}$ and
\[
 2^{-52}+\frac{8t}{\ln2}
 \left(2\tau+8\Lambda\varepsilon+256^2\,2^{-113}
                  +2^{-120}\right)<10^{-12}.
\]

\ssec{Completion and iteration}
Lemma~\ref{completion:ratio}$'$ is unchanged. In
Lemma~\ref{completion:success}$'$ the loss is at most $67n_B+39+\pos{\delta
P_BK-\Gmin{B}}$, using $64+3$ bits per position, $5+3$ for the ratio and
completion, and $1+30$ choice bits. The plain trial at $\delta=0$ again needs
only the constant terms. In Proposition~\ref{completion:trial}$'$,
$67t+2^{115}t\le2^{116}t$ and $39+31+2+1\le256$, so the outer clock
\[
 \left\lceil K(Q+10^{-12})\right\rceil+2^{116}t+256
\]
suffices and the rate is at most $\alpha(1-R)+Q/2+10^{-12}$. Its offset
contributes a factor $O(2^{\chi(2^{116}t+256)/2})$ per improvement step. The
sample and attempt counts are again proportional to $\log K$ and $(\log K)^2$.
Thus the polynomial-space and generation argument of
Appendix~\ref{finite:cost} applies. Starting at the same seed bound, iterate
with allowance $\allow=10^{-12}$,
\[
 \alpha^{(0)}=1.000001,\qquad
 \alpha^{(i+1)}=Q/2+(1-R)\alpha^{(i)}+10^{-12}.
\]
Rational iteration verifies $a\le\alpha^{(i)}\le1.001$ at every input $0\le
i<m$ and gives the displayed final rates.
\end{proof}

\begin{proof}[Proof of Theorem~\ref{headline}]
Apply the last schedule of Corollary~\ref{precision:bound} to the tour
encoding of Section~\ref{tour:access}. For $k$ cities we use $k$ labels before
padding. Since $K-k<t$ and $t$ is fixed, the time is $\Oh(2^{\chi a k})$ for
$a=.995399213$. The base comparisons in Appendix~\ref{finite:cost} hold at
this smaller $a$ as well, so $4^a<3.974570$ and $2^a<1.993633$. The signed
verification and confidence guarantees carry over from
Appendix~\ref{ledger:sec}.
\end{proof}

The sizes of this construction are stated after Theorem~\ref{headline}. In
addition, the offset $\qfix=2^{116}t+256$ of the outer clock has a 146-bit
encoding, and the quantum search of Lemma~\ref{weak} at clock $q$ uses
$1+\lceil q/2\rceil$ qubits for its random iteration count alone. Even the
formal comparison $\qfix/2=(1-a)K$ puts $K$ above $8\cdot10^{45}$. This
illustrates the size of the constants; it is no running-time lower bound.

\end{document}